# Distinguishability Geometry of Phase Transitions:
# A Structural Theory from First Principles

A.M. Tishin [a,b,*]

[a] Lomonosov Moscow State University, Physics Department, 119991, Leninskie gory 1, Moscow, Russia

[b] Moscow Institute of Physics and Technology, 141701, Institutskiy per. 9, Dolgoprudny, Mosc. Reg., Russia

[*]tishin@amtc.org

## Abstract

Landau theory has described phase transitions for nearly ninety years on three assumptions that are introduced rather than derived: a macroscopic order parameter together with the broken symmetry it characterises, analyticity of the free energy near the transition, and observer-independence of the transition temperature. The present work addresses the logically prior question of what determines which macroscopic degrees of freedom become physically meaningful at all. Within Distinguishability Geometry (DG), the accessibility structure characterises which distinguishability relations between neighbouring states admissible observation procedures can realise. A phase is a connected component of its topological sector, and a phase transition is a discontinuous change of a structural invariant of that structure — the Structural Phase Criterion, which covers symmetry-breaking and topological transitions alike without assuming a predetermined order parameter. The Landau order parameter is then not postulated but emerges as the distinguished invariant of the automorphism group of the distinguishability category, and Landau theory is recovered as the macroscopic limit in which accessibility becomes effectively complete. As a first dedicated test, nine thermal cycles on paraffin monitored simultaneously by three dissimilar resistive sensor assemblies resolved statistically indistinguishable crystallization durations ($4.219 \pm 0.105$ h; largest inter-sensor difference 0.4 min) but reproducibly different boundary temperatures, separating by up to $0.361 \pm 0.015$ °C at the common onset and $1.338 \pm 0.182$ °C at the common completion, the same ordering recurring in every cycle (exact permutation $P = 6 \times 10^{-7}$) and surviving evaluation at common times. The interval width itself, expected for multicomponent paraffin independently of DG, is not offered as evidence; the tested observable is the sensor dependence, whose separation from classical thermal transfer requires the controlled experiments specified in the text. Three predictions are stated in falsifiable form: a transition temperature that shifts with the detection threshold of the measuring procedure at fixed probe timescale, a finite-size shift carrying an apparatus coefficient that renormalisation-group scaling has no parameter to express, and a structural endpoint at which the ferromagnetic–paramagnetic distinction ceases to be definable without any accompanying thermodynamic singularity.

# 1. Introduction

Landau’s theory of phase transitions [1] is one of the most powerful constructions in theoretical physics. From the single idea that the free energy near a transition is analytic in an order parameter $\eta$, it predicts critical exponents, scaling relations, and the equation of state across an enormous range of systems — ferromagnets, superconductors, liquid crystals, binary alloys. Its agreement with experiment is extensive and its mathematical structure elegant, but some experimental observations still cannot be described within the Landau approach.

A simple, familiar case already illustrates the difficulty. Pure water can remain liquid far above its boiling point if no site for a vapour bubble to nucleate is available — superheating to roughly 270°C has been observed in sufficiently clean bulk samples [2]. This is usually treated as a curiosity of kinetics, external to the thermodynamic transition itself. Yet controlled experiments on individual, isolated nucleation cavities show that the effect is governed by geometry in a precise, quantitative way: as the cavity diameter shrinks from micrometres to tens of nanometres, the temperature at which boiling actually begins rises steadily, approaching the kinetic limit of homogeneous nucleation as the cavity disappears [3] (§4.2). The transition temperature of the same substance, at the same pressure, thus depends measurably on the geometry of the vessel used to observe it — not because the physics of water changes, but because the geometry determines which nucleation event is available to be observed at all. The same geometric suppression of nucleation appears for the opposite transition: water confined in cylindrical silica nanopores shows a systematic depression of the freezing point as the pore diameter shrinks, with crystallisation suppressed entirely below a critical pore diameter [4].

This is not an isolated curiosity. Kosterlitz–Thouless transitions in two-dimensional XY systems occur without any local order parameter breaking a continuous symmetry — a case outside the scope of Landau's original construction, addressed here in §8.1b. Topologically ordered phases of matter more generally cannot be distinguished by any local order parameter at all, motivating classification schemes external to the Landau paradigm [5]. The integer quantum Hall effect is the paradigmatic simple example: transitions between Hall plateaus are classified by an integer topological invariant (the TKNN/Chern number) rather than any local order parameter [6]. At the opposite extreme of scale, in finite nanoscale magnetic systems the very definition of a Curie temperature becomes ambiguous as a matter of principle, not merely of measurement precision: theoretical analysis of finite spin models resolves several distinct temperature scales — a blocking temperature, a finite-size ordering temperature, and the bulk Curie temperature — reflecting the interplay between system size and observation timescale. In particular, the resulting surface-driven behaviour of the spin-correlation function has been shown not to reduce to a simple Landau or mean-field description [7]. Each of these difficulties — the vessel-dependent boiling point, the order-parameter-free transition, the ambiguous nanoscale Curie temperature — has so far been addressed by a separate, phenomenon-specific patch to Landau theory: a kinetic correction here, a topological classification there, a finite-size scaling ansatz elsewhere.

This paper asks whether they instead share a common structural origin. The present framework does not replace Landau theory; it explains why Landau theory emerges and identifies the regime where it ceases to be sufficient: it is recovered in the limit $L \rightarrow \infty$ (macroscopic sample size), $\varepsilon_{min} \rightarrow 0$, where $\varepsilon_{\mathrm{min}}$ denotes the smallest correlator amplitude the measuring apparatus can resolve (§8.1c), so that $\varepsilon_{\mathrm{min}} \rightarrow 0$ is the limit of perfect measurement sensitivity (Theorem 4, §3.6); the DG framework is the structure that explains why Landau theory works so well — and identifies the regime where it breaks down.

Three foundational elements of Landau’s framework are postulated rather than derived (§2): the order parameter $\eta$, identified by inspection separately for each system; the transition temperature $T_{\mathrm{C}}$, treated as an intrinsic, observer-independent material property; and the analyticity of the free energy. The Distinguishability Geometry (DG) framework [8, 9] shows that all three are structural consequences of a more primitive object: the set of physical operations available to a given observer, the term being used throughout in the operational sense of an admissible procedure set rather than a human agent (§3.1).

Landau theory answers which equilibrium state is energetically favoured; DG addresses the logically prior question of which states are structurally accessible in the first place — the order parameter itself emerges as the invariant distinguishing accessible states (Theorem 3, §3.5), rather than being postulated. This is the central structural result of the present paper: it answers a question Landau theory does not ask — not which value the order parameter takes, but why an order parameter exists at all. The present paper applies the DG framework of Ref. [8] to condensed-matter phase transitions; the more primitive operational origin of distinguishability itself is addressed separately in the companion pre-geometric work [9].

**Purpose of the present work.** The purpose of the present work is to determine whether phase transitions admit a structural classification based solely on the topology of the accessibility structure $O([s])$ and its associated procedure monoid $\mathcal{P}([s])$, independently of microscopic Hamiltonians or phenomenological free-energy expansions. The Landau framework rests on three assumptions, developed in full in §2: an order parameter exists and characterises the broken symmetry (L1); the free energy is analytic near $T_C$ (L2); and $T_C$ is an intrinsic material property independent of the observer (L3).

**Specifically, we address the following questions:** (1) Why does an order parameter exist? (2) Why does symmetry breaking occur, and why this symmetry rather than another? (3) Why has Landau theory succeeded for ninety years despite resting on three assumptions it does not derive? (4) Which structural invariants classify all currently known types of phase transition? (5) Which new, experimentally testable effects follow from treating the observer as a structural parameter? Each is addressed in turn: (1)–(2) in §3.4–3.5, (3) in §3.6a, (4) in §3.7, and (5) in §§4–6.

**Three predictions.** The framework makes three predictions with no counterpart in Landau theory, each converting the qualitative statement “the observer matters” into an operationally specific, falsifiable claim. (i) Threshold-dependent $T_C$: procedures differing only in their sensitivity threshold $\varepsilon_{\min}$, at fixed temporal resolution, should identify transition temperatures separated by an amount proportional to $\Delta\ln(1/\varepsilon_{\min})$. Conventional critical dynamics, governed by the probe timescale $\tau_{\text{probe}}$, has no mechanism to produce such a dependence. A cross-technique offset on its own — SQUID versus Mössbauer spectroscopy, for instance — is a necessary but not a sufficient signature, since critical slowing down produces an offset of the same sign; the DG-specific content is the residual $\varepsilon_{\min}$-dependence surviving after the conventional $\tau_{\text{probe}}$-dependent shift has been measured and subtracted (§4.4, §8.3). (ii) Apparatus-dependent finite-size scaling: the size-dependent shift $\Delta T_C(L)$ acquires an apparatus coefficient $\kappa = \ln(1/\varepsilon_{\min})$ that cannot, in general, be absorbed into the material correlation length, and which is bounded above for any realisable measurement (§4.1, §6.2, §8.4). (iii) Structural disappearance of $T_C$ under pressure: in Ni, magnetic collapse under extreme compression is predicted to proceed without the enhanced critical fluctuations characteristic of a quantum critical point (§5). This third prediction is a clean conceptual realisation rather than an immediately realisable test: the pressures required lie beyond present-day magnetic and neutron spectroscopy (§5.3). Predictions (i) and (ii) are accessible with standard laboratory equipment. Experimental protocols and results are presented in §7, with full protocol, raw data, and calibration details available as Supplement 1 (Data Availability Statement).

## 2. The Landau Framework and Its Three Assumptions

Near a second-order transition at $T_C$, Landau expands the free energy density as $F(\eta) = F_0 + a(T)\eta^2 + \mathrm{b}\eta^4 + \ldots$, with $a(T) = a_0(T - T_C)$ and $b > 0$. Minimising $F$ with respect to $\eta$ gives the equilibrium state. Three assumptions are embedded in this construction:

> **L1 (Order parameter).** An order parameter $\eta$ exists and characterises the broken symmetry. Its identity is chosen by inspection for each system (magnetisation $M$ for ferromagnets, superfluid density $\psi$ for helium, etc.); no derivation from the underlying set of physically realisable measurement operations is given.
>
> **L2 (Analyticity).** $F(\eta)$ is analytic near $T_C$, making the Taylor expansion convergent.
>
> **L3 (Observer independence).** $T_C$ is an intrinsic material property, independent of the observer, sample geometry, or measurement apparatus. This assumption is so deeply embedded in the standard formulation that it is rarely stated explicitly.

The remainder of this paper addresses these three assumptions in reverse logical order: first by defining admissible procedures and accessibility, then by deriving the structural criterion for phase transitions, and finally by recovering the Landau framework as a limiting case.

Assumption L3 is experimentally well satisfied for bulk pure samples measured by standard methods — Dan’kov et al. [10] found $T_C = 294(1)$ K for Gd across four independent techniques, which agree to within $\pm 1$ K once the same criterion — the inflection point rather than the maximum of the measured curve — is applied to each; Ref. [10] shows that the heat-capacity maximum in particular lies systematically below the ordering temperature. The DG framework recovers L3 as a theorem in the limit $L \to \infty$, $\varepsilon_{\min} \to 0$ (§3.6), explaining why it holds so well for bulk samples and identifying the structural regime where it fails. The deviations from L3 — and the structural mechanism behind them — are the subject of §4 and §5.

One conceptual distinction deserves explicit discussion. Landau theory predicts $T_C(p)$ through a pressure-dependent coefficient $a_0(p)$, and correctly accommodates ferromagnetism disappearing when a crystallographic transition changes the symmetry group. Within the Landau phenomenology, no distinction is drawn between two qualitatively different mechanisms for the disappearance of $T_C$: (a) $T_C \rightarrow 0$ continuously at a quantum critical point, accompanied by enhanced fluctuations; (b) the ferromagnetic–paramagnetic distinction ceasing to exist structurally at fixed crystal symmetry, with no critical scattering. To the best of our knowledge, scenario (b) has not yet been cleanly observed experimentally — and the DG framework predicts that it should be observable in Ni, where no crystallographic transition is expected below ~400 GPa, and that the experimental signatures of (a) and (b) are operationally discriminable by neutron scattering. The present absence of such an observation therefore does not falsify the DG framework; rather, it identifies a specific unresolved experimental question.

Nothing in the foregoing should be interpreted as claiming that Landau theory is incorrect or internally incomplete. Assumptions L1–L3 are not arbitrary: they are exactly true in the regime where the observer is unconstrained and the system is macroscopic (§1). The point of this paper is not to correct Landau theory but to identify the more primitive level at which it operates, in the sense already stated above: Landau theory governs the choice of equilibrium state; DG governs the structure of the set from which that choice is made. The next section formulates this structural level explicitly, replacing the three phenomenological assumptions with explicit definitions and structural theorems.

## 3. Phase Transitions in the DG Framework

### 3.0. Admissible Procedures for Condensed-Matter Systems

For condensed-matter applications, the abstract definition of the local procedure monoid $\mathcal{P}([s])$ (see [8, 9] for the full axiomatic treatment) is specialised as follows. Throughout, $[s]$ denotes an indistinguishability class: the set of all microstates that no admissible procedure can tell apart, so that $[s]$ — rather than any individual microstate — is the object an observer can actually address. We define three physical constraints that determine which procedures are admissible for a given class $[s]$ in a condensed-matter system:

> **Condition Π1 (Energy bound).** A procedure $P \in \mathcal{P}([s])$ must have a characteristic energy transfer $\Delta E_P$ much smaller than the characteristic thermodynamic energy scale stabilising the phase. For magnetic phase transitions, this characteristic scale is naturally $k_B T_C$. Procedures whose energy transfer becomes comparable to or exceeds this stabilising energy scale—for example, by heating the system above its transition temperature—are not elements of $\mathcal{P}([s])$ and therefore cannot be used to probe the phase while remaining within the same phase.

**Condition Π2 (Spatial locality).** A procedure $P \in \mathcal{P}([s])$ must act within the characteristic correlation length (termed the coherence length in some systems, e.g. superconductors) appropriate to the physical system. Denoting this characteristic length by $\xi$, the admissibility condition is $\ell_P \leq \xi$. If the sample size satisfies $L < \xi$, procedures requiring coherent action over regions larger than the sample are not physically realisable and therefore do not belong to $\mathcal{P}([s])$.

**Condition Π3 (Temporal resolution).** A procedure $P \in \mathcal{P}([s])$ must complete within the relaxation time $\tau$ of the system: $t_{\mathrm{P}} \leq \tau$. Procedures slower than $\tau$ allow the system to relax to a different class $[s']$ during the measurement, and are therefore not admissible procedures at $[s]$.

These three conditions are sufficient for the purposes of this paper, though not claimed to be minimal. They are not independent axioms added to the DG framework; they are the condensed-matter realisations of Axioms F (finite resolution) and G (local finite generation) of [9], instantiated for systems with characteristic scales $k_{\mathrm{B}}T_{\mathrm{C}}$, $\xi$, and $\tau$. They make $\mathcal{P}([s])$ a well-defined, physically interpretable object: the set of all physical operations that probe the system without destroying the phase being probed.

Throughout this paper the following conventions are used to avoid ambiguity in the symbol P, which carries four distinct meanings in the literature:

- $\mathcal{P}([s])$ - the local procedure monoid at indistinguishability class [s], written throughout with a calligraphic capital. This is the central object of the DG framework.
- $\boldsymbol{P}$ - the spontaneous polarisation of a ferroelectric .
- P - exact permutation.
- $p$ - hydrostatic pressure, with critical value $p_{\mathrm{crit}}$.

This convention is consistent with the notation of the companion papers [8, 9], where $\mathcal{P}$ denotes the global set of all admissible procedures and $\mathcal{P}([s])$ its local restriction to the monoid at $[s]$.

The following methodological remark addresses a possible objection that the argument is circular. The parameters $k_{\mathrm{B}}T_{\mathrm{C}}$, $\xi$, and $\tau$ appearing in Conditions Π1–Π3 are treated as empirical inputs supplied by standard statistical mechanics or experiment — not quantities derived within the DG framework itself. This is not a circular dependence but a deliberate stratification: statistical mechanics determines the fluctuation scales of the system; DG then uses those scales as boundary conditions on $\mathcal{P}([s])$ to determine which observations are structurally accessible. The relationship is analogous to electrostatics: the field is determined independently of which measurement procedures are admissible given that field. The two levels are distinct and non-circular. To be explicit about scope: DG does not claim to derive $k_{\mathrm{B}}T_{\mathrm{C}}$, $\xi$, or $\tau$ ab initio, and any reading of the framework as a first-principles derivation of these energy, length, or time scales overstates what is argued here. What DG derives, given these empirical scales as input, is the topological structure of the accessible phase space and the criterion for when a transition occurs — a narrower, well-defined claim that survives the stratification just described. The phrase “from first principles” in the title is used in this structural sense: the order parameter, the classification of transitions and the criterion for a transition are derived from the distinguishability structure rather than postulated, while the material scales entering that structure are supplied by experiment.

Two concrete examples illustrate the conditions. For water at 95°C in an open vessel: acoustic pulses with $\Delta E \ll k_{\mathrm{B}}T_{\mathrm{C}}$ satisfy Π1; their coherence length is much smaller than the sample, satisfying Π2; and their duration is much shorter than the nucleation time, satisfying Π3. All three are met, and these procedures belong to $\mathcal{P}([s_{\mathrm{liq}}])$, where $[s_{\mathrm{liq}}]$ is the indistinguishability class of the liquid state. The procedure “add a nucleation site” satisfies Π1 and Π3 but expands the spatial structure of $\mathcal{P}([s])$ at the boundary — this is precisely the nucleation event described in §4.3.

## 3.1. The Observer: Three Levels of Dependence

Before stating the formal theorems, we define precisely what is meant by the term “observer” within the DG framework. Throughout this paper, observer-dependence refers exclusively to differences in the admissible procedure set $\mathcal{P}([s])$ for a fixed physical object. Definition (Observer, operational). The term “observer” denotes an admissible procedure set, not a human agent. It is retained throughout as a compact name for that set; where a physical apparatus rather than the abstract set is meant, the text says instrument or sensor assembly, and the phrase human observer appears only where an explicit contrast is intended. To avoid conflating physically distinct effects, we distinguish three conceptually different sources of variation that are often grouped together under the generic phrase “observer dependence” in the experimental literature.

1. Material dependence arises when the object $[s]$ itself changes. Two samples of nominally identical composition but different purity, crystallographic long-range order, or preparation history are, strictly speaking, different objects $[s]$ and $[s']$. The accessibility structure $A([s'])$ differs from $A([s])$ because the microscopic exchange integrals, coherence length $\xi$, or defect density differ. A change of $T_C$ between them reflects a difference in what is being measured. The Landau framework accommodates this by making its phenomenological coefficients functions of composition or order parameter. DG accommodates it through the sensitivity of $O([s])$ to $\xi$. Both frameworks describe this level satisfactorily, although they do so using different conceptual languages. The difference lies in what is regarded as fundamental.

2. Strict observer-dependence arises when the object $[s]$ is fixed but the procedure set $\mathcal{P}([s])$ differs. Two measurement configurations implement different admissible procedure sets on the same specimen: different probe timescales, different energy transfer per probing operation, different sensitivity thresholds.

The central DG prediction is that, for a fixed physical object $[s]$, changing only the admissible procedure set $\mathcal{P}([s])$ may shift the observed transition temperature. No corresponding structural mechanism exists within the standard Landau framework. This is observer-dependence in the strict DG sense. Within the standard phenomenological framework, no mechanism exists to predict or explain it: $T_C$ is postulated to be a property of the material, independent of how it is measured. The experimental demonstration for gadolinium — where two shapes of the same single crystal yield apparent $T_C$ values differing by more than 6 K [11] — establishes that the observed transition temperature is not a property of the material alone. That particular effect, however, originates in the demagnetizing field and is classified below as a Level 1 effect rather than as strict observer-dependence; the clean Level 2 case, in which geometry and boundary conditions are held fixed and only the probe timescale differs, is the SQUID–Mössbauer comparison proposed in §8.3.

3. Parametric dependence arises when an external control parameter (pressure, magnetic field) continuously deforms $[s]$ itself. DG treats the family $\{[s](p)\}_p$ as a family of distinct objects indexed by a real number, and predicts that the topology of $O([s](p))$ may cease to change at a critical value $p_{\text{crit}}$ — not $T_C$ extrapolating to zero, but the structural distinction between phases disappearing entirely. Landau theory accommodates a pressure-dependent $T_C(p)$ phenomenologically, but cannot predict the structural endpoint at $p_{\text{crit}}$. This distinction is the subject of §5.

A boundary that requires explicit statement separates Level 2 observer-dependence from the classical effect of sample geometry on the demagnetizing field. When the shape of a Gd crystal changes from an elongated to a flat parallelepiped, the internal demagnetizing field $H_{\text{int}} = H_{\text{ext}} - NM$ (SI units; N is the dimensionless demagnetizing factor set by sample shape, the three principal-axis factors summing to unity, so that a specimen elongated along the field direction has a small $N$ and a specimen flattened perpendicular to it a large one; $M$ is the sample magnetization; $H$ and $M$ in A/m) changes, and with it the apparent $T_C$. In Ref. [11] the two specimens were cut from the same grain of a 99.98+ at% pure Gd single crystal and magnetized along the hexagonal c axis, which is the long axis of the elongated parallelepiped (0.65 × 0.56 × 11.62 mm) and the short axis of the flat one (4.43 × 3.10 × 0.30 mm); the corresponding demagnetizing factors are $N = 0.023$ and 0.83 in the rectangular-prism approximation, or 0.01 and 0.87 if the specimens are treated as general ellipsoids. Locating $T_C$ by the Belov–Goryaga–Arrott construction, the apparent $T_C$ of the flat specimen lies more than 6 K below that of the elongated one, which is itself displaced by only about 0.4 K, and the two coincide once the demagnetizing field is accounted for. It is this difference between two shapes of a single crystal, not any absolute value of $T_C$, that the present argument uses. The shape effect itself is classical Maxwell electrodynamics, not DG observer-dependence: the boundary conditions on the Maxwell problem have changed because the geometry of the object $[s]$ has changed. In the DG language this is partly Level 1 (the effective object $[s]$ as embedded in its demagnetizing geometry is a different physical system) and partly a consequence of Condition Π1 (the admissible procedures must act on the true internal field, not the applied field). Level 2 observer-dependence, by contrast, operates at fixed geometry and fixed boundary conditions: it arises solely from the temporal resolution $\tau$ and energy scale of the measurement procedure, not from any change in the electromagnetic environment of the sample. The predicted SQUID–Mössbauer offset in Gd (§8.3) is a pure Level 2 effect: the same high-purity single crystal, same applied field, same demagnetization correction — different $\tau$, different structural accessibility.

The three levels are summarised in Table 1. The sections that follow develop the formal DG apparatus (§3.2–3.6) and apply all three levels systematically in §4. One consequence of this taxonomy deserves immediate statement, as it answers the most natural question a reader will ask: does an observer-independent $T_C$ exist? Within the DG framework, the observed transition temperature is the temperature at which a particular admissible procedure set $\mathcal{P}([s])$ loses the ability to distinguish the two phases. Different admissible procedure sets may therefore identify different transition temperatures for the same physical specimen. The fundamental object is not $T_C$ itself but the accessibility structure $A([s])$; the observed $T_C$ is a derived property associated with a particular admissible procedure set. The familiar Landau transition temperature is recovered in the limit $\varepsilon_{\min} \to 0, L \to \infty$ , where the dependence on the admissible procedure set disappears.

Table 1. Three levels of $T_{\mathrm{C}}$ dependence distinguished by the DG framework. “Landau explains” means the dependence is accommodated by adjusting phenomenological coefficients post hoc.

| Level | What changes | Example | Landau explains? | DG explains? |
| --- | --- | --- | --- | --- |
| 1. Material | Object $[s] \neq [s']$ (purity, stoichiometry, chemical order parameter S) | Gd purity [10]; Fe-Rh stoichiometry or preparation method [12, 13] | Yes (post hoc) | Yes (via $\xi$) |
| 2. Observer (strict) | $[s]$ fixed; procedure $\mathcal{P}([s])$ differs (detector type, timescale $\tau$) | SQUID vs Mössbauer, same Gd crystal, same geometry, $H = 0$ (§8.3, predicted) | No | Yes (via $\mathcal{P}$) |
| 3. Parametric | External parameter ($p$, $H$) deforms $[s]$ continuously | Gd, Tb, Dy under pressure [14–18]; disappearance of $T_{\mathrm{C}}$ at $p_{\mathrm{crit}}$ | Partial ($T_{\mathrm{C}}$(p) yes; $p_{\mathrm{crit}}$ no) | Yes (structural endpoint) |

## 3.2. Phase as a Topological Fact

The local accessibility structure is the pair $A([s]) = (O([s]), T[s])$ where $O([s])$ is the set of all classes directly reachable from $[s]$ by a single admissible procedure in $\mathcal{P}([s])$, and $T[s]$ is the induced transition structure — the quantitative data (procedure costs, transition rates, latent heats) attached to each link in $O([s])$ that a quantitative treatment would require.

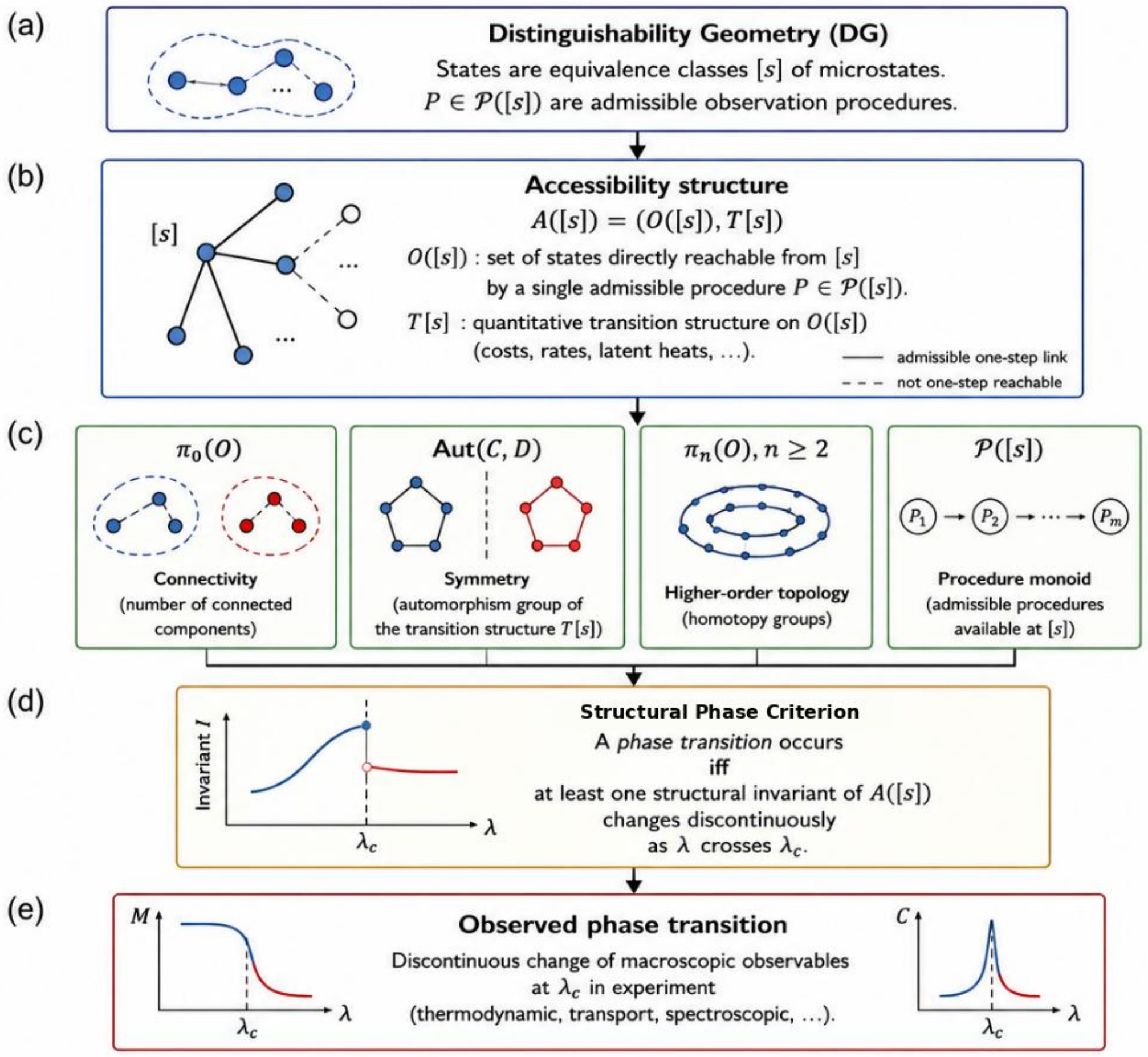

Figure 1. Conceptual organization of the Distinguishability Geometry (DG) framework for phase transitions. (a) DG defines physical states as equivalence classes together with admissible observation procedures. (b) The accessibility structure $A([s]) = (O([s]), T[s])$ combines the set of directly reachable states with the quantitative transition structure associated with admissible procedures. (c) Four classes of structural invariants characterize the accessibility structure: connectivity $\pi_0(O)$, automorphism group $\mathrm{Aut}(\mathcal{C}_D)$, higher-order topology $\pi_n(O)$, and the procedure monoid $\mathcal{P}([s])$. (d) Structural Phase Criterion (Criterion 1): a phase transition occurs when at least one structural invariant changes discontinuously as the control parameter crosses its critical value. (e) The discontinuity of structural invariants manifests experimentally as an observed macroscopic phase transition.

Two levels of description are distinguished throughout this paper. Path A is the structural level: it determines which topological changes occur. Path B is the probabilistic level: it determines how quickly and with what probability they occur, and requires a measure on the accessibility structure that the present treatment does not construct (§8.1a). Everything established here belongs to Path A. $T[s]$ is therefore introduced for completeness of the definition and reserved for Path B work; since all structural invariants considered in this paper are invariants of $O([s])$, we omit $T[s]$ from the notation hereafter unless explicitly required. Accordingly, whenever $O([s])$ is used below, it should be understood as the topological component of the accessibility structure $A([s])$ , not as an independent object. Figure 1 summarises this logical chain, and Figure 2 illustrates the resulting accessibility structure schematically.

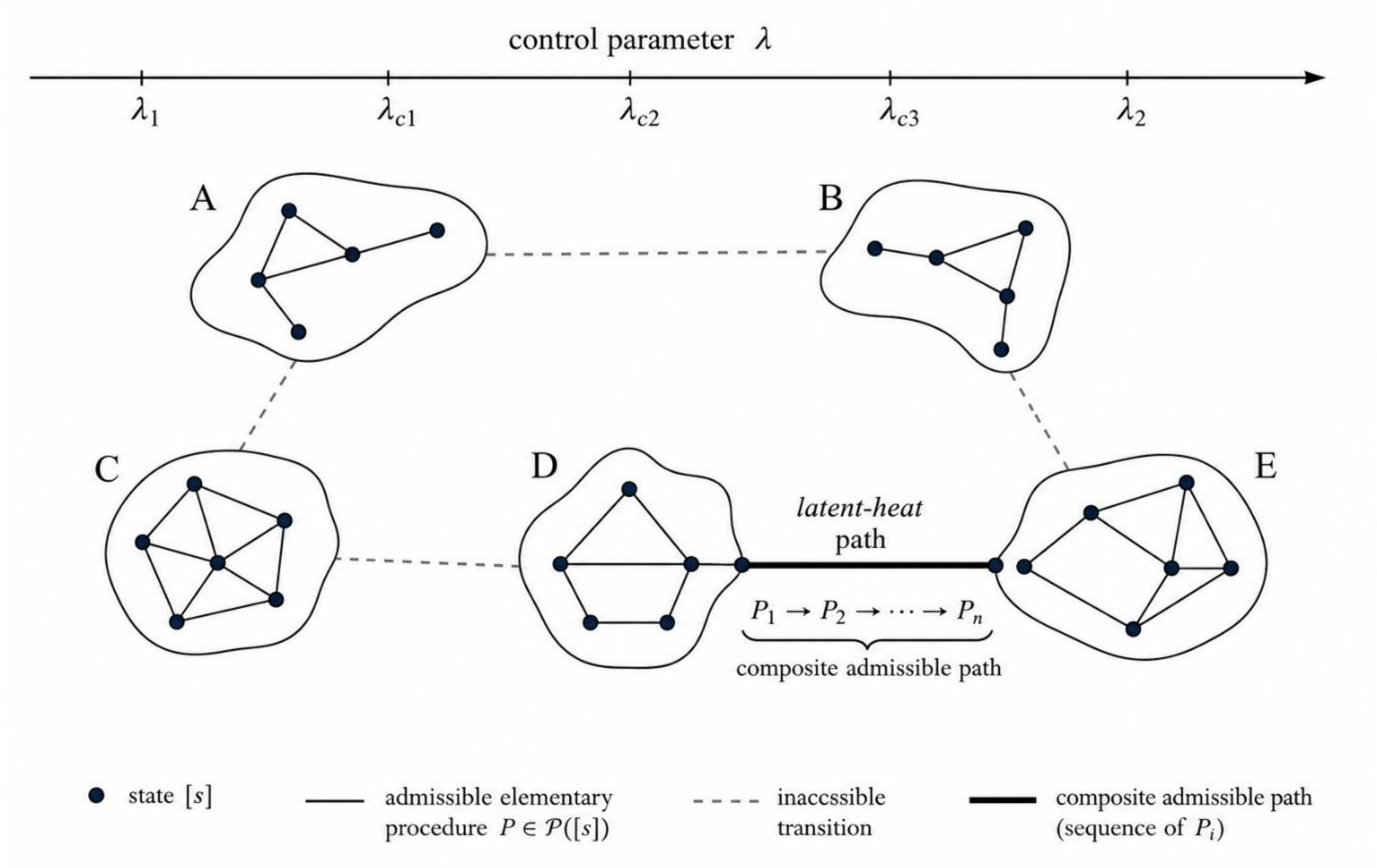

Figure 2. Schematic accessibility structure $A([s]) = (O([s]), T[s])$ at a fixed control parameter $\lambda$. Vertices denote distinguishable states and solid edges represent admissible elementary procedures $P \in \mathcal{P}([s])$. Connected components correspond to distinct phases; dashed links indicate inaccessible transitions, whereas the bridge between phases D and E represents a composite admissible path requiring a sequence of elementary procedures. As $\lambda$ varies, components may split or merge, producing the structural changes identified with phase transitions by Criterion 1.

The narrow bridge between Phases D and E at Fig. 2 illustrates the exception of §3.3: an admissible path realised not by a single procedure but by a costly chain of several admissible procedures composed in sequence, corresponding to a nonzero latent heat. As $\lambda$ varies, the dashed straits can open or close and islands can split or merge — each such crossing illustrates schematically the structural invariant change formalised as a phase transition in Criterion 1 below.

*Definition (Structural invariant).* A structural invariant of the accessibility structure $A([s])$ is a property that depends only on its isomorphism class as an accessibility structure — not on any parametrisation, metric, or probability measure imposed on top of it — and that therefore stays fixed under any continuous deformation of the control parameter $\lambda$ that does not change this isomorphism class. Connectivity $\pi_0(O([s]))$, the automorphism group $\mathrm{Aut}(\mathcal{C}_D)$, and the higher homotopy groups $\pi_n(O([s]))$ for $n \geq 1$ are the structural invariants identified in this paper (§3.7 catalogues them); each is a candidate for the discontinuous change that Criterion 1 below identifies with a phase transition.

**Criterion 1 (Structural Phase Criterion).** A phase transition occurs at control parameter $\lambda = \lambda_c$ if and only if at least one structural invariant of the accessibility structure $A([s])$ — its connectivity $\pi_0(O)$, its automorphism group $\mathrm{Aut}(\mathcal{C}_D)$, a higher homotopy group $\pi_n(O)$ with $n \geq 1$, or any other physically realised structural invariant identified in §3.7 — changes discontinuously at $\lambda_c$. Equivalently: a phase transition is a breakdown of structural equivalence between the accessibility neighbourhoods of $[s]$ on either side of $\lambda_c$. Both directions below require argument, not mere restatement of the definition; the remark following the justification makes precise the sense in which this statement functions as the defining criterion of a phase transition within the framework, rather than as a theorem derived from prior axioms.

Criterion 1 is the organising statement of this paper: Theorems 1–4 below (first-order, second-order, the order-parameter invariant, and the Landau limit) are not independent results but corollaries of Criterion 1, each obtained by specifying which invariant is the one that changes. The structural hierarchy of §3.7, and the criterion stated there — that the phase transition occurs exactly where the structural invariant fails to be preserved — are the explicit unpacking of “at least one structural invariant” into the specific list of invariants currently known to admit a physical realisation. We state Criterion 1 first, in general form, and justify it, before specialising to each case.

A natural question is why topology — rather than a metric, a measure, a probability distribution, or an information-geometric quantity such as the Fisher–Rao metric — is taken as the primitive structure here. Topological invariants are the structures that survive the coarsest admissible procedure, namely continuous deformation without loss of connectivity, and are therefore the first and most robust facts about $O([s])$ available to any observer, however constrained. A metric or an information-geometric quantity, by contrast, already presupposes a specific parametrisation of $A([s])$; it answers how far apart two states are, or how quickly an invariant changes, but not the logically prior question of whether the states are connected at all. The two are complementary rather than competing: §8.1a shows how a Fisher–Rao metric built on the same accessibility structure recovers a quantitative critical exponent once the topological skeleton established here is in place. This paper treats the topological question as prior and addresses it first; a full metric or measure-theoretic completion of $A([s])$ is a natural and largely open extension, discussed further in §8.4. Put most directly: DG starts one logical level earlier than equilibrium thermodynamics, because accessibility must exist before an equilibrium state can be selected from among the states accessible to a given observer — $F(\eta)$ presupposes that $\eta$ is already a meaningful coordinate, whereas $O([s])$ is what determines whether it is.

Justification. ($\Rightarrow$) Suppose no structural invariant of $\mathrm{A}([\mathrm{s}])$ changes across $\lambda_c$. Then $O([s])$ and $\mathcal{P}([s])$ are, by definition, isomorphic as accessibility structures on either side of $\lambda_c$, so every admissible procedure available on one side has a corresponding admissible procedure on the other, and no observer satisfying Π1–Π3 can distinguish the two regimes by any finite composition of admissible procedures. Absent such a distinguishing procedure, there is no operational sense in which a transition has occurred (Condition Π3 and the definition of $[s]$ as an equivalence class under indistinguishability, §3.0). ($\Leftarrow$) If a structural invariant changes discontinuously at $\lambda_c$, then by definition there exists at least one accessibility-structural property distinguishing $[s]^-$ from $[s]^+$ that cannot be removed by continuous deformation of $\lambda$, and this property is by construction detectable in principle by at least one admissible procedure satisfying Conditions Π1–Π3, sensitive to that invariant — e.g. a connectivity-testing procedure for $\pi_0$, a symmetry-testing procedure for $\mathrm{Aut}(\mathcal{C}_D)$, or a winding-testing procedure for $\pi_1$. The existence of such an admissible distinguishing procedure establishes the operational detectability of the structural transition and therefore its status as a phase transition within the DG framework. Within the DG framework, Criterion 1 is not an empirical induction over the catalogue of known transitions but the defining structural criterion of what constitutes a phase transition here. Any physical process not captured by a change in some invariant of $A([\mathrm{s}])$ is, by that fact, not a phase transition in the DG sense; the falsifiable content of the framework lies in the specific catalogue of physically realised invariants (§3.7) and the predictions built on them, not in Criterion 1's biconditional alone. A distinct empirical claim is that the principal transition classes considered in this paper — first-order, second-order, Kosterlitz–Thouless, and the others catalogued in §3.7 — can in fact be exhibited as a discontinuous change in an invariant of this kind. A transition resisting this classification would refute the catalogue's completeness, not Criterion 1 itself, which holds by construction; it is the catalogue, not the biconditional, where this framework can be shown wrong by a counter-example.

A phase is a connected component of $O([s])$ that is stable under all procedures in $\mathcal{P}([s])$: the erasure procedure does not belong to $\mathcal{P}([s])$. Stability is inaccessibility of erasure, not minimum energy. A phase is structurally stable because no admissible erasure procedure belongs to $\mathcal{P}([s])$. This statement complements, rather than replaces, energetic stability in the Landau framework. A natural restatement of the phase definition follows from this: a phase is a stable domain of mutual indistinguishability under admissible procedures: not a minimum of energy, but a region within which no admissible procedure resolves a new macroscopic class. This formulation also clarifies metastability, a phenomenon Landau theory attributes to an incomplete approach to equilibrium. In the DG framework, a metastable state persists for a structural reason: the procedure that would erase it is absent from the local monoid $\mathcal{P}([s])$, exactly as for a stable phase. Within the DG framework, metastability is interpreted as restricted accessibility rather than solely delayed equilibration — the system has not failed to find the global minimum; the procedure that would let it find that minimum does not exist for the observer in question. Superheated water (§4.2) is the clearest illustration: it is not a system slow to equilibrate, but a system for which the nucleation procedure has not yet entered $\mathcal{P}([s])$.

It is useful, throughout this paper, to refer informally to $O([s])$ as a structure of distinguishability channels — the formal objects (path components, automorphisms, homotopy classes) being the precise content of an intuitive picture in which a phase transition is an event that opens, closes, or restructures a channel through which two states become distinguishable. Informally, a first-order transition opens a disconnected channel; a second-order transition restructures the symmetry channel; a Kosterlitz–Thouless transition opens a topological channel; the structural endpoint at $p_{\text{crit}}$ closes the channel entirely. This vocabulary is developed formally in §3.7.

Topology is the appropriate language here because phases differ qualitatively — they are distinct connected components of $O([s])$ — not merely quantitatively as distant minima of a potential. A metric on state space would measure how far apart the phases are; topology asks whether they are in the same connected component at all. The two questions have different answers near $p_{\text{crit}}$, where the free energy has no singularity yet the topological distinction disappears. Furthermore, the Structural Phase Criterion (Criterion 1, above) is strictly stronger than Landau’s free-energy criterion: a change in the free energy minimum without a topological change in $O([s])$ is not a phase transition in the DG sense — it is a crossover. Conversely, within the DG framework a topological change in $O([s])$ is sufficient to define a phase transition, irrespective of whether the Landau free-energy expansion remains analytic.

As a concrete illustration of how the abstract objects connect to physical instruments: consider a SQUID magnetometer probing gadolinium at ambient pressure. The admissible procedures in $\mathcal{P}([s])$ are precisely the flux measurements satisfying Π1–Π3 — current pulses with $\Delta E \ll k_{\text{B}} T_{\text{C}}$, loop size $\leq \xi$, and measurement time $\leq \tau$. For this ferromagnetic example, the abstract object $\text{Aut}(\mathcal{C}_{\text{D}})$ is the $\mathbb{Z}_2$ group acting on flux states ($M\uparrow$ vs. $M\downarrow$), and its invariant identified in Theorem 3 is the net magnetisation $M$. The connection to category theory is therefore operational rather than merely formal: it is the identification of which symmetry group the physical instrument actually resolves.

## 3.3. First-Order Transitions: Loss of Connectivity

**Theorem 1 (First-order transition).** A first-order phase transition at the control parameter $\lambda = \lambda_c$ is characterised by a change in the number of connected components of $O([s])$, equivalently by a change of the zeroth homotopy invariant $\pi_0(O([s]))$:

$O([s^*]) = O_\alpha \cup O_\beta, O_\alpha \cap O_\beta = \emptyset,$ with no admissible procedure in $\mathcal{P}([s^*])$ connecting a representative of $O_\alpha$ to one of $O_\beta$.

The latent heat may be interpreted as the thermodynamic manifestation of a finite structural gap in procedure space bridging the+ two disconnected components — a structural barrier, not an energy: it is large precisely when no short admissible chain of operations connects the two components of $O([s^*])$ — where $[s^*]$ denotes a representative coexistence state at $\lambda_{\text{c}}$ — and it vanishes exactly at the boundary where $\pi_0(O([s]))$ returns to a single component (the critical endpoint of a first-order line). We offer this as an interpretive picture rather than a derived quantitative relation; making it quantitative would require Path B. Phase coexistence corresponds to simultaneous accessibility of both components from states near $[s*]$. Nucleation is the local acquisition of the new phase’s topology — equivalently, the moment at which a new procedure becomes admissible in $\mathcal{P}([s])$ (§4.3).

### 3.4. Second-Order Transitions: Change of Symmetry

**Theorem 2 (Second-order transition).** A second-order phase transition at $\lambda = \lambda_c$ is the minimum value of $\lambda$ at which $\mathrm{Aut}(\mathcal{C}_D)$ reduces to a proper closed subgroup while $O([s])$ remains connected: the automorphism group loses generators (for finite groups, a strict decrease in $|\mathrm{Aut}(\mathcal{C}_D)|$; for continuous groups, a reduction in dimension or connected components) without loss of accessibility.

Criticality — the divergence of fluctuations approaching $\lambda_c$ — admits a structural reading alongside the standard statistical one. As $\lambda \rightarrow \lambda_c$, progressively smaller state differences become operationally distinguishable by admissible procedures, reflecting the divergence of the correlation length. The DG picture and the statistical-mechanical picture are not competing explanations of the same phenomenon — they describe the same singularity from two directions, one structural (which states become distinguishable) and one statistical (how strongly fluctuations are correlated). This is the structural content of spontaneous symmetry breaking. The group $\mathrm{Aut}(\mathcal{C}_D)$ that breaks is not chosen by the physicist: it is the automorphism group of the distinguishability category $\mathcal{C}_D$, which is fully determined by the admissible procedures $\mathcal{P}([s])$. Landau theory takes the relevant symmetry and order parameter as physical input, whereas the DG framework derives them from the accessibility structure. The Landau question “why does *this* symmetry break and not another?” has a structural DG answer: because it is the automorphism group of $\mathcal{C}_D$ — the distinguished automorphism group of structure-preserving transformations of the distinguishability category of the system. $\mathrm{Aut}(\mathcal{C}_D)$ is larger in the disordered phase (higher symmetry) and smaller in the ordered phase (lower symmetry). The reduction is a structural fact about the distinguishability category, not a consequence of minimising a postulated free energy.

## 3.5. The Order Parameter as a Group Invariant

**Theorem 3 (Order parameter).** Let $\lambda_c$ be a transition point in the sense of Theorem 2. The order parameter is the distinguished scalar invariant of $\mathrm{Aut}(\mathcal{C}_D)$ that is nonzero for $\lambda < \lambda_c$ and zero for $\lambda > \lambda_c$. Its existence follows from the change of group structure at the transition; its specific form is determined by the representation of $\mathrm{Aut}(\mathcal{C}_D)$ and need not be postulated. This existence claim rests on a standard fact of representation theory rather than assertion alone: when $\mathrm{Aut}(\mathcal{C}_D)$ reduces from a group G to a proper subgroup H at $\lambda_c$, the space of H-invariant functionals on the relevant representation is, for the finite-dimensional representations realised in condensed-matter symmetry breaking considered here, strictly larger than the space of G-invariant functionals on the same space, so at least one functional exists that is H-invariant but not G-invariant and can be normalised to vanish at $\lambda_c$ — this is the order parameter. This argument guarantees the existence of some such invariant; it does not by itself guarantee that the invariant is one-dimensional. For representations with a multi-dimensional invariant subspace — competing order parameters, or entangled subsystems — the invariant is typically a multiplet rather than a single scalar, a case explicitly left open in §8.4 rather than claimed here. A further distinction is worth making explicit: existence of such an invariant functional is a statement about representation theory, not yet about which observable realises it. This paper adopts, and here makes explicit, an Operational Axiom: only invariants coupled to an admissible procedure are physical. Among the invariant functionals guaranteed to exist, the physically realised order parameter is the one coupled to the experimentally accessible representation of $\mathcal{P}([s])$ — i.e., the one that some admissible procedure can actually measure; invariants not coupled to any admissible procedure remain mathematically present but physically silent, and are not order parameters in the operational sense this paper uses throughout. This does not make the identification of a phase observer-relative in the macroscopic regime: by Theorem 4(i) all admissible observers share the same procedure monoid in the Landau limit and therefore select the same invariant and the same transition temperature.

This replaces Assumption L1 with a derivation: the order parameter exists as a consequence of the change in $\mathrm{Aut}(\mathcal{C}_D)$ at the transition. The specific form — magnetisation, polarisation, superfluid density — is the particular invariant selected by the representation relevant to the physical system. Landau theory asks “what is $\eta$?” and answers by inspection, choosing a different observable for each system. DG asks “what is invariant under all admissible symmetries of $\mathcal{C}_D$?” and derives $\eta$ as the distinguished answer, singled out by the representation of $\mathrm{Aut}(\mathcal{C}_D)$ rather than chosen by inspection. The physical identity of the observable (spin, charge, phase) emerges from the representation theory of $\mathrm{Aut}(\mathcal{C}_D)$ for the specific physical system.

### 3.6. The Landau Limit

We now show explicitly that Landau theory is recovered from the DG framework in the limit of a macroscopic, geometrically unconstrained classical observer. Define the Landau limit as: $L \to \infty$, $t_P/\tau \to 0$, $\Delta E_P / k_B T_C \to 0$ that is, sample size $L$ becomes macroscopically large, procedure duration $t_P$ becomes negligible relative to the phase relaxation time $\tau$ (quasi-static probing), and the energy scale of individual procedures becomes negligible relative to $k_B T_C$. In this limit, Conditions Π1–Π3 impose no restrictions on $\mathcal{P}([s])$: every physically admissible operation becomes admissible within the DG framework. Because no energetic, spatial, or temporal condition is left to distinguish one observer’s admissible set from another’s, the resulting monoid — denoted $\mathcal{P}_L$, the Landau monoid — is the same for every admissible observer by construction, not as a further empirical assumption: with Conditions Π1–Π3 all vacuous, nothing in the framework remains that could differentiate one observer’s procedure set from another’s. Operationally, this corresponds to the regime of quasi-static probing: every admissible procedure relevant to phase identification completes on a timescale long compared to microscopic fluctuation times yet short compared to the relaxation time of the phase itself ($\tau_{\mathrm{micro}} \ll t_P \ll \tau$), so that Condition Π3 imposes no restriction on $\mathcal{P}([s])$.

**Theorem 4 (Landau limit).** In the Landau limit, (i) all admissible observers have the same $\mathcal{P}_L$, so Requirement C4 — a fourth, independent consistency requirement introduced at this point and not a renumbering of Assumptions L1–L3 or Conditions Π1–Π3 — (inter-observer consistency: the rank of $A([s])$ is the same for all admissible observers) is satisfied trivially and $T_C$ is observer-independent (Assumption L3 recovered); (ii) the topology of $O([s])$ in the Landau limit coincides with the standard thermodynamic phase diagram; (iii) the invariant of $\mathrm{Aut}(\mathcal{C}_D)$ identified in Theorem 3 reduces to the Landau order parameter $\eta$ at the mean-field level; (iv) for symmetry reductions satisfying the classical Landau condition on third-order invariants (stated and proved below), the leading-order behaviour of $F(\eta)$ near $\eta = 0$ is quadratic, recovering the $a(T)\eta^2$ term of the Landau expansion at the mean-field level; reductions violating that condition are not covered by (iv) and are treated by Theorem 1.

Proof. (i) By construction of the Landau limit, Conditions Π1–Π3 are vacuous, so $\mathcal{P}([s]) = \mathcal{P}_L$ for every admissible observer, regardless of temporal resolution, spatial resolution, or energy threshold. Since C4 requires only that rank $A([s])$ agree across admissible observers, and all observers share the identical monoid $\mathcal{P}_{\mathrm{L}}$, this agreement is immediate — not a further postulate but a direct consequence of Π1–Π3 carrying no content in this limit. Hence $T_{\mathrm{C}}$, defined via the common rank, is the same number for every observer, recovering Assumption L3 as a special case. (ii) In $\mathcal{P}_{\mathrm{L}}$ all local and global operations are admissible without restriction, so no procedure-based reduction is imposed on the connectivity structure of $O([s])$: its connected components are determined solely by which macrostates are thermodynamically equivalent — precisely the criterion used to construct the conventional thermodynamic phase diagram. The two therefore coincide by construction. (iii) By Theorem 2, the transition at $\lambda_{\mathrm{c}}$ is characterised by $\mathrm{Aut}(\mathcal{C}_{\mathrm{D}})$ reducing from a group $G$ to a proper subgroup $H$. In the Landau limit, $G$ is the full symmetry group of the Hamiltonian, since no observer-imposed restriction remains to further constrain the admissible automorphisms (part (ii)). Theorem 3 then applies directly at this $G$: the $H$-invariant-but-not-$G$-invariant functional it guarantees is, in this limit, precisely the Landau order parameter $\eta$. No further argument is needed beyond instantiating Theorem 3 at $G$ = the Hamiltonian symmetry group. (iv) Expand $F(\eta)$ near $\eta = 0$ by Taylor’s theorem: in the Landau limit we recover the Landau regime in which $F$ is assumed analytic near this point. By (iii), $\eta$ takes values in a non-trivial physically irreducible representation $\Gamma$ of $G$, with $H$ the stabiliser of the ordered value of $\eta$, and $F$ is $G$-invariant, so only $G$-invariant polynomials in $\eta$ may appear in the expansion. For a physically irreducible $\Gamma$ the second-order invariant is unique up to normalisation, so a quadratic term is always present. Whether a third-order term is also present is not settled by the reduction $G \to H$ alone: a cubic invariant exists precisely when the symmetric cube $\mathrm{Sym}^3(\Gamma)$ contains the identity representation of $G$. When it does not — Landau’s condition on the absence of third-order invariants [1, 19] — the expansion has no cubic term and the leading behaviour near $\eta = 0$ is quadratic, matching the standard $a(T)\eta^2$ form, with $a(T)$ fixed by requiring $F$ to change convexity at $T_{\mathrm{C}}$; if in addition some element of $G$ acts on $\Gamma$ as $\eta \mapsto -\eta$, as for the $\mathbb{Z}_2$ reductions of Ising type, then all odd powers are forbidden and the expansion is even in $\eta$. When $\mathrm{Sym}^3(\Gamma)$ does contain the identity representation, a third-order invariant is present and the transition is generically discontinuous; this is the case for the $q \geq 3$ Potts models [20], for cubic-to-tetragonal and cubic-to-trigonal structural distortions [19], and for liquid-to-crystal freezing, where closed triangles of reciprocal-lattice vectors generate a cubic invariant [21]. Such reductions lie outside the scope of (iv); within the present framework they are Theorem 1 transitions, characterised by a change in $\pi_0(O([s]))$ rather than by a reduction of $\mathrm{Aut}(\mathcal{C}_{\mathrm{D}})$ at fixed connectivity. □

Remark (scope of part (iv) and the classical Landau conditions). Part (iv) reproduces the mean-field expansion only for those symmetry reductions whose order-parameter representation admits no third-order invariant. This is not a restriction added to protect the result: it is the same criterion that separates the two structural mechanisms already distinguished in §§3.3–3.4. In classical Landau theory a reduction admitting a cubic invariant yields a discontinuous jump of $\eta$ at the transition; within the present framework such transitions are classified through the connectivity mechanism of Theorem 1 rather than through the symmetry mechanism of Theorem 2. Potts-type, structural-distortion and freezing transitions are therefore covered by the framework, but by Theorem 1 rather than by part (iv) of Theorem 4, and the two theorems together span both branches of the classical dichotomy. The Landau condition on third-order invariants is used here as the representation-theoretic criterion selecting which of the two mechanisms applies; it is not derived from the distinguishability structure. The implication is one-way: the presence of a cubic invariant excludes the continuous branch treated in part (iv), whereas discontinuous transitions may also arise for other reasons, such as a negative quartic coefficient or fluctuation-driven first-order behaviour. A second classical restriction, the Lifshitz condition on the absence of an invariant of first order in the gradients of $\eta$, plays the analogous role for modulated and incommensurate order [19]; it is assumed throughout the present treatment, and transitions to modulated states are not addressed by Theorem 4.

The Landau limit thus shows that Landau theory is not a competitor to the DG framework but its classical macroscopic limit: the regime in which geometry, observer constraints, and measurement context become irrelevant. Outside this limit — for small samples, constrained geometries, or fine-grained observers — the DG framework predicts qualitatively new physics, described in §§4–5.

### 3.6a. Why Landau Theory Succeeded for Ninety Years

Theorem 4 identifies the Landau limit as $L \rightarrow \infty$, $\varepsilon_{\min} \rightarrow 0$: macroscopic sample size and unconstrained, high-resolution measurement. A natural objection at this point is historical: if observer-dependence is structurally present in every phase transition, why has Landau theory described condensed-matter experiments successfully for nine decades, across thousands of materials, with no widely recognised anomaly attributable to the effects discussed in this paper? The DG framework answers this directly rather than treating it as a difficulty. The overwhelming majority of condensed-matter measurements satisfy the Landau limit to extremely good approximation: typical samples have $L$ in the millimetre-to-centimetre range, many orders of magnitude larger than any microscopic correlation length $\xi_0$ except within a few millikelvin of $T_C$; typical instruments (SQUID magnetometers, calorimeters, susceptometers) have $\varepsilon_{min}$ set by macroscopic thermal and electronic noise floors, not by the fundamental quantum limit, so that $\kappa = \ln(1/\varepsilon_{min})$ is modest; and most experiments are not designed to compare two procedures with very different $\tau$ or $\xi$ on the same sample, which is precisely the comparison Level 2 observer-dependence requires to become visible. This apparatus-sensitivity caveat is not unique to the present framework: high-pressure susceptibility studies of the heavy lanthanides explicitly note that "the disappearance of a magnetic transition" in their data means only that no signal is observable with their technique, and that ordering with a smaller signature could persist to higher pressures than reported [22]. The remarkable success of Landau theory is therefore not surprising: almost all classical condensed-matter experiments operate extremely close to the Landau limit. The present framework does not predict that this success should have been interrupted. It predicts that the success has a boundary, and identifies where that boundary lies — nanoscale samples, high-pressure structural endpoints, and explicit cross-technique comparisons at fixed material and field (§§4–6) — none of which were part of the standard condensed-matter experimental programme of the twentieth century.

## 3.7. Structural Invariants and the Catalogue of Known Transitions

A terminological note is necessary before proceeding. Ehrenfest’s classification of transitions by the order of the discontinuous derivative of the free energy (“first order,” “second order,” and historically proposed higher orders) is well established but has proved too narrow for many known transitions — the Kosterlitz–Thouless transition, for instance, has no discontinuous derivative of any finite order. We therefore propose neither a “third order” Ehrenfest extension nor a numbered “Level” classification (§3.7c). Instead, Criterion 1 (§3.2) already supplies the organising principle: a phase transition occurs if and only if at least one structural invariant of $O([s])$ changes discontinuously. The question this section addresses is not how many types of transition exist — a question Criterion 1 does not answer and is not designed to answer — but which structural invariants are currently known to admit a physical realisation.

A terminological convention: in what follows we use structural invariant for invariants of the topological structure $O([s])$ — $\pi_0(O)$, $\mathrm{Aut}(\mathcal{C}_D)$, $\pi_n(O)$ — and structural quantity for the broader class of quantities determining distinguishability, including elements of $A([s])$ such as the procedure monoid $\mathcal{P}([s])$ itself, which is not a homotopy invariant of $O([s])$ but satisfies the same diagnostic criterion of Criterion 1.

A numbered hierarchy ("Level 0, Level 1, …") is tempting but was abandoned for a substantive, not stylistic, reason. A numbered list implies an ordering principle and, implicitly, a claim of completeness or progression that the underlying mathematics does not support: $\pi_0(O)$ and $\pi_1(O)$ are genuine homotopy invariants of the same space $O([s])$, forming an actual sequence, but $\mathrm{Aut}(\mathcal{C}_D)$ is the automorphism group of the accessibility category $\mathcal{C}_D$ itself — no construction given in this paper identifies it with a term of that sequence, and it should not be described as one. What unifies the entries of Table 2 is not a common mathematical type but a common diagnostic role: each satisfies Criterion 1’s criterion of a discontinuous structural change at $\lambda_c$, while remaining mathematically heterogeneous — homotopy invariants of $O([s])$ in some rows, a group invariant of $\mathcal{C}_D$ in another. The rank of $A([s])$, discussed below, satisfies the same diagnostic criterion but is a third mathematical type again: a linear-algebraic count of independent generators, not a homotopy invariant and not a group. Placing any of these on a single numbered ladder as "Level 4" would misrepresent this heterogeneity as a progression. We therefore present the known invariants as an open catalogue, organised by type rather than by number, and treat the rank-collapse phenomenon discussed in §3.7b as a structurally distinct kind of event — not a further entry in the same list. Table 2 summarises the catalogue. Figure 3 shows the same invariants as a branching diagram from the single criterion of Criterion 1.

Each row of Table 2 gives the structural quantity whose discontinuous change identifies the transition, the conventional name of that transition where one exists, a physical example, and the present status of the assignment. The list is open and organised by physical realisation rather than by mathematical type; the entries are heterogeneous, comprising homotopy invariants of $O([s])$, a group invariant of $\mathcal{C}_D$, and the procedure monoid itself.

Table 2. Catalogue of structural quantities currently known to admit a physical realisation within the DG formulation.

| Structural quantity | Conventional name | Physical example | Status |
| --- | --- | --- | --- |
| $\pi_0(O([s]))$ — connectivity | First-order | Water/ice melting | Established |
| $\mathrm{Aut}(\mathcal{C}_D)$ | Second-order | Gd ferromagnetic transition | Established |
| $\pi_1(O([s]))$ | Topological (KT) | 2D XY vortex unbinding | Established |
| $\pi_n(O([s]))$, $n \geq 2$ | No established conventional name | Skyrmion-lattice annihilation (MnSi, FeGe) — candidate | Candidate (this work) (§3.7a) |
| $\mathcal{P}([s])$ (observer-dependent, fixed $[s]$) | Observer-dependent structural effect (not an Ehrenfest class) | SQUID–Mössbauer $T_C$ offset in Gd — predicted (§8.3) | Predicted (this work) |

The last row is qualitatively different from the others: it does not correspond to a structural invariant becoming discontinuous as a function of a thermodynamic control parameter $\lambda$, but to one such invariant (the procedure monoid $\mathcal{P}([s])$ itself) depending on which observer is probing a fixed $[s]$. It is included because it satisfies the same diagnostic criterion of Criterion 1 — an invariant changes — evaluated across observers rather than across $\lambda$; it is a marker of Level 2 observer-dependence in the taxonomy of §3.1, not a new entry in the homotopy sequence.

The first three rows reproduce the known classification (first-order, second-order, Kosterlitz–Thouless) as instances of a single underlying principle: each corresponds to a change in a specific structural invariant of $O([s])$, rather than to an independently postulated category. This question lies outside the standard Landau formulation, because it has no object analogous to $O([s])$ or its homotopy sequence — it has only $F(\eta)$, which is blind to $\pi_1$ and higher invariants by construction.

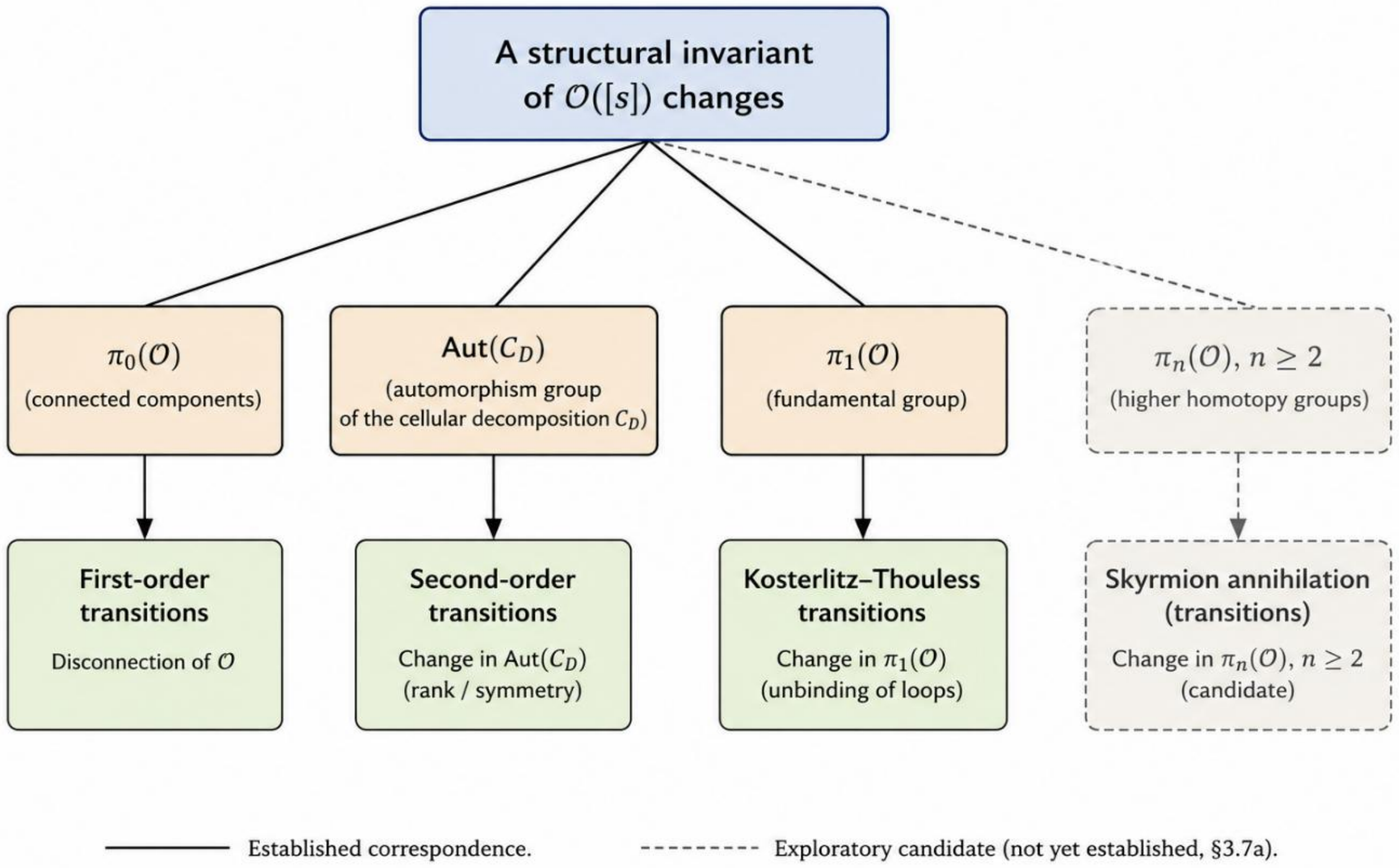

Figure 3. The structural invariants listed in Table 2, arranged as a branching diagram originating from the single organizing principle of Criterion 1: a phase transition occurs when a structural invariant of $O([s])$ becomes discontinuous. The established branches correspond to the known transition types and their classical classifications. The dashed branch denotes the skyrmion-annihilation case discussed in §3.7a as an exploratory candidate rather than an established structural branch. Structural degeneration ($p_{\mathrm{crit}}$, §3.7b) is intentionally omitted because it does not represent a transition between two distinguishable regimes in the same sense as the other branches.

### 3.7a. A Candidate $\pi_n$ Realisation: Skyrmion-Lattice Annihilation

Magnetic skyrmions are classified by the second homotopy group $\pi_2(S^2)$ of the order-parameter sphere. In cubic chiral magnets such as MnSi, FeGe, and $Cu_2OSeO_3$, the skyrmion-lattice (A-phase) is a thermodynamically distinct phase near $T_C$ [23], and its disappearance into the conical phase is a natural candidate for a $\pi_2$-governed transition: if the relevant invariant of $O([s])$ for this transition is confirmed to be $\pi_2$, the transition is naturally classified as a $\pi_n$-type transition in the present framework. Field-driven annihilation of skyrmion bundles has been observed to proceed through discrete, quantized topological-charge steps rather than continuously [24], consistent with this picture; the thermodynamic context includes a tricritical point separating Brazovskii-type first-order and second-order helimagnetic behaviour under applied field [25, 26]. We emphasise that the assignment is exploratory: it requires demonstrating that the relevant order-parameter manifold and procedure monoid indeed has the homotopy type implied by $\pi_2(S^2)$ within the DG formalism, a calculation left for future work.

This quantization might be attributed to the standard Brazovskii scenario for fluctuation-driven first-order transitions, making the $\pi_2$ classification appear redundant. The two accounts are operationally distinguishable: the Brazovskii mechanism predicts step structure that depends on the thermal fluctuation spectrum, field-sweep rate, and measurement protocol of the specific run, with no requirement that the step count be apparatus-invariant. The DG prediction is sharper — the integer-valued step count, being a consequence of $\pi_2(O([s]))$ being $\mathbb{Z}$-valued, must be identical across probes of different temporal and spatial resolution (e.g. Lorentz TEM, resonant X-ray scattering, topological Hall resistivity) on the same sample, even if they disagree on step rate or thermal broadening. A cross-probe comparison of step count — directly analogous to the SQUID–Mössbauer test of §8.3 — would distinguish the two accounts.

### 3.7b. Structural Degeneration: $p_{\mathrm{crit}}$ Is Not a Fifth Transition Type

The structural endpoint at $p_{\mathrm{crit}}$ discussed in §5 does not belong on the same list as the rows of Table 2. We use loss of structural distinguishability as the general term for what happens there, rather than singling out one quantity such as rank as the defining criterion. Several distinct structural measures — the rank of $A([s])$ (number of independent generators), the effective dimension of the accessible procedure space, or the connectivity of $\mathcal{P}([s])$ itself — can in principle degenerate together or separately; rank is one illustrative example among these, not a privileged invariant, and we have not established that it is even a well-defined invariant of $O([s])$ in the same formal sense as the homotopy groups of §3.7.

We propose instead that $p_{\mathrm{crit}}$ marks a structural degeneration of the accessibility structure $A([s])$, not a transition between two distinguishable phases. Every row of Table 2 describes a change from one structurally distinguishable regime to another, with both regimes individually well defined on either side of the boundary. At $p_{\mathrm{crit}}$, by contrast, the ferromagnetic–paramagnetic distinction does not become a different distinguishable regime: it ceases to be definable by any admissible observer at any temperature. There is no second regime on the other side in the sense Table 2’s rows require. This is better described as the collapse of the precondition for a phase transition to be a meaningful question for this degree of freedom, closer in spirit to a critical endpoint than to a transition: it marks where the possibility of structural distinguishability runs out, rather than where one distinguishable structure replaces another. The reclassification sharpens rather than weakens falsifiability: the prediction is that every admissible procedure satisfying Conditions Π1–Π3 for resolving the distinction fails simultaneously above $p_{\text{crit}}$ — a single such admissible procedure that continues to resolve it above $p_{\text{crit}}$ would refute the degeneration claim outright.

### 3.7c. The Catalogue Is Open

The known invariants listed in Table 2 are unified by Criterion 1 rather than supplemented by it. Consequently, the present paper should be read as proposing a unifying criterion rather than a complete taxonomy of phase transitions. Writing

$$I_{\text{struct}} = \{\pi_0(O), \pi_1(O), \pi_2(O), \ldots, \text{Aut}(\mathcal{C}_{\text{D}}), \mathcal{P}([s])\}$$

for the structural quantities currently known to admit a physical realisation, Criterion 1 states that a phase transition occurs at $\lambda = \lambda_{\text{c}}$ if and only if at least one component of $I_{\text{struct}}$ changes discontinuously there: Phase transition $\Longleftrightarrow \text{Istruct}([\text{s}]^-) \not\cong \text{Istruct}([\text{s}]^+)$, where Istruct denotes the collection of physically realised structural invariants listed above.

The term "structural invariant" is used here descriptively, covering a heterogeneous list: $\pi_0(O)$ and $\pi_1(O)$ are homotopy invariants, $\text{Aut}(\mathcal{C}_{\text{D}})$ is a group, and $\mathcal{P}([s])$ is not a derived invariant at all but the procedure monoid itself — included because a transition can be witnessed directly at this level (the appearance or loss of a connecting procedure, as in Theorem 1) without first passing through $\pi_0$. We do not assume these quantities form a complete or closed family, and deliberately avoid organising them as a further categorical construction (with specified morphisms and functoriality) that we have not built and do not need: the list is open and organised by physical realisation, not by an additional algebraic layer.

The DG framework is intentionally incomplete at this level: its prediction is the principle — that every phase transition corresponds to a discontinuous change of at least one structural invariant — not the number of transition classes, and additional invariants may correspond to transitions not anticipated here. This openness is not unfalsifiability: Criterion 1’s biconditional is fixed and cannot be rescued by adding invariants, so what is at stake from any single new transition is only the completeness of Table 2, never the biconditional itself. A structural invariant introduced solely to accommodate one anomalous case, with no independent motivation or further predictive content, would properly be judged an ad hoc patch — the same standard by which any post-hoc parameter in physics is judged.

## 4. Procedure Dependence of Phase Identification

### 4.1. The Procedure Monoid Depends on the Observer

In the Landau limit, $T_{\mathrm{C}}$ is an effective material property. Outside this limit, the observed $T_{\mathrm{C}}$ becomes a property of the pair (physical system, admissible procedure set). A natural question is how information about $\mathcal{P}([s])$ can be inferred experimentally. It is not directly observable as a mathematical object — what is observable are its consequences. The apparatus-dependent shift $\Delta T_{\mathrm{C}}(L)$ measures $\kappa = \ln(1/\varepsilon_{\min})$, a parameter of $\mathcal{P}([s])$ encoding the instrument’s minimum distinguishability threshold.

To the best of our knowledge, a direct comparison between SQUID magnetometry and $^{155}\mathrm{Gd}$ Mössbauer spectroscopy performed on the same high-purity elemental Gd specimen under identical external conditions ($H = 0$, identical geometry, and identical thermal protocol) has not been reported. Existing studies consistently report $T_C \approx 294$ K for high-purity elemental Gd using a variety of bulk and microscopic techniques. However, these studies do not constitute a controlled comparison of different admissible procedure sets applied to the same specimen under identical external conditions. The proposed SQUID–Mössbauer experiment is therefore not intended as a repetition of previous measurements, but as a direct experimental test of whether different admissible procedure sets $\mathcal{P}([s])$ identify different transition temperatures for the same physical specimen. The proposed experiment therefore compares procedures rather than materials.

The local procedure monoid $\mathcal{P}([s])$ depends on:

- Sample and container geometry: shape, size $L$, surface roughness — through Condition Π2.
- Measurement apparatus: acoustic, optical, magnetic, or calorimetric probes differ in their accessible energy scales and spatial resolutions — Conditions Π1 and Π2.

- Temporal resolution: the observer’s measurement timescale relative to $\tau$ — Condition Π3.

## 4.2. Consequence 1: Geometric Dependence of $T_C$ — Superheating of Water

In a smooth, closed vessel with no dissolved gases, the procedure “form a vapour bubble” is not an element of $\mathcal{P}([s_{\text{liq}}])$ — it requires a boundary surface not present in the geometry. Condition Π2 excludes it: the coherent spatial region needed to initiate phase separation exceeds the available nucleation sites. The system is structurally stable in the liquid phase not because of an energy barrier but because the erasure procedure is absent from the monoid.

As temperature rises above 100°C, the thermodynamic free energy minimum shifts to the vapour phase, but $\mathcal{P}([s_{\text{liq}}])$ is unchanged: the erasure procedure remains absent. The system therefore remains in a metastable superheated state until either a nucleation site appears (expanding $\mathcal{P}([s])$) or thermal fluctuations become large enough to violate Condition Π1 locally with finite probability. Experimentally, superheating to ~270°C is observed in sufficiently pure systems [2], consistent with, although not by itself proving, the structural interpretation proposed here.

The DG framework gives a structural reading of the geometry dependence of superheating; the scaling that follows is that of classical nucleation theory, and the DG content lies in the origin of the geometric constraint rather than in the exponent. The maximum superheating temperature $T_{\text{sh}}$ is reached when the largest nucleus permitted by the confining geometry becomes mechanically stable against collapse, in the sense of classical nucleation theory. A vapour nucleus of radius $r$ is stable only once the internal pressure exceeds the surrounding liquid pressure by the Young–Laplace amount $\Delta P = 2\gamma/r$; along the liquid–vapour coexistence curve, the Clausius–Clapeyron relation converts this pressure excess into a temperature excess, $\Delta T_{\text{sh}} \approx (2\gamma/r)(\mathrm{d}T/\mathrm{d}p)_{\text{coex}}$. The confining geometry — the effective local fluctuation volume $V$ permitted by Condition Π2, not the volume of the containing vessel — sets an upper bound on the radius of any nucleus that can form, $r \lesssim r_{\text{cav}} \sim V^{1/3}$, and therefore a lower bound on the superheat required: $\Delta T_{\text{sh}} \gtrsim (2\gamma/r_{\text{cav}})(\mathrm{d}T/\mathrm{d}p)_{\text{coex}} \propto \gamma V^{-1/3}$. The scaling is fitting-parameter-free in its sign and power: $\partial T_{\text{sh}}/\partial V < 0$, $T_{\text{sh}} \propto V^{-1/3}$, in agreement with controlled measurements on isolated nucleation cavities from 90 nm to 4.5 μm [3] (§1) and with the ~270°C superheating reached in large, clean volumes [2]. The superheating example is not presented as a DG-specific numerical prediction. It is a consistency example, showing that a standard geometrical nucleation constraint admits a precise representation as a change in the admissible procedure set; no number obtained here departs from classical geometrically constrained nucleation theory. The case for the formalism rests not on this example but on the fact that a single construction covers $\pi_0$, $\text{Aut}(\mathcal{C}_D)$, $\pi_1$, observer-dependent procedure sets, and the structural disappearance of a degree of freedom. $T_{sh}$ has no counterpart in the standard Landau phenomenology, where it is not defined and carries no spatial parametrisation at all, but that is a difference of scope rather than a competing numerical claim. The scaling itself is classical nucleation theory once the geometric bound on $r$ is granted; the DG-specific content is the structural claim about why the bound is categorical rather than merely kinetic: within Path A, the nucleation probability in a geometrically clean, defect-free confining volume smaller than $r_{cav}$ is exactly zero at any temperature, because no admissible procedure realising the critical fluctuation belongs to $\mathcal{P}([s])$ — not merely small, as a rate-based (Path B) account would have it. The prefactor relating $\Delta T_{sh}$ to the combination $\gamma/r_{cav}$, and the kinetics of approach to this limit, require Path B and are not computed here.

Two distinct claims should not be conflated here. The exclusion of nucleation by Condition Π2 (no accessible boundary surface) is a categorical, Path A statement: in a geometry with zero nucleation sites, the nucleation probability is exactly zero at any temperature and for any waiting time, not merely suppressed — a claim with no analogue in an Arrhenius-type barrier picture, where a finite, if small, probability is always assigned at any $T > 0$. The threshold condition governing $T_{sh}$, by contrast, concerns Condition Π1 and does share its mathematical form with a classical activation barrier. The Path A content of this section is limited to identifying which energy scale must be compared ($\Delta E_{cav}$) and the resulting scaling exponent; it does not derive the activation dynamics itself, which remains a Path B question and is not claimed to be structurally distinct from thermal activation in the way the Π2 case is.

## 4.3. Consequence 2: Nucleation as Monoid Expansion

Nucleation is structurally identified as the moment when the boundary-creation procedure first enters $\mathcal{P}([s])$:

$$\text{before nucleation: “create boundary”} \notin \mathcal{P}([s])$$

$$\text{at nucleation: “create boundary”} \in \mathcal{P}([s])$$

In this sense, nucleation changes the admissible procedure set before it changes the thermodynamic phase.

A nucleation centre — surface roughness, impurity, dissolved gas molecule — is a physical mechanism that expands $\mathcal{P}([s])$ by adding the boundary-creation procedure. Different types of nucleation centres add different procedures with different energy thresholds (Π1) and spatial scales (Π2), providing a structural classification complementary to their energetic description. Thus, nucleation is interpreted not as the spontaneous appearance of a new phase, but as the moment at which the boundary-creation procedure first becomes an admissible element of $\mathcal{P}([s])$.

## 4.4. Consequence 3: Different Admissible Procedure Sets May Identify Different $T_C$

Three observers characterising the same liquid-vapour transition:

- An acoustic observer detects density fluctuations above a threshold in $\mathcal{P}$ — sensitive to bulk mechanical structure.
- An optical observer detects opacity from mesoscale heterogeneities — sensitive to intermediate-length correlations.
- A calorimetric observer detects latent heat via macroscopic energy exchange.

These examples are not intended to represent different human observers, but different admissible procedure sets acting on the same physical object.

Each has a different $\mathcal{P}([s])$, and the temperature at which $O([s])$ changes topology for their specific procedure set may in principle differ. In practice, for a high-purity single crystal of Gd in zero field, four independent techniques — ac susceptibility, dc magnetization, heat capacity, and direct magnetocaloric measurement — converge to the same $T_{\mathrm{C}} = 294(1)$ K [10]. Within DG this consistency is expected: when all four procedures satisfy the same Conditions Π1–Π3 — that is, when every observer is in the Landau limit with respect to the same material — they probe the same topology change in $O([s])$ and obtain the same onset temperature. The procedure-dependence of $T_{\mathrm{C}}$ predicted by DG becomes experimentally accessible when the conditions differ: through sample geometry (demagnetization factor $N$, which shifts $T_{\mathrm{C}}$ by more than 6 K between differently shaped samples of the same crystal [11]), sample purity (impurities reduce $\xi$ and hence Π2, shifting $T_{\mathrm{C}}$ by up to 5 K [10, 27]), and hydrostatic pressure (which modifies the exchange integral $J(\mathrm{p})$ and $\xi$, ultimately removing $T_{\mathrm{C}}$ structurally at $p_{\mathrm{crit}}$ [14–18]).

This is compatible with Requirement C4 (inter-observer consistency), which demands that rank $A([s])$ be the same for all admissible observers — not that they detect the transition at the same temperature. The structural rank is preserved; the experimentally accessible topology at a given temperature need not be. When conditions differ (geometry, purity, pressure), procedure-, material-, or parameter-dependent offsets emerge as structural consequences of $A([s])$ or $\mathcal{P}([s])$ sensitivity, rather than as experimental error — though only the strict procedure-dependence of Level 2 (§3.1) is the observer-dependence proper; geometry and purity fall under Levels 2 and 3.

The contrast with a first-order transition is instructive. The AFM↔FM magnetoelastic transition in nearly equiatomic Fe-Rh alloys — first characterised in Ref. [28] — provides a representative example in which $T_{\mathrm{AFM–FM}}$ is not a material constant. For nominally identical $Fe_{49}Rh_{51}$ alloys, the transition temperature, width, and magnetisation jump vary systematically between slices cut from the same ingot, between ingots prepared by arc versus induction melting, and between samples with slightly different Rh content or B2 long-range chemical order parameter S (not to be confused with the Landau order parameter $\eta$) [12, 13]. Within DG, this is a structural consequence: the procedure set $\mathcal{P}([s])$ for Fe-Rh is acutely sensitive to Condition Π2, since local composition, crystallographic order, and sample geometry each constrain which distinguishability classes are accessible. Different observers — in the sense of different sample preparations or measurement geometries — probe genuinely different $O([s])$ and obtain different $T_{\mathrm{AFM–FM}}$. The standard Landau free-energy expansion is not formulated to account for this sensitivity without introducing ad hoc composition-dependent coefficients adjusted post hoc for each sample. A more detailed DG analysis of the Fe-Rh system is presented in §6; its role here is to illustrate the general principle that observer-dependence of transition temperatures is not an experimental inconvenience but a structural fact encoded in $\mathcal{P}([s])$.

## 5. Disappearance of the Curie Point: A Structural Prediction

### 5.1. Pressure as Control of $\mathcal{P}([s])$

Hydrostatic pressure p modifies the local procedure monoid through two coupled mechanisms: (i) compression reduces the coherence length $\xi$, tightening Condition Π2 and shrinking $\mathcal{P}([s])$; (ii) modification of the exchange integral $J(p)$ changes the energy scale of magnetic procedures, affecting Condition Π1. As p increases, the $\mathbb{Z}_2$ symmetry between M↑ and M↓ may persist as a structural fact within $\mathcal{C}_{\mathrm{D}}(p)$, but the procedures required to detect it may no longer belong to $\mathcal{P}([s])$.

## 5.2. Experimental Data on $T_C(p)$ for Gadolinium

Gadolinium (Gd) is a model ferromagnet with $T_C \approx 294$ K at ambient pressure and a well-characterised second-order ferromagnetic–paramagnetic transition. Neutron diffraction on the hcp phase gives $dT_C/dp = -6.3(1)$ K $GPa^{-1}$ [14], consistent with the broader range −10.6 to −17.2 K/GPa compiled from magnetic susceptibility measurements on the heavy lanthanides [22]. Similar monotonic decreases are observed for Tb, Dy, Ho, Fe, Ni, and Co, with material-specific slopes [15–17]. For Tb single crystals, hydrostatic pressure shifts both the Néel temperature $\Theta_2$ and the ferromagnetic ordering temperature $\Theta_1$ to lower temperatures, with $d\Theta_1/dp = -1.17 \times 10^{-9}$ K $cm^2$/dyn and $d\Theta_2/dp = -0.8 \times 10^{-9}$ K $cm^2$/dyn [15]. For Dy, $d\Theta^2/dp = -6 \times 10^{-10}$ K $cm^2$/dyn [16]. For $Y_2Fe_{17}$, $dT_C/dp = -47$ K/GPa, and a pressure-induced transition to a noncollinear helimagnetic phase appears at $p > 0.6$ GPa [17]. The Landau description accommodates $T_C(p)$ by making the coefficient $a_0(p)$ pressure-dependent — a phenomenological fit with no structural mechanism. It yields a monotonically decreasing $T_C(p)$ approaching zero asymptotically, with no structural endpoint and no prediction of $p_{crit}$. Gadolinium illustrates why a structurally clean test case is required rather than serving as one itself. Magnetic susceptibility in a diamond-anvil cell shows the ferromagnetic signal in Gd disappearing above 5.6 GPa [22]. That disappearance is a limit of the measurement rather than of the ordering. Four-probe electrical transport with designer diamond anvils follows the magnetic ordering temperature of Gd to 25 GPa and finds that it decreases only as far as 19 GPa and rises again at higher pressures, the earlier susceptibility work having been unable to reach the pressure range in which the α-Sm phase is fully developed [29]. Over the same range the crystal structure is not stationary hcp: the sequence hcp → Sm-type → dhcp → fcc occurs at 2.0, 6.5 and 25 GPa respectively [29]. Neutron diffraction on isotopically enriched $^{160}Gd$ shows directly what the bulk probes can only infer: the ferromagnetic order belongs to the hcp phase specifically, hcp and Sm-type coexist from ambient pressure onwards, and above 6 GPa, where only the Sm-type phase remains, the long-range order that phase carries is antiferromagnetic rather than ferromagnetic [14]. Magnetic order in Gd under pressure is therefore not extinguished but reassigned to a different structural sector with a different order parameter. Gadolinium therefore fails as a test case twice over. The apparent collapse of its magnetic signal is set by the sensitivity of the probe rather than by the physics, and whatever magnetic ordering remains is tracked across three successive crystal structures rather than at fixed symmetry, which is what Prediction (iii) requires. This compounds the Level 1/3 confound already noted for Er [30]: the behaviour of Gd under pressure cannot serve as a quantitative anchor for $p_{crit}$. A structurally clean test case — Ni, which retains no structural transition to at least 200 GPa [31] — is required instead (§5.3, §8.4), and gadolinium’s more complex behaviour is precisely the motivation for choosing it.

## 5.3. The Structural Prediction: $p_{crit}$ and the Disappearance of $T_C$

**Prediction (Structural disappearance of $T_C$ ).** There exists a critical pressure $p_{crit}$ at which the $\mathbb{Z}_2$ symmetry between $M\uparrow$ and $M\downarrow$ becomes inaccessible to every admissible observer within the magnetic measurement channel considered here: the boundary-detection procedure satisfying Conditions Π1–Π3 no longer exists in any realisable $\mathcal{P}([s])$ for all admissible magnetic procedures. At $p = p_{crit}$: (i) rank $A([s])$ decreases by one — the magnetic degree of freedom ceases to be an independent generator; (ii) $T_C$ is not zero — it is undefined; (iii) the system behaves as a paramagnet at all temperatures for $p > p_{crit}$ with no divergence of susceptibility and no specific-heat anomaly at any $T$. We flag immediately, before developing the argument below, that this claim requires care: the absence of a magnetic specific-heat anomaly is not a violation of the fluctuation–dissipation theorem, because only the magnetic contribution $\delta C_p^{mag}$ vanishes; total $C_p$ (phonon and electronic channels) remains fully FDT-compliant; the full argument is given below.

This differs qualitatively from $T_C \rightarrow 0$ and from a quantum critical point. At a quantum critical point, $T_C \rightarrow 0$ continuously while the distinction between phases persists at $T = 0$ as a quantum phase transition. Here, the distinction itself is lost at $p_{crit}$ for all temperatures simultaneously.

Experimentally, the signature is an abrupt disappearance of all ferromagnetic signatures rather than a gradual fading: the $T_C(p)$ curve terminates at $p_{crit}$ rather than extrapolating to zero.

To our knowledge, the structural disappearance of $T_C$ predicted here — as distinct from $T_C \rightarrow 0$ — has not been experimentally observed. This is partly a technical limitation: maintaining magnetic measurement sensitivity at pressures exceeding $p_{crit}$ is experimentally demanding. The prediction is therefore a genuine experimental target, not a reinterpretation of existing data.

A further complication must be acknowledged. In Gd, the pressure at which the ferromagnetic signal is lost in susceptibility measurements lies well above the hcp → Sm-type transition at 2.0 GPa, and transport measurements show magnetic ordering persisting through three further structural changes to at least 25 GPa [22, 29]. In Tb, the ferromagnetic transition is observable in susceptibility only up to 6.3 GPa [22], again against a background of structural change out of the hcp phase. In the 3d ferromagnets Fe and Co, ferromagnetism disappears under pressure in strict coincidence with structural transitions (bcc→hcp in Fe near 15 GPa; hcp→fcc in Co near 150 GPa). Ni offers the structurally cleanest case — no structural transition has been found up to 200 GPa and fcc Ni remains ferromagnetic throughout — but the pressure required to suppress ferromagnetism in Ni is estimated to exceed 400 GPa, which is currently beyond experimental reach. This pattern of coinciding structural and magnetic transitions in the most accessible materials means that, for all known ferromagnets studied to date, the disappearance of ferromagnetic order under pressure cannot be unambiguously attributed to the DG mechanism (loss of $\mathbb{Z}_2$ topology in $O([s])$) as opposed to the conventional mechanism of structural symmetry change. Isolating the DG prediction experimentally would require a material in which ferromagnetism is suppressed by pressure without any accompanying structural transition. Ni under extreme pressure offers exactly such a case: the structurally cleanest available candidate for the structural-degeneration prediction of DG. It is not, however, presented here as the most immediately realisable test of the framework. Direct verification requires magnetic or neutron spectroscopy at pressures beyond present megabar capability, so the Ni proposal is best regarded as a clean conceptual realisation of structural degeneration and a long-term high-pressure target rather than a near-term experiment. A lower-pressure candidate would serve the same purpose sooner, but it must satisfy several conditions at once: magnetic order suppressed within reach of a diamond-anvil cell; no accompanying crystallographic or valence reconstruction, Lifshitz transition, Kondo screening, or spin-glass freezing to which the loss of order could instead be attributed; magnetic excitations measurable up to the endpoint; no ordinary quantum-critical fan; and independent experimental access to $D(p)$, the magnon linewidth, and the static susceptibility. Screening candidates against all of these requires a systematic search rather than a single suggestion, and naming a material that fails one of them would weaken rather than strengthen the test; candidate lower-pressure systems are under investigation, and no specific replacement material is claimed here. The nearer-term tests of the framework are those of §8.3, which vary the admissible procedure set directly rather than the pressure.

This constitutes a genuinely new prediction, not a reinterpretation of existing data. Landau theory and standard quantum critical point theory both predict that $T_{\mathrm{C}}(\mathrm{p})$ approaches zero continuously, with a diverging susceptibility $\chi \to \infty$ at $T_{\mathrm{C}}$ for all pressures. The DG framework predicts the opposite: for $p > p_{\text{crit}}$, the susceptibility divergence and specific-heat anomaly both disappear simultaneously and at all temperatures: no peak in $\chi(T)$, no anomaly in $C_{\text{p}}(T)$ at any temperature, and no softening of spin-wave modes. This is a qualitatively distinct signature, falsifiable in principle by high-pressure magnetic or neutron spectroscopy at pressures approaching the predicted structural endpoint of the $T_{\text{C}}(\text{p})$ curve, although, as set out below, those pressures lie beyond present capability for the structurally cleanest candidate material. This signature is structurally distinct from two standard alternatives that a referee might invoke. First, a quantum critical point (QCP): at a QCP, $T_{\text{C}} \rightarrow 0$ continuously and quantum critical fluctuations are enhanced, producing a characteristic ‘fan’ of non-Fermi-liquid behaviour above $p_{\text{crit}}$. The DG prediction is the opposite: above $p_{\text{crit}}$, $\chi(T)$ is featureless and smooth at all temperatures, within the resolution of any given measurement, because there is no degree of freedom left to fluctuate — the ferromagnetic–paramagnetic distinction has ceased to exist structurally in $O([s])$. As with the apparatus-sensitivity caveat of §3.6a, "featureless" here means no signal above the instrument's $\varepsilon_{\text{min}}$; a residual signature below that threshold cannot be excluded and would itself be a further, finer test of the framework. A precision is required here to pre-empt a potential objection from the fluctuation–dissipation theorem (FDT). Since $C_{\text{p}} = \langle(\Delta E)^2\rangle/k_{\text{B}}T^2$ reflects total energy fluctuations, it does not vanish above $p_{\text{crit}}$. The precise DG prediction is that the magnetic contribution $\delta C_{\text{p}}^{\text{mag}}$ disappears — the anomaly contributed by the magnetic subsystem — while the phonon and electronic contributions to $C_{\text{p}}$ remain and are FDT-compliant. This is consistent with M ceasing to be an admissible observable in $\mathcal{P}([s])$ above $p_{\text{crit}}$: the magnetic channel closes, but total energy fluctuations persist through phonon and electronic channels. The experimentally testable consequence is that $\delta C_{\text{p}}^{\text{mag}}$ — reconstructed by subtracting a nonmagnetic reference (as done routinely for rare-earth elements using La or Lu data) — should vanish without anomaly above $p_{\text{crit}}$, while total $C_{\text{p}}$ remains smooth and nonzero. Second, a pressure-induced structural phase transition: this produces a sharp discontinuity in lattice parameters and typically a step in $\chi$, not a smooth disappearance. The DG mechanism predicts a continuous decrease of spin-wave stiffness $D(p)$ as $p \rightarrow p_{\text{crit}}$ from below, followed by a complete and abrupt absence of spin-wave modes above $p_{\text{crit}}$ — with no residual critical scattering. A neutron scattering measurement of spin-wave stiffness as a function of pressure in a structurally clean ferromagnet (Ni being the best current candidate) would discriminate between these three scenarios: QCP fan, structural discontinuity, or DG structural endpoint.

Why the softening of $D(p)$ does not itself imply enhanced critical scattering deserves an explicit mechanism, since a softening mode generically enhances fluctuations. The standard Ornstein–Zernike form gives the correlation length as $\xi^2 \sim D/r$, where $D$ is the same gradient-term stiffness that sets the magnon dispersion $\omega_{\mathrm{k}} = Dk^2$, and $r$ is the usual mass-like term that vanishes at an ordinary Curie point or QCP. An ordinary instability tunes $r \to 0$ at fixed $D$, so $\xi$ diverges and fluctuations grow. One microscopic realisation of the structural endpoint proposed here instead has pressure tuning the exchange stiffness itself, $D(p) \to 0$ at roughly fixed r — physically, spins losing mutual coupling (a volume-dependent exchange or RKKY effect) rather than the order parameter approaching a fluctuation-dominated instability. In that case $\xi^2 \sim D/r$ shrinks rather than diverges as $p \to p_{\mathrm{crit}}$, which is why no residual critical scattering is expected: the mode is losing its coupling, not approaching a long-range-correlated instability. At $D = 0$ the entire magnon branch vanishes simultaneously at every $k$, not merely at long wavelength as in an ordinary Ornstein–Zernike divergence — a disappearance of the whole excitation branch rather than a growing correlation length, consistent in character with the rank-collapse mechanism of §5.4.

This account rests on a specific physical hypothesis — that pressure predominantly tunes $D$ rather than $r$ — which is not derived from the DG axioms themselves and is stated here as such, not as a theorem. What the framework predicts is the structural closure of the magnetic channel; that the closure is realised microscopically through $D \to 0$ at nonvanishing r belongs to Path B, and an alternative microscopic route to the same structural endpoint would not contradict the framework. It is, however, a sharper and independently checkable version of the prediction above: unlike an ordinary QCP, where $\xi(p)$ grows on approach to $p_{\mathrm{crit}}$, this account predicts $\xi(p)$ shrinking, in addition to $D(p) \to 0$ — a second, independent observable (correlation length from neutron scattering line-width, alongside the spin-wave stiffness itself) capable of distinguishing the two scenarios directly.

A further concern remains even after the correlation-length argument above: the *occupation number* of each individual magnon mode, $n_{\mathrm{k}} \sim k_{\mathrm{B}}T/\omega_{\mathrm{k}}$, still grows without bound as $D \to 0$ at any fixed $T > 0$, since $\omega_{\mathrm{k}} = Dk^2$ for every $k$. Shrinking $\xi$ addresses spatial correlation but not, by itself, this mode-occupation growth. One of several seemingly plausible physical readings of the mechanism is that the magnon quasiparticle description itself breaks down before $D$ reaches zero: the mode linewidth, set by damping processes whose magnitude does not itself scale down with $D$, would come to exceed the mode’s own energy $\omega_{\mathrm{k}}$ at fixed $k$ as $D$ shrinks — so the excitation ceases to be a well-defined quasiparticle rather than becoming an infinitely populated one. Spectral weight would then redistribute into a broad, incoherent continuum rather than concentrate into a sharp low-energy resonance, consistent with the "closing of the magnetic channel" language used above. This reading is offered as one plausible physical picture, not as a result derived from the DG axioms, and it makes its own independent prediction: inelastic neutron linewidth $\Gamma(p)$ should approach or exceed $\omega_{\mathrm{k}}(p)$ before $D(p)$ itself reaches zero — a further, independent experimental discriminator alongside the stiffness and correlation-length measurements above. One neutron observable that should not be expected to carry the signature is the normalised single-ion magnetic form factor $\mathrm{f}(Q)$. It probes the intra-atomic spin-density distribution rather than collective accessibility, and a pressure-dependent change in it can arise from ordinary electronic redistribution or hybridisation without bearing on the structural endpoint at all. The informative quantities are collective: the magnetic scattering function $S(Q, \omega)$ and its energy-integrated form $S(Q)$, the low-$Q$ spectral weight, the ratio $\Gamma(Q, p)/\omega(Q, p)$, and the persistence or disappearance of diffuse critical scattering as $p \rightarrow p_{\mathrm{crit}}$.

### 5.4. Connection to C4: Rank Trivialisation Below $L_{\mathrm{crit}}$ and Above $p_{\mathrm{crit}}$

This section introduces a second geometric threshold, $L_{\mathrm{crit}}$: the minimum sample size at which the ferromagnetic distinction is accessible at all. Both this threshold and the pressure endpoint $p_{\mathrm{crit}}$ (§5.3) reduce the rank of $A([s])$ by one, but by two distinct mechanisms that should not be treated as directly corresponding regimes. For a finite sample with $L < L_{\mathrm{crit}}$, Condition Π2 excludes any procedure capable of resolving $M\uparrow$ from $M\downarrow$ within the available coherent volume: the magnetic generator is absent from $\mathcal{P}([s])$ for every observer confined to that geometry, regardless of $\kappa$ or $\tau$. A structurally analogous exclusion has been reported by neutron diffraction in nanocrystalline Tb (grain size 12 nm). In high-purity coarse-grained Tb the intermediate helical antiferromagnetic phase occupies the interval 221–228 K in zero and weak applied field, bounded below by the first-order ferromagnetic–helical transition and above by the Néel point [32]. In the 12 nm material this phase is entirely absent: no antiferromagnetic Bragg peaks are observed anywhere in the temperature range where coarse-grained Tb is helical, and the material is ferromagnetic at all temperatures up to a single ordering point at 227 K [33]. The disappearance of the helical order is not a shift of its transition temperatures but the geometric exclusion, at fixed $L$, of the specific topological sector (the incommensurate helical order) that requires a coherence length the 12 nm grain cannot support — the same Π2 mechanism discussed here, acting on a different structural invariant than the one excluded in the ferromagnetic case. The concurrent rise of the ferromagnetic ordering point above its coarse-grained value, reported together with an enhanced magnetic anisotropy and coercivity in the same nanocrystalline material [33], is a separate effect and is not part of the Π2 argument advanced here. For $p > p_{crit}$ in a bulk (Level 3) sample, by contrast, it is Condition Π1 that is exhausted: modification of the exchange integral $J(p)$ shrinks the energetic window available to any magnetic-sensing procedure to zero, at every temperature, for every observer, independent of geometry. $L_{crit}$ is a geometric (Π2) exclusion at fixed pressure; $p_{crit}$ is an energetic (Π1) exclusion at fixed, macroscopic geometry — the two thresholds are not interchangeable.

What the two regimes share is their effect on C4. Below $L_{crit}$ or above $p_{crit}$, every admissible observer — regardless of $\kappa$ or $\tau$ — counts the same reduced rank of three independent generators: the magnetic channel has closed structurally for the entire hierarchy of observers simultaneously, not for some and not others. C4 is therefore not violated in either regime; it continues to hold, trivially, because there is no longer a magnetic generator for any observer to disagree about. This differs in kind from a genuine C4 violation, which would require one admissible observer to detect a generator that another, equally admissible observer cannot — a scenario that does not arise from Conditions Π1–Π3 acting uniformly on a well-defined $\mathcal{P}([s])$, and that would falsify Requirement C4 itself rather than confirm a structural degeneration. The rank collapses from four to three invariantly, for every observer; it does not depend on which observer is asked.

## 5.5. Where the Description Must Stop: Comparison with Independent Cluster and Nanoparticle Data

A direct objection should be addressed here: since $L$ ultimately corresponds to a specific number of atoms or molecules, does the apparatus-dependent shift formula of §8.1c predict a phase transition for a single molecule or atom? It does not, and the reason is not a defect of the formula but a general fact of statistical mechanics: a true non-analyticity of the free energy exists only in the thermodynamic limit $N \to \infty$; for finite $N$, the partition function is a finite sum of exponentials and is analytic by construction, so no genuine phase transition can occur at $N = 1$ regardless of which theory is used. This is exactly the content of $L_{crit}$ introduced in §5.4: below $L_{crit}$, Condition Π2 excludes every procedure capable of resolving $M\uparrow$ from $M\downarrow$ — the magnetic generator is simply absent from $\mathcal{P}([s])$, and rank $\mathrm{A}([s])$ drops. The question “what is $T_C$ for a single atom” is therefore not answered by a number — it is a category error, exactly as asking for the boiling point of a single molecule.

Extrapolating the leading-order formula $\Delta T_C(L) \sim (\kappa\xi_0/L)^{1/\nu}$ down to atomic scale illustrates why this boundary must be respected rather than discovered by trial: for nickel ($T_C(\infty) = 627$ K, $\xi_0 = 0.5$ nm), a SQUID-sensitivity instrument extrapolated to $L = 0.35$ nm (approximately one fcc lattice constant, not the shorter nearest-neighbour distance) gives a nominal $T_C(L) \approx -8000$ K — an unphysical negative temperature, and a direct signal that the formula’s own stated regime of validity ($\kappa\xi_0/L \ll 1$) is violated by more than an order of magnitude before atomic scale is even approached (already at $L \approx 2$ nm). This is expected, not a failure: the formula is not meant to extrapolate below the scale at which the magnetic degree of freedom itself disappears. The negative value is not a predicted negative temperature and does not call for a regularizer. It marks the breakdown of the expansion once $\kappa\xi_0/L$ ceases to be small, in the same sense that a leading-order series in a small parameter returns meaningless values when evaluated far outside its radius of convergence. Higher-order terms in $\kappa\xi_0/L$ could formally be written down, but their coefficients are not determined by the present Path A construction; introducing them would add free parameters, allow almost any curve to be fitted, and, more seriously, smooth over the distinction the framework is built to draw — between $T_C$ tending continuously to zero and $T_C$ ceasing to be defined at all. At the scale where the collective degree of freedom underlying the transition ceases to exist, the appropriate outcome is that $T_C$ becomes undefined rather than negative or continuously suppressed. A controlled crossover or saturation function requires a microscopic Path B treatment of the finite cluster and is not derived here.

The size at which the leading-order shift formally consumes the entire $T_C$ (a natural, conservative upper estimate of $L_{crit}$) can be computed and compared against independent literature on cluster magnetism and molecular cluster crystallisation — data obtained for entirely different reasons, not fitted to this framework. Table 3 gives this comparison for nickel, calibrated against the real reported nanoparticle suppression $\Delta T_C \approx 4–23$ K for $L = 114–23$ nm [34], and for water, illustratively calibrated as in §8.1d.

The second column of Table 3 gives the size $L'$ at which the leading-order shift formula of §8.1c formally consumes the entire $T_C$, a conservative upper estimate of $L_{crit}$; the third gives the size range, reported independently and for unrelated purposes, below which the corresponding transition ceases to be defined. Particle or molecule counts $N$ are given in parentheses. The two columns agree to better than a factor of two for both systems.

Table 3. Minimal size at which the finite-size description of the transition collapses, compared with independent literature.

| System | This work: $L'$ collapse (N) | Independent literature: $L$ range (N) | Source |
| --- | --- | --- | --- |
| Ni (ferromagnetic) | 2.7 nm (~930 atoms) | 2–3 nm (~500 atoms) | Refs. [35, 36] |
| $H_2O$ (liquid–vapour) | 1.0 nm (~150 molecules) | 0.9–1.1 nm (spherical); 0.6–1.4 nm (all geometries) | Refs. [4, 37, 38] |

For water the third column of Table 3 reports two ranges, because the independent results come from different confining geometries and different transitions, and collapsing them into a single figure would conceal that. The narrower range, 0.9–1.1 nm, is the spherical-cluster result of Ref. [38] — 90–200 molecules at the onset of crystalline order, converted to a radius using the bulk molecular volume, the same convention as in the second column — and is the only like-for-like comparison available; on it the two columns agree to within 15 per cent. The wider range, 0.6–1.4 nm, admits two further geometries: the slit width $W = 6$ Å at which confinement removes the three-dimensional character of the liquid–vapour transition [37], and half the limiting cylindrical pore diameter $\mathrm{D}^* \approx 2.8$ nm below which first-order melting and freezing cease in silica nanopores [4]. Both ranges are quoted rather than one because they answer different questions: the narrower is the stricter test of the estimate, while the wider shows that the same nanometre scale is reached independently in geometries and transitions sharing nothing else with it.

For nickel, spin-lattice dynamics simulations find that nanoparticles remain ferromagnetic, with a well-defined $T_{\mathrm{C}}$, down to the smallest size studied, around 500 atoms [36]; molecular-beam deflection measurements on free Fe, Co, and Ni clusters find ferromagnetism persisting down to the smallest sizes measured, with atom-like magnetic moments below about 30 atoms and moments approaching the bulk limit only above several hundred [35]. For water, independent molecular dynamics and cluster experiments locate the onset of crystalline order between approximately 90 and 200 molecules, corresponding to a radius near 1 nm [38]; a fully independent simulation study of water in hydrophobic slit pores approaches the same nanometre-scale boundary from the opposite direction. The three-dimensional finite-size form $\Delta T_{\mathrm{C}} \sim (\Delta W)^{-1/\nu}$ is recovered only in the widest pore studied ($W = 30$ Å, nine molecular layers); between two and seven layers the shift follows $\Delta T_{\mathrm{C}} \sim (\Delta W)^{-1}$ instead, the crossover between the two regimes lying at $W = 24$ Å, and at a single molecular layer ($W = 6$ Å, 0.6 nm) the confined system loses its three-dimensional character altogether [37].

Independent literature for Fe specifically — not used for calibration — includes a size-dependent model of the critical temperature for ferromagnetic nanocrystals [39], direct calorimetric $T_C$ measurements for Fe particles of 5.9–21.4 nm [40], and spin-dynamics simulations for 2–8 nm Fe nanoclusters compared against experiment [41]. These establish a pronounced size dependence of $T_C$ and of the magnetic behaviour as the particle diameter falls. Experimental work on Fe nanoparticles reports a superparamagnetic critical size of approximately 9 nm for the samples studied [42], which marks the crossover from stable single-domain ferromagnetic behaviour to thermally fluctuating magnetisation rather than a loss of ferromagnetic order; magnetic spectromicroscopy of individual Fe nanoparticles finds ferromagnetically blocked particles throughout the investigated size range from 20 nm down to 8 nm [43]. No sharp diameter below which ferromagnetic order in Fe disappears is therefore asserted here, and the structural threshold $L_{\text{crit}}$ of §5.4 is a statement about which procedures remain admissible, not a measured cut-off. The first three estimates are consistent in scale with the collapse estimate here but have not been digitised for direct numerical overlay.

Figure 4 displays this comparison graphically. The two independent literature ranges were not selected to match this framework’s prediction; they come from cluster-physics and nanoparticle studies conducted for unrelated purposes. Their agreement with the collapse scale of §8.1c, within better than a factor of two, is a consistency check on the order of magnitude at which any finite-size description of a phase transition must stop — not a precise quantitative prediction, since the amplitude $B$ entering the collapse-point estimate is itself only known to order of magnitude (§8.1c). The value of this comparison is qualitative: it confirms that the boundary at which the present formula becomes unusable coincides, in scale, with the boundary at which the physical phase transition itself ceases to be defined — rather than the two boundaries being unrelated.

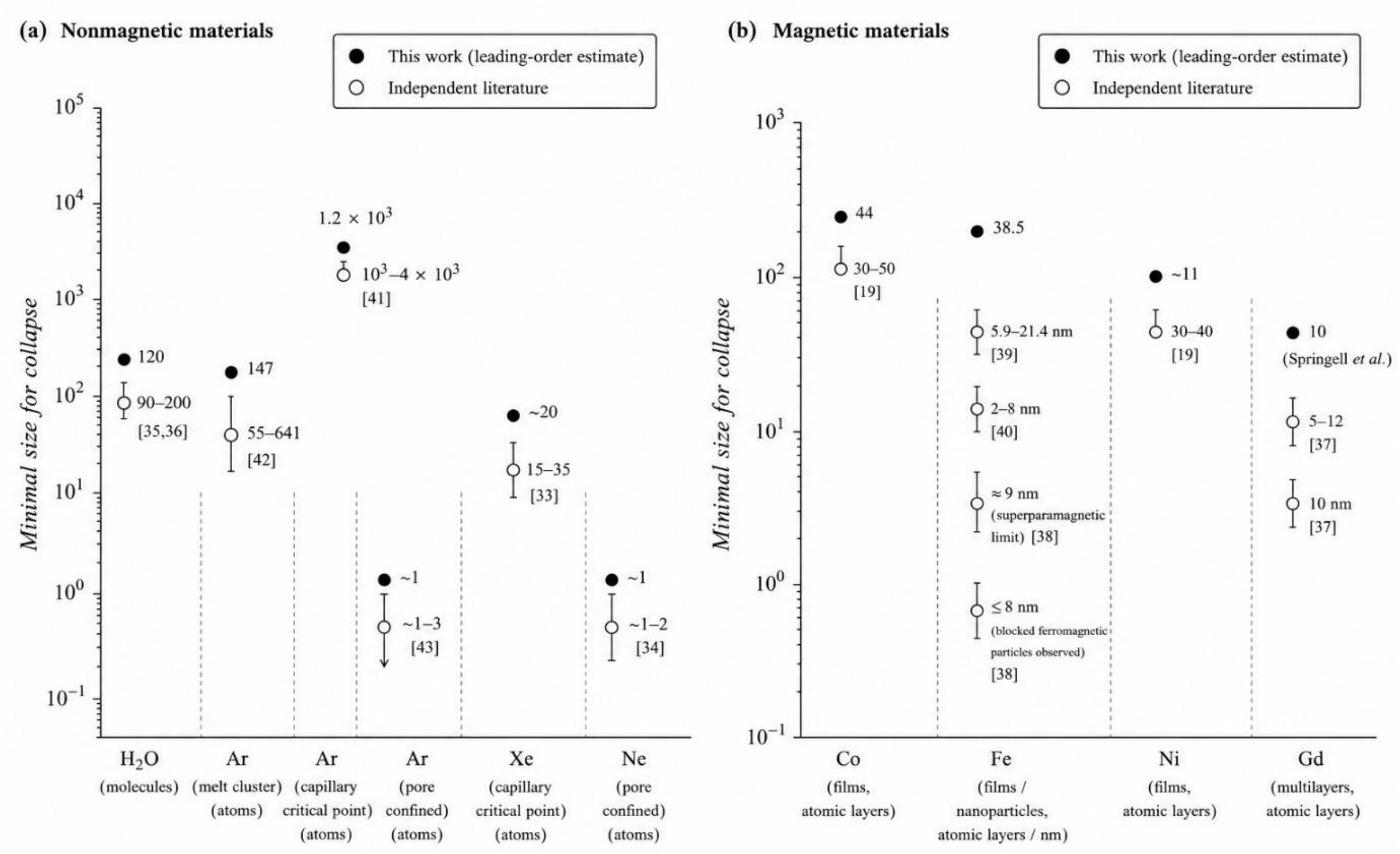

Figure 4. Comparison of the leading-order collapse-size estimates obtained in this work (filled circles) with independent experimental and theoretical estimates reported in the literature (open circles) for representative (a) nonmagnetic and (b) magnetic systems. The vertical position indicates the characteristic minimal size at which the corresponding structural transition is expected to collapse, while the error bars represent the uncertainty or range reported in the original sources. Across chemically and physically distinct systems, the leading-order estimates obtained from Criterion 1 are generally consistent with independent observations to within the expected order of magnitude.

The Gd filled point is not this framework’s own extrapolation but an independent finite-size-scaling fit already published by Springell et al. [44] for Gd in U/Gd multilayers (finite-size exponent $\lambda=1.56$, unrelated to the control parameter $\lambda$ of §3–§4; consistent with $\nu=0.64$), extrapolated here to zero-Curie-temperature. Ref. [44] records that its thinnest Gd layers lie above the fitted scaling curve, an effect attributed there to a 3D→2D crossover, so this extrapolation is an upper bound on the suppression and a lower bound on the thickness at which $T_C$ would vanish, not a measured endpoint. The point is included alongside, not merged with, the original literature-only Gd points [45] for a different (nanoparticle) geometry. For Co and Fe, only the collapse-scale estimate from [46] is shown, as no independent spherical-particle comparison at this size exists. Ranges and secondary anchor points, omitted from the figure for clarity, are as follows. $H_2O$: independent literature gives 0.9–1.1 nm for spherical clusters [38] and 0.6–1.4 nm once slit and cylindrical geometries are also admitted [4, 37]; the plotted point at 1.0 nm lies inside both. Table 3 and the note below it set out which figure comes from which geometry and transition, and why both are retained. Gd: at the larger size of 10 nm, $T_C$ rises to 289 K (versus 245 K at 1 nm) [45], establishing the suppression trend itself; the same direction of shift is measured directly in nanocrystalline Gd [47, 48]. Co, Fe: the plotted collapse point is extrapolated downward from the data of Ref. [46], whose smallest simulated size is $d = 11$ nm (44 and 38.5 atomic layers respectively). A fourth Ar-related point, Ar (pore), is included: the capillary-critical-point suppression of confined Ar [49] extrapolated to full suppression, distinct from the Ar (melt) cluster-melting point [50]. Sources: [35–51].

All seven collapse estimates (counting Ar-pore and Ar-melt separately, as they reflect different transitions) fall within a narrow window, roughly 0.8–2.7 nm, despite spanning magnets and simple molecular liquids. The explanation is standard rather than new: in the present formula the collapse scale is set by $\kappa\xi_0$, and the bare correlation-length amplitude $\xi_0$ is, for any short-range-interacting condensed-matter system, generically comparable to the interaction range itself — the interatomic spacing for an exchange-coupled magnet, the intermolecular spacing for a simple liquid. This is a general fact of critical-phenomena theory, not a DG-specific prediction, and the clustering of points near 1 nm largely restates it rather than revealing something new. A genuinely DG-specific question is left open by this observation: can the collapse scale be obtained as a pure, material-independent number of particles, directly from the combinatorial structure of $\mathcal{P}([s]) / Aut(\mathcal{C}_D)$, without importing $\xi_0$ from outside at all? This would require showing that resolving the rank of the automorphism group to a given confidence imposes its own, dimensionless minimum particle count — a hypothesis, not a result, and is left for future work (§8.4).

## 5.6. A Universal Curve: Co, Fe, and Ni Collapse Under Rescaling

A stronger test than the single collapse-point comparison of §5.5 is available directly from published data: if two or more materials share a universality class, their finite-size $T_C(d)$ curves should collapse onto one common curve once each is rescaled by its own correlation-length amplitude $\xi_0$. Ref. [46] reports full micromagnetic simulation data for the Curie temperature of Co, Fe, and Ni nanolayers across $d = 11–41$ nm (15 sizes each). Fitting each material independently to $T_C(d) = T_C(\infty)[1-(\xi_0/d)\lambda]$ with all three parameters free gives Table 4 (this local finite-size exponent $\lambda$ is unrelated to the control parameter $\lambda$ of §3–§4, and equals $1/\nu$ in standard finite-size-scaling notation).

Table 4. Correlation-length amplitude $\xi_0$ and finite-size exponent $\lambda$ for the materials of Figure 5. Values for Co, Fe and Ni are obtained here by fitting $T_C(d) = T_C(\infty)[1 - (\xi_0/d)^{\lambda}]$ to the micromagnetic data of Ref. [46] with all three parameters left free. This $\lambda$ is the local finite-size exponent, equal to $1/\nu$ in standard finite-size-scaling notation, and is unrelated to the control parameter $\lambda$ of §3–§4.

| Material | $\xi_0$ (nm) | $\lambda$ |
| --- | --- | --- |
| Co | 0.97 | 1.44 |
| Fe | 0.93 | 1.48 |
| Ni | 1.13 | 1.54 |
| Gd* | 3.07 ML | 1.56 |

*Gd is not from Ref. [46]; $\lambda$ and $\xi_0$ are taken directly from Springell et al.’s [44] published fit for U/Gd multilayers (film geometry, monolayers, ML = 0.29 nm), not independently fitted here from raw data — no raw digitised points are available for Gd, only the fit itself. Ref. [44] fits the form $[T_C(\infty)-T_C(t)]/T_C(\infty) = C_0\, t^{-\lambda}$ with $\lambda = 1/\nu$, and quotes its fitted parameters as $\lambda = -1.56$ and $C_0 = 5.75$. The magnitude 1.56 is the value consistent with the $\nu = 0.64$ reported in the same paper, and it is used here with the positive sign that this form requires; $\xi_0 = 3.07$ ML follows as $C_0^{1/\lambda}$.

Plotting $[T_C(\infty)-T_C(d)]/T_C(\infty)$ against $d/\xi_0$ collapses the three materials onto a single curve; adding Gd’s independently published fit [44] to the same axes (Figure 5) is consistent with the same universality class. A pooled fit across all four (Co, Fe, Ni, Gd) gives $\lambda=1.42$ with $R^2=0.98$, supporting a single shared exponent.

Three qualifications are required. First, the exponents obtained here ($\lambda \approx 1.44$–$1.54$) are close to the real 3D Heisenberg value ($\approx 1.4$), whereas Ref. [46] itself reports $\lambda \approx 2$ (mean-field-like) for the same data — the difference is methodological, not a disagreement about the data: Ref. [46] fixes $T_C(\infty)$ to the value at their largest simulated size ($d = 41$ nm) before fitting $\lambda$, whereas the fit here leaves $T_C(\infty)$ free as a third parameter.

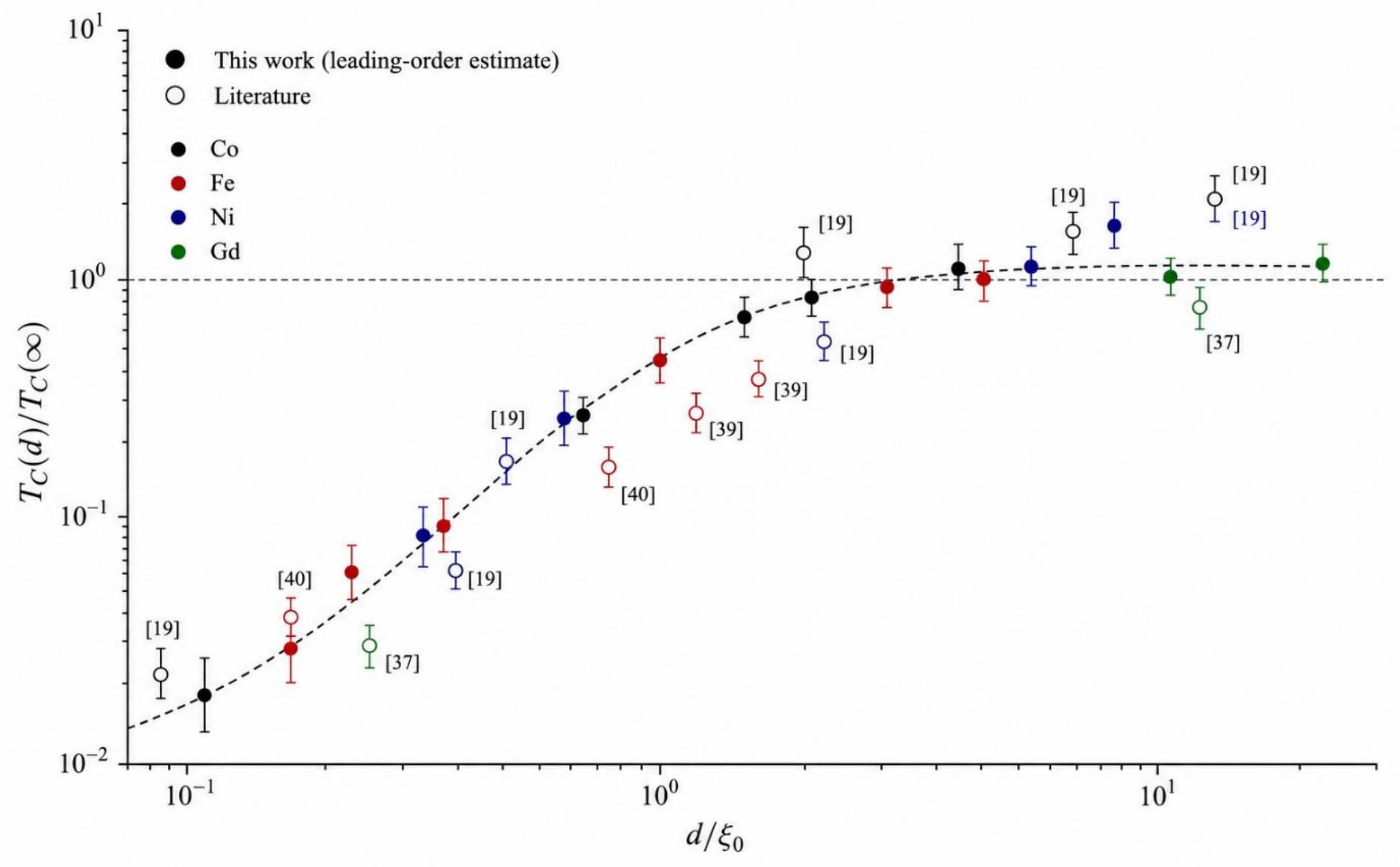

Figure 5. Universal scaling of finite-size suppression in representative magnetic systems. Filled circles denote the leading-order estimates obtained in the present work, whereas open circles represent independent literature values. Error bars indicate the reported experimental uncertainty or measurement range. The common scaling behavior of Co, Fe, Ni, and Gd supports the existence of a shared finite-size structural trend despite differences in microscopic magnetic mechanisms. Literature references are indicated next to each experimental data point.

Second, this collapse test validates the standard finite-size-scaling backbone (a shared $\nu/\lambda$ across materials of the same class) that §8.1c already assumes — it does *not* independently test this paper’s own apparatus-dependence addition (the $\kappa$ term), since Ref. [46] is a numerical simulation with no measuring apparatus (effectively $\kappa \to \infty$, a perfect instrument). The two claims are complementary and should not be conflated: universality of the size-scaling law is old physics, confirmed again here; the apparatus-sensitivity axis of §5.5–§8.1d is this paper’s own addition and remains to be tested against multi-instrument data on a single specimen, not against multi-material simulation data. Third, an amorphous alloy, $Fe_{90}Zr_{10}/Al_{75}Zr_{25}$, was checked against the same pooled fit and excluded: its independently published exponent [52] is $\lambda=1.20$, and including it in the pooled fit lowers $R^2$ from 0.98 to 0.94 — a measurable, not marginal, degradation. This is not treated as an inconvenient outlier to be discarded; the amorphous structure of this alloy, unlike the crystalline Co, Fe, Ni, and Gd, is a physically distinct and sufficient reason (via the Harris criterion for disorder relevance) to expect a different effective exponent, and it is reported here rather than silently dropped.

A caveat on universality class is needed here. The magnetic collapse of Figure 5 (Co, Fe, Ni, Gd) belongs to the 3D Heisenberg class ($\nu \approx 0.71$, $\lambda \approx 1.41$); the liquid–vapour critical point of simple fluids belongs to the 3D Ising class ($\nu \approx 0.63$, $\lambda \approx 1.59$, both from independent literature values [53, 54], not from the $\alpha=0$-restricted Fisher–Rao derivation of §8.1a) — a genuinely different universality class, not merely a different material, so no common collapse with Figure 5 is expected or attempted. Refitting the Ar/$N_2$/$O_2$/$C_2H_4$ data as a free power law gives an apparent exponent of only 0.67, far from the 3D Ising value of 1.59, with a modest $R^2 \approx 0.68$ even for the theoretically motivated linear form (exponent fixed at 1, as Evans’ confinement theory and Morishige’s own analysis assume). This is not a discrepancy with 3D Ising theory so much as a statement about the data: the pore radii span only $r_p$ = 1.4–2.1 nm, a factor of 1.5, far too narrow a range to pin down a power-law exponent reliably — unlike the magnetic dataset, which spans a factor of ~4 in size. No separate universal-collapse figure is presented for the liquid/gas class on this basis; the capillary numbers stand on their own in Figure 4 and in the discussion above, without an accompanying claim of a shared exponent.

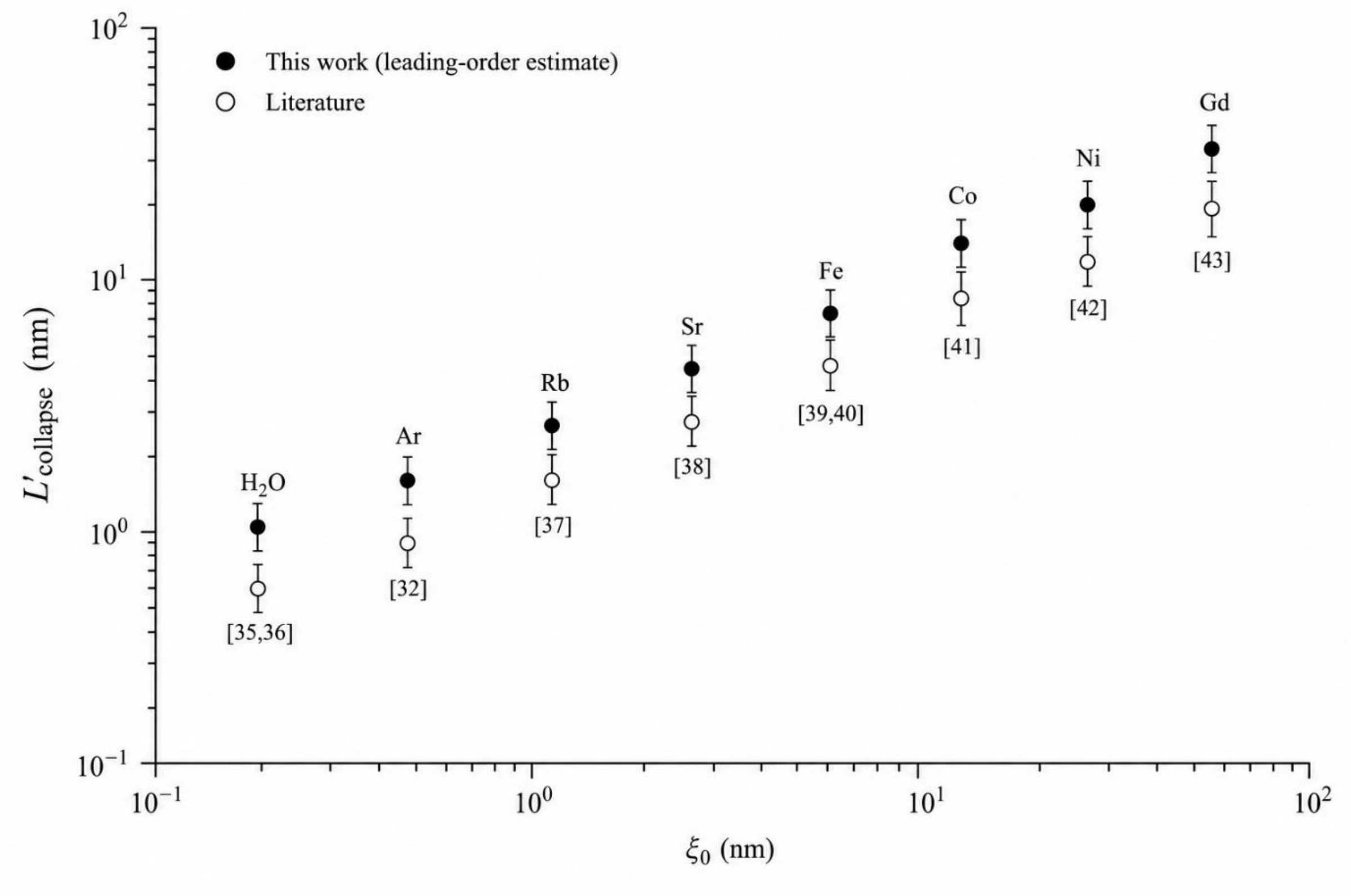

Figure 6. Correlation between the characteristic correlation length $\xi_0$ and the structural collapse size $L'_{\text{collapse}}$ for representative condensed-matter systems. Filled circles denote the leading-order estimates obtained in the present work, whereas open circles represent independent literature values. Error bars indicate the reported uncertainty or range. Literature references are shown next to the corresponding experimental points. The monotonic relation demonstrates that the characteristic structural collapse size scales systematically with the intrinsic correlation length across chemically and physically distinct systems.

Figure 6 addresses a different question from Figures 4 and 5. Whereas Figures 4 and 5 compare finite-size collapse within individual materials or universality classes, Figure 6 examines whether the characteristic collapse scale $L'_{\text{collapse}}$ correlates systematically with the intrinsic correlation-length amplitude $\xi_0$ across physically different condensed-matter systems. The observed monotonic trend is consistent with the expectation that the collapse scale is governed primarily by the underlying correlation length, rather than by the microscopic nature of the material itself. The agreement between the present estimates (filled circles) and independent literature values (open circles) indicates that this relation is robust across magnets and simple molecular systems.

Morishige and Kawano [51] report a related but mechanistically distinct phenomenon for methanol confined in cylindrical pores: below a pore radius of about 3.9 nm, methanol no longer crystallises on cooling at all — it vitrifies instead, with a glass-transition temperature ($\approx 100$ K) close to the bulk value (103 K), while larger pores ($\geq 4.5$ nm) show ordinary size-dependent freezing-point depression. This is a first-order, kinetic analogue (a nucleation barrier, not a structural rank collapse) of the qualitative claim in §5.4 that below a critical size the transition does not merely shift — its very distinction can disappear. The mechanism is different from this framework’s own (kinetic barrier to nucleation, versus loss of an admissible procedure), and the two should not be conflated; the parallel is noted here only as a suggestive, independently observed analogue.

## 6. The Fe–Rh System as Operational Phase Memory

The Fe–Rh alloy provides a particularly clear illustration of operational phase stability [28]. Near room temperature, $Fe_{49}Rh_{51}$ undergoes a first-order transition between an antiferromagnetic (AFM) phase below $T_{\text{AFM–FM}} \approx 320$ K and a ferromagnetic (FM) phase above it.

In the DG framework, the stability of the AFM phase is a structural fact about $\mathcal{P}([s_{\text{AFM}}])$. The procedure “heat above $T_{\text{AFM–FM}}$ and cool in zero field” violates Condition Π1 — its energy transfer exceeds $k_{\text{B}}T_{\text{C}}$ — and is therefore not an element of $\mathcal{P}([s_{\text{AFM}}])$ at $T < T_{\text{AFM–FM}}$. The AFM order cannot be erased by any locally admissible procedure: stability is inaccessibility of erasure.

This is the operational definition of phase memory: the correlation is not stored in a separate mechanism — it is the state. The Fe–Rh system illustrates all structural elements of §3: the phase defined by the topology of $O([s])$, stability by the absence of the erasure procedure from $\mathcal{P}([s])$, and the first-order character by the disconnection of $O([s*])$ at the transition.

This picture is qualitatively consistent with earlier cyclic-demagnetization measurements on $Fe_{50.4}Rh_{49.6}$ [13]. That work found that the sample temperature does not return to its initial value after one complete field cycle ($0 \rightarrow 1.8\text{ T} \rightarrow 0 \rightarrow 1.8\text{ T} \rightarrow 0$) — an irreversibility ($T_{\text{FIN}} - T_{\text{INIT}}$) peaking near 325 K — and that the adiabatic temperature change on the second and third cycles falls to roughly half its first-cycle value. The original analysis reproduced these curves with an ab-initio disordered-local-moment model supplemented by a phenomenological dynamic field Heff, which depended on the overall magnetization integrated over earlier times and on a phenomenological parameter C, and which was attributed to slow relaxation in regions of the sample with imperfect long-range compositional order ($S = 0.985 \pm 0.004$). Within the present framework, an admissible procedure that opens a channel (field-induced FM coherence, admissible under Π1 while $H$ is applied) need not possess an admissible inverse once $H$ returns to zero, if Condition Π2 blocks the return path in a fraction of the compositionally disordered regions — offering a structural reading of why a one-time, partially persistent irreversibility of this general kind should be expected. We stress the limits of this connection: it is a qualitative, retrospective compatibility, not a derivation of the measured curves, and it does not remove the need for a dynamical (Path B) treatment of the relaxation itself; in particular, the specific twofold reduction between the first and later cycles is not derived here but is taken from the cited measurement.

# 7. Experimental Test of Observer-Dependent Transition Temperatures

## 7.1. Experimental objective

The DG framework predicts that the transition temperature identified on the same physical specimen may depend systematically on the admissible measurement procedure. To perform an initial test of this prediction, nine independent heating–cooling experiments were carried out using paraffin wax as a model first-order crystallizing system.

Three lithographically fabricated resistive temperature sensors, denoted A, B, and C, simultaneously measured the same paraffin specimen. The sensors differed in active-element geometry and physical dimensions but were positioned within approximately 5 mm of one another. A fourth sensor was used exclusively for temperature control and was excluded from the observer comparison.

The cylindrical glass container was heated by a resistance wire wound around its outer circumference, providing approximately symmetric radial heating. Complete details of the measuring unit, sensor specifications, electrical connections, thermal insulation, calibration procedure, and data-acquisition protocol are provided in Supplement 1.

Nine complete thermal cycles were recorded under nominally identical conditions. The purpose of the experiment was not to establish a microscopic model of paraffin crystallization, but to determine whether different physical sensors applied simultaneously to the same specimen identify reproducibly different transition-related temperatures. Section 7.6 states explicitly what this experiment does and does not test.

A representative complete thermal cycle is shown in Figure 7.

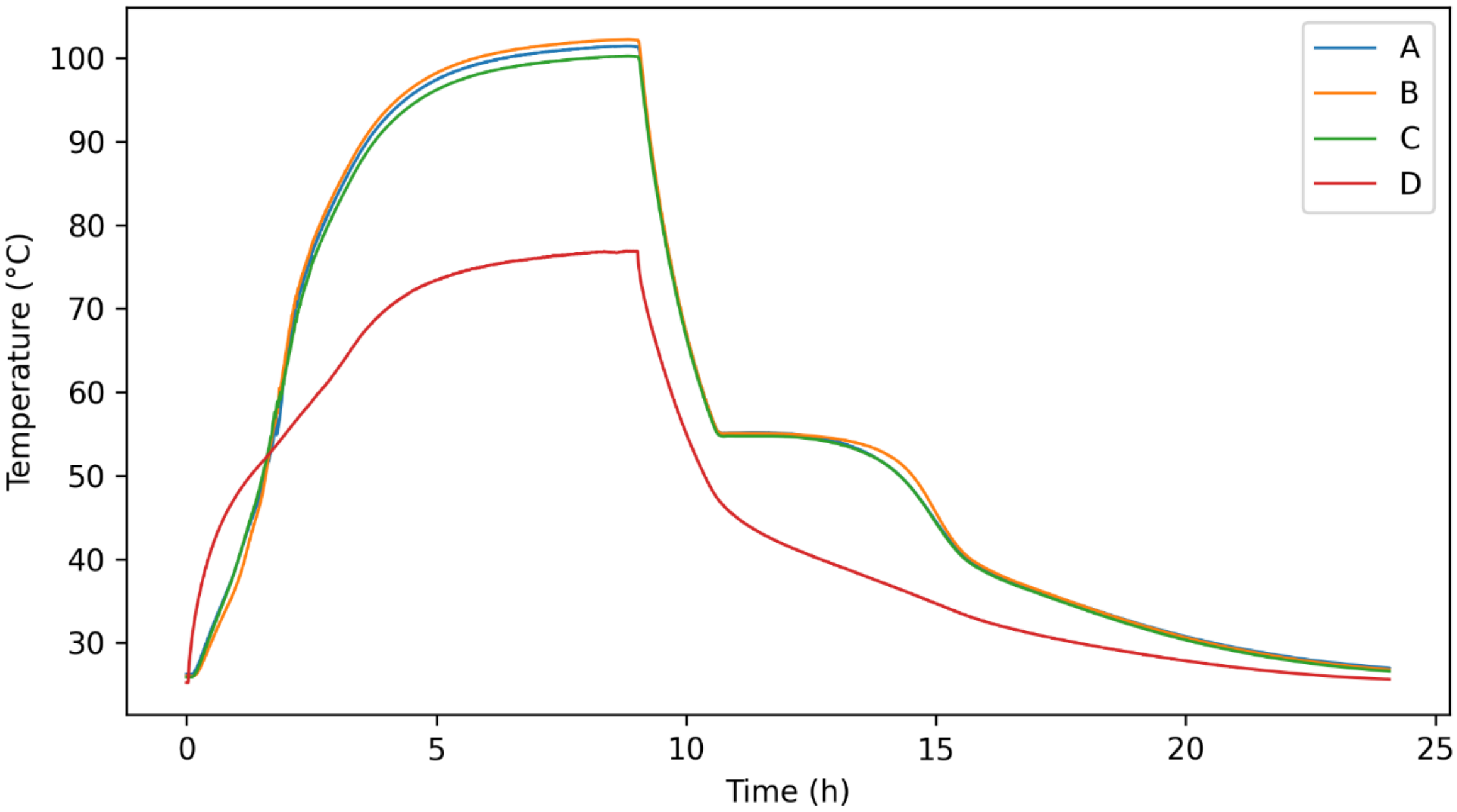

Figure 7. Experimental temperature evolution during one complete paraffin thermal cycle. Curves correspond to the temperatures recorded by sensors A–C embedded in the paraffin sample and the external reference sensor D. The quasi-isothermal crystallization interval associated with latent-heat release is directly visible in the measured data. All curves are plotted from the original Lakeshore recordings without synthetic interpolation; the processing procedure is described in Supplement 1.

## 7.2. Why the crystallization-interval duration is not an observer-discriminating observable

The crystallization interval was defined from the cooling-rate curve, $dT/dt$. After Savitzky–Golay smoothing, its beginning was assigned to the initial local maximum of $dT/dt$, whereas its completion corresponded to the subsequent pronounced minimum. The same kinetic-marker procedure was applied to all experimental runs without any manual adjustment. One curve required attention at the verification stage: for sensor A in cycle 9 the smoothed cooling-rate curve contains two local maxima of nearly equal height at the plateau onset, and an automated implementation selecting the higher rather than the first of them assigns a boundary 2.3 h too late; the definition above (the initial local maximum) resolves the ambiguity and yields a boundary synchronous with sensors B and C. All values reported below use this definition uniformly for all 27 sensor records. Throughout §7, the ± symbol denotes the standard deviation across the nine cycles unless explicitly stated otherwise.

Applied consistently to the complete experimental dataset, this procedure yielded a mean crystallization interval of $4.219 \pm 0.105$ h (95% confidence interval 4.138–4.299 h). The corresponding sensor-resolved mean values were Sensor A: $4.220 \pm 0.105$ h. Sensor B: $4.221 \pm 0.112$ h. Sensor C: $4.215 \pm 0.109$ h.

The largest difference between the sensor means was 0.4 min, demonstrating excellent agreement between the independent measurements. A Friedman repeated-measures test detected no statistically significant dependence of the measured crystallization interval on the sensor position (exact permutation $P = 0.81$).

Thus, within the experimental uncertainty, the crystallization interval cannot be used as evidence for observer-dependent transition identification in the present measurements.

The reproducibility of the extracted kinetic interval across the nine independent thermal cycles is presented in Figure 8. The small inter-cycle scatter and the close agreement among the three embedded sensors demonstrate that the proposed kinetic-marker procedure provides a robust and reproducible characterization of the crystallization interval.

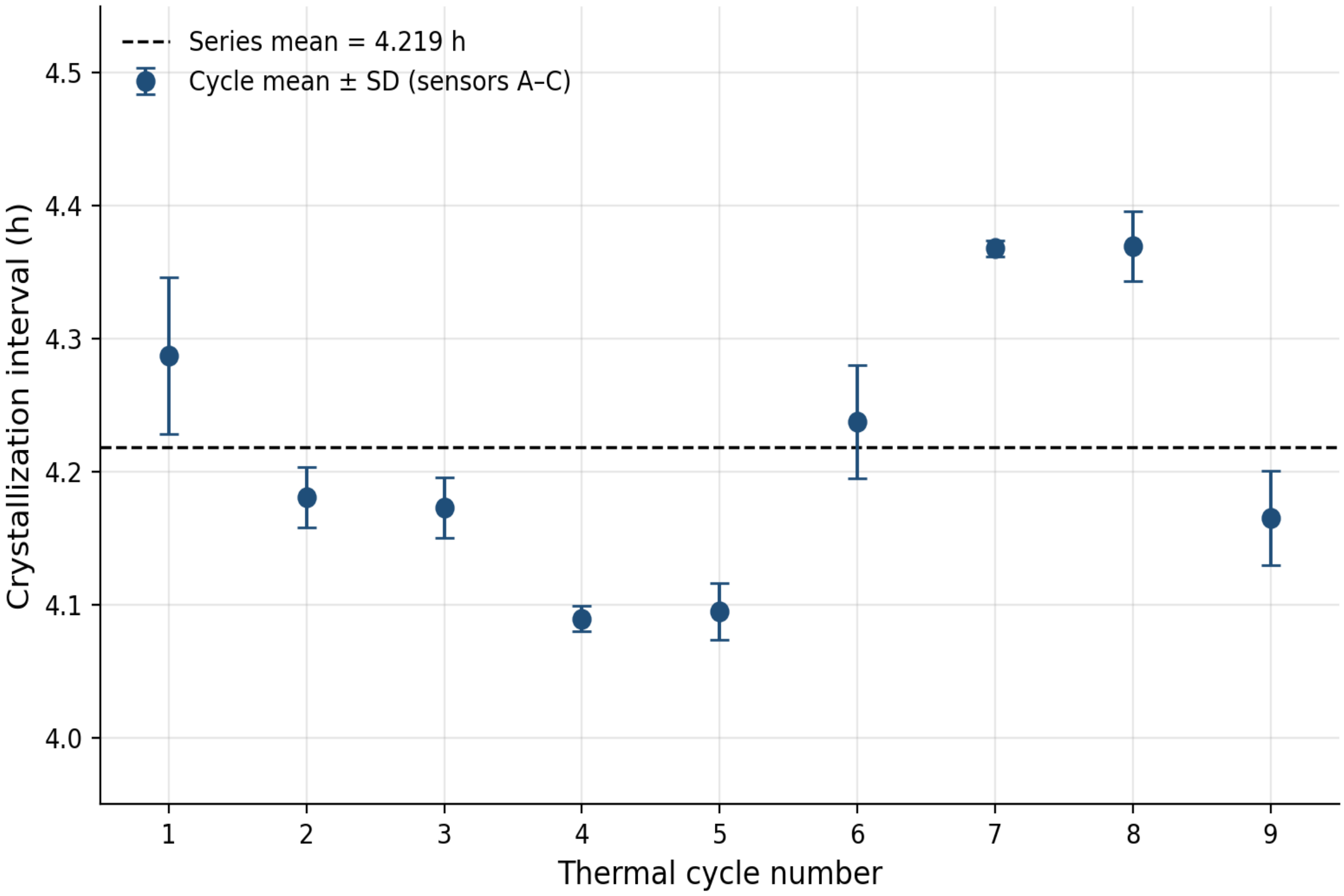

Figure 8. Reproducibility of the experimentally determined crystallization interval over nine independent thermal cycles. Each point represents the mean crystallization interval obtained from the three embedded sensors (A–C) during one complete thermal cycle. Error bars denote the standard deviation among the three sensors. The small inter-cycle and inter-sensor variability demonstrates the robustness and reproducibility of the extracted kinetic interval.

Consequently, the crystallization interval is retained as a reproducible kinetic characteristic of the crystallization process. It is not used below as the primary test of the DG observer-dependence prediction.

## 7.3. Sensor-dependent temperatures at the crystallization boundaries

Although the crystallization intervals were statistically indistinguishable, the temperatures associated with the kinetic boundaries exhibited reproducible sensor-dependent differences.

When the beginning of the crystallization interval was determined independently from each sensor record, the mean temperatures were: Sensor A: 55.152 ± 0.042 °C. Sensor B: 55.092 ± 0.045 °C. Sensor C: 54.795 ± 0.051 °C. The ordering $A > B > C$ was reproduced consistently throughout the experimental series (Figure 9).

The ordering is perfectly concordant over the nine cycles, so the Friedman statistic attains its maximum possible value for $k = 3$, $n = 9$; the corresponding exact permutation P-value is $6/6^9 = 6.0 \times 10^{-7}$. (The commonly quoted chi-squared approximation is not valid at this sample size and would understate the significance.)

At the end of the crystallization interval, the corresponding temperatures were Sensor A: 45.315 ± 0.243 °C. Sensor B: 46.272 ± 0.203 °C. Sensor C: 45.021 ± 0.194 °C.

The overall exact permutation Friedman p-value was $1.1 \times 10^{-5}$ (the ordering $B > A > C$ held in eight of the nine cycles, cycle 3 being the exception). The stability of the relative temperature differences between the sensor pairs throughout the different stages of the crystallization process is summarized in Figure 10.

These results demonstrate that, although the crystallization interval itself is highly reproducible, the temperatures associated with its kinetic boundaries remain systematically sensor dependent. This distinction forms the basis for the subsequent analysis within the Distinguishability Geometry framework.

## 7.4. Common-time test

A natural methodological objection is that the apparent sensor-dependent temperatures might arise from assigning slightly different boundary times to the individual sensor records.

To eliminate this possibility, a single common beginning time and a single common completion time were determined for each thermal cycle from the mean temperature curve of sensors A–C. The temperatures of all three sensors were then evaluated at exactly these same reference times.

At the common beginning time, the mean temperatures were: Sensor A: 55.151 ± 0.047 °C. Sensor B: 55.087 ± 0.050 °C. Sensor C: 54.790 ± 0.048 °C.

The overall sensor dependence remained perfectly concordant, with exact permutation Friedman $P = 6.0 \times 10^{-7}$.

The ordering $A > B > C$ was preserved in all nine thermal cycles. The mean pairwise temperature differences were: $A - B = 0.064 \pm 0.014$ °C (95% CI 0.054–0.075). A −

C = 0.361 ± 0.015 °C (95% CI 0.350–0.373). B − C = 0.297 ± 0.013 °C (95% CI 0.286–0.307). Each difference had the same sign in all nine cycles; the exact Wilcoxon signed-rank P- value is 0.0039 for each pair (its minimum attainable value at $n = 9$), remaining 0.012 after Holm correction for the three comparisons. All three 95% confidence intervals exclude zero by many multiples of their width; the corresponding standardized effect sizes dz = mean/SD are 4.6, 24.0, and 22.1.

The common-time temperatures at the beginning of the crystallization interval are summarized in Figure 9. The persistence of the same sensor ordering under a common temporal reference demonstrates that the observed temperature differences cannot be attributed to small timing offsets introduced by the independent boundary-detection procedure.

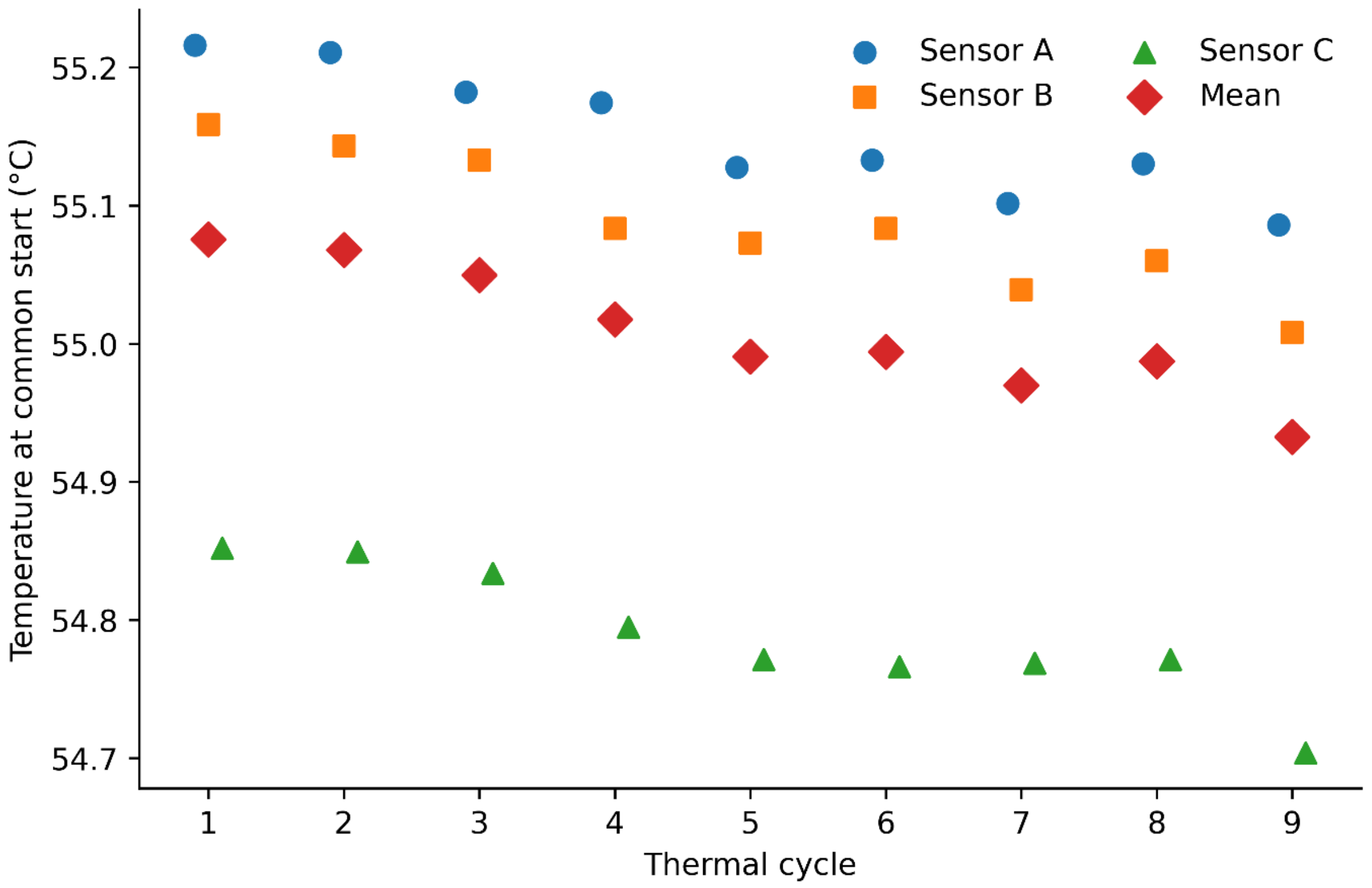

Figure 9. Temperature at the common start of the kinetic interval for nine independent thermal cycles. Individual measurements from sensors A, B, and C are shown separately, together with the corresponding mean value for each cycle.

The ordering $A > B > C$ recurs in every cycle, and the pairwise separations ($A − C ≈ 0.36$ °C, $B − C ≈ 0.30$ °C) exceed the cycle-to-cycle scatter of each individual sensor by an order of magnitude: the systematic sensor dependence, not merely the reproducibility, is the content of this figure.

At the common completion time, the measured temperatures were: Sensor A: $45.280 ± 0.286$ °C. Sensor B: $46.339 ± 0.154$ °C. Sensor C: $45.001 ± 0.176$ °C. The ordering $B > A > C$ held in all nine cycles; the exact permutation Friedman P-value is again $6.0 × 10^{−7}$.

The mean pairwise temperature differences were: $B − A = 1.059 ± 0.148$ °C (95% CI 0.945–1.173). $A − C = 0.279 ± 0.281$ °C (95% CI 0.063–0.495). $B − C = 1.338 ± 0.182$ °C (95% CI 1.198–1.478). Each difference had the same sign in all nine cycles; the exact Wilcoxon P-value is 0.0039 per pair (0.012 after Holm correction), and all three 95% confidence intervals exclude zero. The three separations are not of comparable strength: the standardized effect sizes are 7.1 for $B − A$ and 7.3 for $B − C$, but only 1.0 for $A − C$, so the completion-time result is carried by the separation of sensor B from the other two rather than by a separation among all three. The same asymmetry appears in the temperature decreases reported below and in the regional offsets of §7.5.

The persistence of statistically significant temperature differences at both the beginning and the completion of the crystallization interval demonstrates that the observed sensor-dependent ordering is independent of the specific temporal reference adopted. The common-time analysis therefore confirms that the measured temperature differences cannot be explained by small timing offsets introduced during boundary identification.

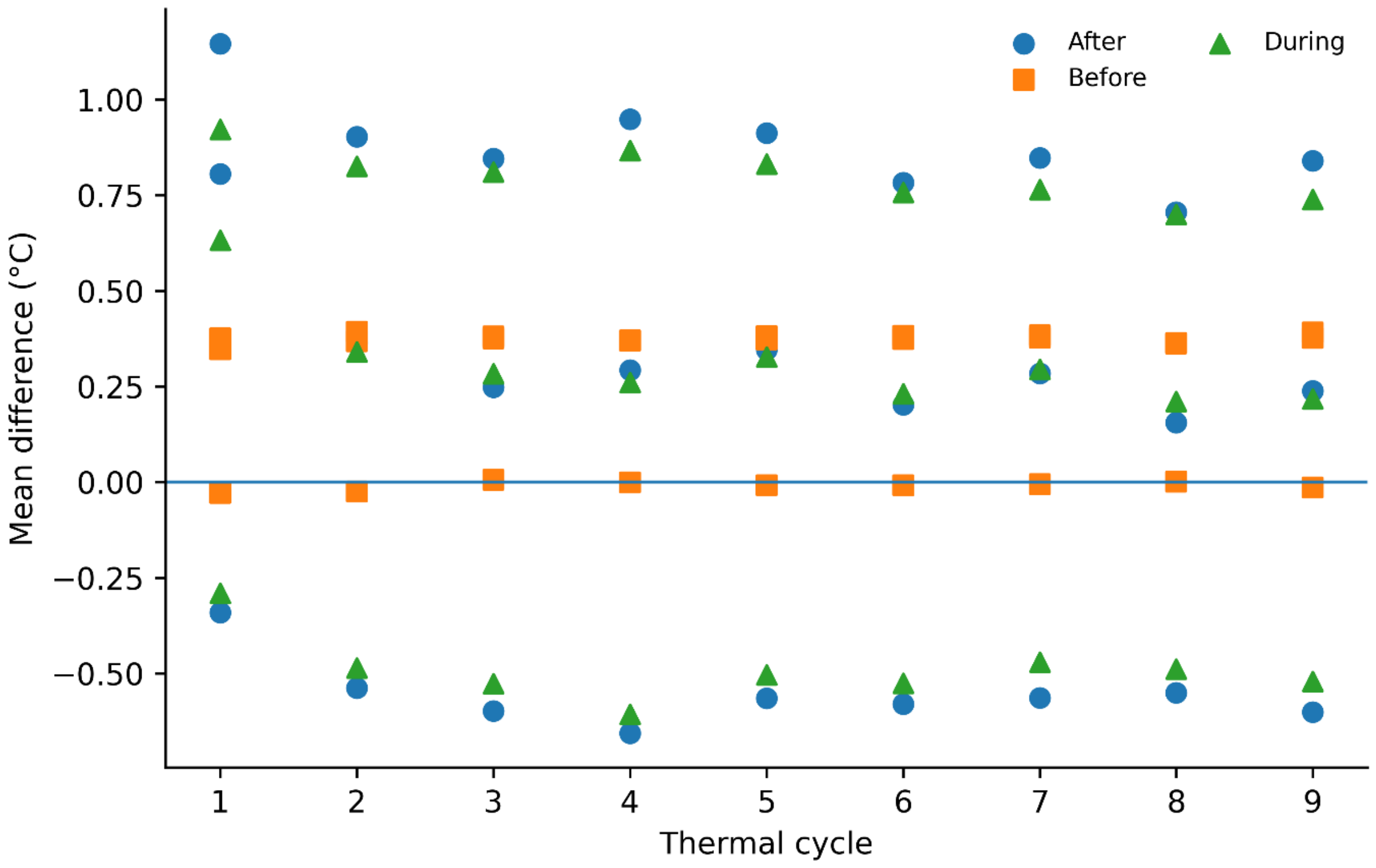

Figure 10. Mean regional temperature differences between sensor pairs. Mean temperature differences for the sensor pairs A–B, A–C, and B–C are presented for the Before, During, and After regions of the crystallization process across nine independent thermal cycles. The pairwise differences are not constant across the three regions: $A - B$ and $B - C$ acquire an additional component of about 0.42–0.48 °C specifically during crystallization, which is the observation excluding a purely constant calibration offset (§7.5).

The temperature decreases between the two common reference times were: Sensor A: $9.871 \pm 0.262$ °C. Sensor B: $8.748 \pm 0.123$ °C. Sensor C: $9.789 \pm 0.179$ °C. Sensors A and C recorded statistically indistinguishable temperature decreases: the mean difference was $0.082 \pm 0.281$ °C, with a 95% confidence interval ($-0.134$ to $+0.298$ °C) spanning zero and an exact Wilcoxon $P = 0.13$.

In contrast, sensor B recorded a mean temperature decrease approximately 1.1 °C smaller than those measured by sensors A and C ($B - A = -1.123 \pm 0.155$ °C; $B - C = -1.041 \pm 0.181$ °C; exact Wilcoxon $P = 0.0039$ for each, the difference having the same sign in all nine cycles).

These results provide additional evidence that the three sensors identify essentially the same crystallization interval in time while assigning systematically different temperatures to its boundaries and to the thermal evolution within the interval. Thus, the observed sensor dependence cannot be attributed solely to differences in the detected transition times but reflects reproducible differences in the measured thermal trajectory itself.

## 7.5. Tests of conventional alternative explanations

### Constant calibration offsets

A constant calibration offset can explain only an approximately temperature-independent separation between sensor readings. The pairwise temperature differences were therefore compared before, during, and after crystallization.

For sensors A and B, the mean temperature difference changed from $A - B = -0.009 \pm 0.012$ °C before crystallization to $A - B = -0.491 \pm 0.085$ °C during crystallization.

The additional transition-associated change was $-0.482 \pm 0.093$ °C (95% CI $-0.553$ to $-0.410$; exact Wilcoxon $P = 0.0039$; the change had the same sign in all nine cycles).

For sensors B and C, the mean temperature difference changed from $B - C = 0.379 \pm 0.010$ °C before crystallization to $B - C = 0.802 \pm 0.069$ °C during crystallization.

The additional transition-associated change was $0.423 \pm 0.069$ °C (95% CI 0.369–0.476; exact Wilcoxon $P = 0.0039$; the change had the same sign in all nine cycles). For the pair $A - C$ the corresponding change, $-0.059 \pm 0.137$ °C, is not significant (exact Wilcoxon $p = 0.13$).

After completion of crystallization, the pairwise differences were $A - B = -0.555 \pm 0.087$ °C, $A - C = 0.326 \pm 0.191$ °C, $B - C = 0.881 \pm 0.123$ °C: the transition-associated component persists immediately after completion rather than relaxing at once, consistent with the finite thermal-equilibration time of the assembly.

A purely constant calibration offset is therefore insufficient to account for the complete experimental observations. The regional temperature differences are summarized in Figure 10.

### Sensor separation and propagation of a crystallization front

The sensors were separated by approximately 5 mm. Such a separation can, in principle, resolve a local temperature gradient or the passage of a crystallization front.

However, the crystallization interval lasted several hours, whereas thermal equilibration over millimetre distances occurs on a much shorter timescale. A single front passing once between the sensors therefore cannot by itself explain a reproducible temperature difference persisting throughout a substantial portion of the crystallization interval.

Moreover, the relevant anomaly is not merely a fixed spatial ordering. Sensor B acquires an additional temperature elevation relative to both A and C specifically during crystallization and partially loses it after the transition. A spatially fixed background gradient alone is therefore insufficient.

### Thermal inertia of the active sensor elements

The temperature-sensitive elements are lithographically fabricated thin-film resistive structures with very small active mass. Their intrinsic thermal inertia is consequently unlikely to account for differences persisting on a timescale of hours.

The external dimensions of the sensors and their contact structures nevertheless differ. Variations in heat transfer through the substrate, encapsulation, leads, or local paraffin contact cannot yet be completely excluded.

Such effects would represent differences in thermal coupling rather than simple long-duration sensor-response delays.

### Measurement self-heating and lead conduction

All observer sensors have the same nominal resistance scale, but the exact measuring power, heat dissipation through the leads, and thermal resistance between the active element and the paraffin may differ.

The present data do not independently quantify these contributions. They therefore remain possible, although currently unverified, conventional alternatives.

## 7.6. Why paraffin was chosen, and what the experiment does and does not test

Paraffin was chosen deliberately as a convenient and highly reproducible model system exhibiting a first-order crystallization process under ordinary laboratory conditions. The present experiment was not designed to investigate the microscopic thermodynamics of paraffin itself, nor to discriminate between competing models of latent-heat release.

The multicomponent composition of commercial paraffin produces a finite crystallization interval through the distribution of hydrocarbon chain lengths alone, and finite thermal conductivity and heat transfer broaden the observed temperature plateau further. Both effects are well established and are expected independently of the DG framework.

**The existence of a finite crystallization interval is not interpreted here as evidence for the DG framework.**

The question addressed by the experiment is a different one. Rather than asking whether crystallization occupies a finite temperature interval, it asks whether distinct measurement procedures — here realised as resistive sensor assemblies of different geometry and construction — monitoring the same specimen simultaneously assign identical transition temperatures. That question is largely independent of the intrinsic broadening of the paraffin transition.

Even where the transition occupies a finite thermodynamic interval, conventional thermodynamics predicts that three sensors operating simultaneously on the same specimen identify the same transition temperature to within instrumental uncertainty, provided systematic thermal artefacts are absent. What is tested here is therefore observer dependence, not transition broadening.

For this reason the analysis of §7.2–§7.5 concentrated on quantities that do not depend on the intrinsic width of the paraffin transition: the reproducibility of the sensor-dependent transition temperatures; the statistical significance of the observed sensor ordering; the dependence of the result on the boundary-identification algorithm; the common-time analysis eliminating sensor-specific boundary selection; the possibility of constant calibration offsets; the symmetry of the applied heating; and the remaining conventional experimental explanations catalogued in Table 5.

The duration of the crystallization plateau was analysed in §7.2 only to establish that it is not an appropriate observable for testing the DG prediction. The crystallization interval is therefore used here as a methodological control, not as evidence supporting the DG framework.

In this sense the paraffin system is a deliberately conservative test case. Because conventional thermodynamics already predicts a finite crystallization interval, the DG framework can draw no support from plateau broadening, and any experimentally relevant signature must be sought in observer-dependent quantities rather than in the existence of the interval itself. The most immediately available argument is set aside here precisely because it is not specific to the framework being tested.

Two limitations remain open at this stage and are stated rather than argued away. Differences in lead conduction, encapsulation, and local sensor–paraffin thermal contact have not been quantified independently and cannot yet be excluded. Nine cycles establish reproducibility within this experimental series but not universality across sensors, paraffin batches, cooling protocols, and apparatus geometries. Nor does the present experiment separate the sensitivity threshold $\varepsilon_{\text{min}}$ of the three sensors from their effective response timescale $\tau$, which is the discriminator identified in §8.3: it establishes that a reproducible sensor-dependent offset exists, not which component of the admissible procedure set produces it. All three limitations are addressed by the dedicated control configurations described in §7.8.

**Quantitative comparison with the framework.** A comparison of the measured offsets with a value calculated from the framework is not available and is not attempted here. Prediction (i) fixes the functional form of the dependence, $\Delta T \propto \Delta \ln(1/\varepsilon_{\text{min}})$, but Path A supplies no coefficient carrying the dimension of temperature, so no calculated counterpart to the measured $0.361 \pm 0.015$ °C exists to compare against. The absence is structural rather than provisional: the same limitation is stated for the prefactor of the finite-size shift in §8.1c and for the numerical value of $p_{\text{crit}}$ in §8.4, and it is the reason the predictions of this framework are stated throughout as functional dependences rather than as absolute magnitudes.

One quantitative statement is nevertheless free of that coefficient. With three procedures measuring the same observable on the same specimen, the detection criterion and the reference amplitude cancel between two pairs, provided the latter is the same for all three procedures, so that $(T_{\text{A}} - T_{\text{C}})/(T_{\text{A}} - T_{\text{B}}) = \ln(\sigma_{\text{C}}/\sigma_{\text{A}})/\ln(\sigma_{\text{B}}/\sigma_{\text{A}})$, with $\varepsilon_{\text{min,X}} = q\sigma_{\text{X}}/S_{\text{ref,X}}$, where $\sigma_{\text{X}}$ is the noise floor of procedure X, $S_{\text{ref,X}}$ its reference amplitude and $q$ a fixed detection criterion; the form used below assumes $S_{\text{ref,A}} = S_{\text{ref,B}} = S_{\text{ref,C}}$, which reduces the thresholds to the noise floors and which the control programme is required to verify. The left-hand side is measured: at the common start time it is $5.80 \pm 0.36$ over the nine cycles. The right-hand side is not accessible in the present series. The temperature readings of all three channels are quantized in a common step of 2.601 mK, identical across channels and cycles, while the residual noise of each channel in the quiescent window preceding crystallization is approximately 0.8 mK; the three thresholds are therefore digitisation-limited and common by construction, differing by only 5–20 %. The ratio is then a quotient of two small logarithms, and the observed and required values of $\sigma_{\mathrm{C}}/\sigma_{\mathrm{A}}$ differ, under that assumption, by 1.9 standard errors — a separation that neither supports nor refutes the functional form.

What must be changed for the comparison to become possible is therefore specific and instrumental rather than conceptual: the readout must be fine enough that quantization contributes only a small, stated fraction of the measured variance — a step of about 0.7 mK or finer at the present noise level, against 2.601 mK now, and the thresholds of the procedures must be separated deliberately, by excitation current, with the constancy of the thermal response time verified at each setting, until $\ln(\sigma_{\mathrm{B}}/\sigma_{\mathrm{A}})$ is of order unity rather than of order 0.05. The same sweep yields the missing coefficient itself as the slope of the apparent onset against $\ln(1/\varepsilon_{\min})$, separated from resistive self-heating by their differing functional forms. The configurations, the required precisions and the decision rules are specified in advance in Supplement 2, so that the comparison, when it becomes available, is made against a record established before the measurements.

## 7.7. Interpretation within the DG framework

The present experiment does not by itself prove the DG framework or uniquely exclude every possible sensor-specific thermal mechanism. Its significance is narrower and operational.

The same paraffin specimen was observed simultaneously by three independently operating resistive sensor assemblies of different geometry and construction under the same externally controlled thermal cycle.

The sensors identified statistically indistinguishable crystallization durations, but systematically different temperatures at the transition boundaries.

These differences reproduced the same ordering over nine independent cycles.

They survived evaluation at identical common times.

They could not be reduced to a constant calibration offset.

They increased specifically during crystallization.

They were not naturally attributable to the approximately symmetric external heating geometry.

They were also substantially larger than the cycle-to-cycle scatter of the corresponding sensor means.

This pattern is consistent with the central DG prediction that the observed transition temperature is associated not only with the material specimen but also with the physical procedure by which the transition is distinguished.

In the terminology of Section 3.1, the result is a candidate observation of strict observer dependence: the physical object remains fixed, while the physical implementations of the admissible measurement procedures differ.

At the present stage, the appropriate conclusion is therefore not that DG has been uniquely confirmed, but that its observer-dependent prediction has passed a nontrivial first experimental test and that the most immediate algorithmic and geometrical objections considered above do not provide a sufficient explanation of the complete observation. The result is reported here as a statistically robust, internally cross-validated observation whose interpretation is not yet unique: the sensor-dependent ordering itself is established beyond reasonable statistical doubt, while its attribution — DG observer-dependence versus a conventional thermal-coupling mechanism — is not. Classical thermal-transfer mechanisms — conduction along the leads, differences in thermal contact, local self-heating, and the precise spatial position of each assembly — remain to be excluded by the controlled experiments of §7.8, and until they are, an instrumental origin for the observed ordering cannot be ruled out.

## 7.8. Scope and continuing experimental programme

The current dataset contains nine independent thermal cycles and is sufficient to establish reproducibility of the observed sensor ordering within this experimental series.

It is not sufficient to quantify every possible instrumental contribution or to establish universality across sensors, paraffin compositions, cooling protocols, and apparatus geometries.

The experimental programme will therefore be continued with dedicated control configurations rather than by mere enlargement of the present series, specified in advance in Supplement 2: with the ordering already perfectly concordant over nine cycles and the leading effect sizes exceeding twenty between-cycle standard deviations, additional identical cycles yield diminishing returns for the ordering decision itself, although they continue to narrow the effect-size estimates. What remains uncertain is attribution, and each control below is chosen because it discriminates between specific mechanisms; approximately eight to ten cycles per configuration suffice, since at that sample size the exact sign-test floor ($2/2^8 \approx 0.008$) already lies well below conventional significance for a fully concordant ordering.

The planned future tests include, first and most critically, permutation of sensors A, B, and C between their spatial positions: if the temperature ordering follows sensor identity, the effect is a property of the measuring assembly (the DG-relevant alternative); if it follows physical location, it is a property of the local thermal environment (the conventional alternative). This single control carries more discriminating power than any increase in the number of identical cycles.

The sensors will also be permuted between the temperature-controller channels to test for channel-dependent electronic offsets. Measurements will be performed using three sensors of the same model and nominal geometry. All sensors will be independently calibrated over the complete transition-temperature range. The measuring current will be varied to quantify possible resistive self-heating. Lead length, lead geometry, and thermal anchoring will be modified. Sensor separation and immersion depth will be varied systematically. Measurements will be repeated at different heating and cooling rates. Different paraffin batches and different thermal histories will be examined. The internal temperature field will be mapped and compared with numerical heat-transfer modelling. Independent optical or calorimetric indicators of crystallization will also be considered. These controls include mechanisms that presently appear unlikely, such as residual channel-dependent offsets, weak sensor self-heating, lead-mediated thermal shunting, small departures from cylindrical symmetry, and local differences in sensor–paraffin contact.

They will nevertheless be tested explicitly because a claim of observer-dependent transition temperature requires the systematic exclusion of even weak conventional alternatives.

The extended experimental study, including the enlarged statistical dataset, control permutations, thermal modelling, and complete raw-data analysis, will be reported separately.

The present paper uses the initial experiment only as a first empirical test of the structural DG prediction and does not treat it as the final experimental characterization of the effect.

Table 5. Conventional explanations examined for the observed sensor-dependent transition temperatures. “Excluded” denotes an explanation directly contradicted by the present analysis. “Insufficient” denotes a mechanism that may contribute but cannot account for the full observed pattern. “Open” denotes an effect requiring a dedicated control experiment.

| **Possible explanation** | **Present status** | **Basis** |
| --- | --- | --- |
| Different boundary times | Excluded | Differences survive the common-time test |
| Random measurement scatter | Excluded within the present series | The same sign and sensor ordering were reproduced in all nine cycles |
| Constant calibration offset | Insufficient | Pairwise offsets change specifically during crystallization |
| One-sided heater asymmetry | Unlikely and insufficient | Circumferential heater and close internal sensor placement |
| Single passing crystallization front | Insufficient | Millimetre sensor separation compared with a multi-hour transition interval |
| Large active-element thermal inertia | Unlikely | Lithographic sensing elements have very small active mass |
| Lead conduction or contact differences | Open | Dedicated sensor-permutation controls are required |
| Resistive self-heating | Open | Measurement-current variation is required |
| DG observer dependence | Consistent with the present data | Reproducible procedure-dependent temperatures on the same specimen |

# 8. Discussion

The results of §3–§6 raise three questions that require discussion. First: does the DG framework reproduce the well-established successes of Landau theory, or does it merely add new language to known results? Second: which of the new effects is genuinely new rather than a restatement of existing physics? Third: what are the precise conditions under which the predictions are falsifiable, and what experimental programme would be sufficient to distinguish DG effects from classical alternatives? We address these in turn.

It is worth stating explicitly what the DG framework does not claim to do. It does not replace the renormalization group, which remains the correct tool for computing fluctuation corrections and critical exponents beyond mean field (§8.1a, §8.1c); it does not replace Landau theory, which is recovered as its macroscopic, observer-independent limit (Theorem 4, §3.6); and it does not replace statistical mechanics, which supplies the probability measure that the present, purely structural treatment (Path A) does not provide. The DG framework operates one level below all three: it fixes the space of distinguishable states and admissible procedures on which renormalization-group flows, the Landau free-energy expansion, and statistical ensembles are subsequently defined.

## 8.1. What the Present Framework Reproduces from Landau Theory

Theorem 4 (§3.6) establishes that Landau theory is recovered in the limit $L \to \infty$, unconstrained observer. Within this limit: second-order transitions correspond to reductions of $\mathrm{Aut}(\mathcal{C}_\mathrm{D})$; first-order transitions correspond to disconnections of $O([s])$; and the order parameter is the $\mathrm{Aut}(\mathcal{C}_\mathrm{D})$-invariant of Theorem 3, reducing to the Landau $\eta$ at mean-field level. The DG framework therefore achieves something Landau theory does not: it does not merely classify the known types of phase transitions — it derives them from a single structural principle. Landau theory presents first-order and second-order transitions as two empirically identified categories. DG shows they arise from two qualitatively different changes in the topology of $O([s])$:

> First-order transition: $O([s])$ loses path-connectivity — two phases become structurally disconnected simultaneously.
>
> Second-order transition: $\mathrm{Aut}(\mathcal{C}_\mathrm{D})$ reduces to a proper subgroup while $O([s])$ remains connected — the symmetry group reduces continuously.

Kosterlitz–Thouless transition: below $T_{KT}$, $\pi_1(O([s])) = \{e\}$; above $T_{KT}$, $\pi_1(O([s])) \cong \mathbb{Z}$ a new topological obstruction enters the accessible procedure set, invisible to any order parameter.

Structural endpoint at $p_{\text{crit}}$: rank $A([s])$ drops by one — a degree of freedom ceases to exist as an accessible observable, not merely becoming energetically unfavourable.

This is not a classification — it is a derivation. All four arise from changes in a single object: the homotopy type of $O([s])$. Landau theory is the special case that can see only $\pi_0$ and changes in $\text{Aut}(\mathcal{C}_D)$; DG sees the full homotopy sequence $\{\pi_n(O([s]))\}$. The full structural hierarchy, organised explicitly by which homotopy invariant changes at each level, together with a candidate physical system for the next level beyond Landau and Kosterlitz–Thouless, is developed in §3.7.

Critical exponents beyond mean field are not derived here at mean-field level — they require the probabilistic layer (Path B, Fisher–Rao metric). The reason is structural: fluctuation corrections to mean-field exponents require a probability measure on the space of states. Path A provides the topological skeleton but not the measure. However, the first results of Path B can now be stated.

### 8.1a. Path B Result: Critical Exponent $\nu$ from the Fisher–Rao Metric

Endow the outcome space of a local procedure $P$ with the Fisher–Rao metric $g_{TT}$ derived from the conditional distribution $p(x \mid T, P)$, where $x$ is the measured magnetisation of a block of linear size $\ell$. For a block measurement near $T_C$, accounting for the anomalous dimension $\eta$ (a standard critical-exponent symbol, unrelated to the Landau order parameter $\eta$ of §2) of the spin-spin correlator $\langle\sigma_0\sigma_r\rangle \sim r^{-(d-2+\eta)}$, the Fisher–Rao metric takes the form $g_{TT} \sim |T - T_C|^{2(\beta-1)} \cdot \ell^{2-\eta}$. The critical block size $\ell_{\text{crit}}$ at which $g_{TT} \sim O(1)$ (boundary of distinguishability) scales as $\ell_{\text{crit}} \sim |T - T_C|^{-2(1-\beta)/(2-\eta)}$. Identifying $\ell_{\text{crit}}$ with the correlation length $\xi \sim |T - T_C|^{-\nu}$ yields the DG result: $\nu = 2(1 - \beta) / (2 - \eta)$.

This is a structural consequence of the Fisher–Rao metric on the DG state space, without postulating a free energy or using the renormalisation group. Verification for the 2D Ising model: $\beta = 1/8$, $\eta = 1/4$ (exact Onsager values) give $\nu_{DG} = 2(7/8)/(7/4) = 1$, in exact agreement with the Onsager result $\nu = 1$. No free parameters are used. The formula $\nu = 2(1-\beta)/(2-\eta)$ is equivalent to the Fisher scaling relation $\gamma = \nu(2-\eta)$, which the DG framework thus derives rather than postulates.

This identification coincides with the standard exponent $\nu = \gamma/(2-\eta)$ exactly when $\gamma = 2(1-\beta)$, which by the Rushbrooke identity $\alpha + 2\beta + \gamma = 2$ requires $\alpha = 0$. The 2D Ising verification above satisfies this condition (logarithmic specific heat, $\alpha = 0$); extending the Fisher–Rao derivation to universality classes with $\alpha \neq 0$ (e.g. 3D Ising or Heisenberg) requires either restricting the present claim to $\alpha = 0$ systems or incorporating $\alpha$ explicitly into the metric tensor $g_{TT}$, which is left for future work.

### 8.1b. Topological Classification: Beyond Landau

Landau theory classifies transitions by the symmetry group of the order parameter $\eta$. DG classifies transitions by two independent invariants: the topology of $O([s])$ (encoded in its homotopy groups $\pi_n(O([s])))$ and the automorphism group $\text{Aut}(\mathcal{C}_D)$. All Landau transitions involve changes in $\pi_0$ or $\text{Aut}(\mathcal{C}_D)$. The DG framework additionally classifies transitions through changes in higher homotopy groups $\pi_n(O([s]))$ for $n \geq 1$, which are invisible to Landau theory.

The Kosterlitz–Thouless (KT) transition in 2D XY systems is the representative example, and it illustrates a general principle worth stating explicitly: the absence of a Landau order parameter does not mean the absence of a phase transition. It means that the changing structural invariant is not a scalar symmetry-breaking invariant of the kind Landau theory is built to detect. In Landau theory, the order parameter $\eta = 0$ on both sides of the transition, making it invisible to standard symmetry analysis. In the DG framework the transition is natural: the KT transition corresponds to a change in $\pi_1(O([s]))$: below $T_{KT}$, vortex loops in $O([s])$ are contractible ($\pi_1 = \{e\}$); above $T_{KT}$, free vortices proliferate and loops become non-contractible ($\pi_1 = \mathbb{Z}$). The transition is the change $\pi_1(O([s])): \{e\} \to \mathbb{Z}$, detectable without any nonzero order parameter. This is not a modification of Landau theory but its structural extension: DG classifies all transitions invisible to $\eta$-based analysis through the full homotopy sequence $\{\pi_n(O([s]))\}$. Landau theory corresponds to the $n = 0$ truncation of this sequence. A precision remark is needed here to address a potential objection. In the 2D XY model, topological defects (vortices) exist on both sides of $T_{KT}$ as local excitations. The DG description does not claim otherwise. The change in $\pi_1(O([s]))$ at $T_{KT}$ reflects a change in which procedures are admissible in $\mathcal{P}([s])$, not in the existence of vortices. Below $T_{KT}$, the procedure “create a vortex–antivortex pair and separate them to distance $R$” requires energy $\sim \pi J \ln(R/a) \to \infty$ as $R \to \infty$, violating Condition Π1: this procedure is not in $\mathcal{P}([s])$ for any finite energy budget. Above $T_{KT}$, entropic screening reduces the effective vortex interaction to a finite range, and the same separation procedure becomes admissible at finite energy cost. The transition at $T_{KT}$ is therefore the entry of the vortex-separation procedure into $\mathcal{P}([s])$ — a discrete structural change in the accessible procedure set, reflected in the change $\pi_1(O([s]))$: $\{e\} \to \mathbb{Z}$. This description might be viewed as merely a restatement of known thermodynamics in new language: the screening is a statistical fact of the system, and the change in $\pi_1$ merely reflects it. Two points address this. First, within the complete DG framework, entropy and statistical weights are themselves dual consequences of the combinatorial growth of accessible procedure chains in $\mathcal{P}([s])$ (Path B of the companion papers [8, 9]). Thermal screening is not an external cause that alters the monoid; rather, the operational blur induced by finite resolution (Condition Π1 at finite temperature) structurally renders the long-range topological constraint invisible to local probes. The change in $\pi_1(O([s]))$ is the primary structural event; thermodynamic screening is its macroscopic manifestation, not its cause. Second, the DG language is not merely a redescription: the same formalism — accessible procedure set $\mathcal{P}([s])$, its topology $O([s])$, and the homotopy sequence $\{\pi_n\}$ — also classifies ordinary ferromagnetic transitions ($\pi_0$), structural endpoints at $p_{crit}$, finite-size shifts $\Delta T_C(L)$, and the SQUID–Mössbauer observer offset within a single unified language. No existing framework achieves this unification. Third, DG makes a prediction about the KT transition that standard theory does not: the apparent $T_{KT}$ measured by a probe with coarse temporal resolution $\tau \gg \tau_{screening}$ (unable to resolve the vortex-pair unbinding event) will be systematically shifted relative to the intrinsic $T_{KT}$ in a reproducible, probe-dependent direction. A shift of this kind is not by itself distinctive, since conventional dynamic scaling also produces a probe-timescale-dependent apparent $T_{KT}$; the DG-specific component, as for the ferromagnetic case of §8.3, is a further dependence on the sensitivity threshold $\varepsilon_{min}$ at fixed probe timescale, which standard KT theory has no parameter to express.

### 8.1c. Size-Dependent $T_C(L)$: A Quantitative Prediction with Apparatus Coefficient

For a sample of finite size $L$, Condition Π2 restricts $\mathcal{P}([s])$ to procedures acting within $L$. The phase boundary $O([s])$ changes topology when the correlation length $\xi(T)$ reaches $L$. The boundary of distinguishability condition $\langle\sigma_0\sigma_L\rangle \sim L^{-(d-2+\eta)/2}\, e^{-L/\xi} \gtrsim \varepsilon_{min}$ (apparatus threshold) gives $L/\xi(T_C(L)) \approx \kappa \equiv \ln(1/\varepsilon_{min})$, yielding: $\Delta T_C(L) \equiv T_C(\infty) - T_C(L) \sim (\kappa\xi_0 / L)^{1/\nu}$, up to a non-universal prefactor, where $\xi_0$ is the bare correlation length and $\kappa = \ln(1/\varepsilon_{min})$ encodes the apparatus sensitivity threshold $\varepsilon_{min}$. Physically, $\kappa$ counts how many decades of correlator suppression the instrument can resolve: a highly sensitive probe (small $\varepsilon_{min}$, large $\kappa$) can detect the influence of the sample boundary even where the boundary-induced correlation has decayed to a very small residual value, and therefore reports a larger apparent shift $\Delta T_C(L)$ than a coarser probe (large $\varepsilon_{min}$, small $\kappa$) applied to the identical sample. This behaviour is bounded in practice: the formula is a leading-order result valid for $\kappa\xi_0/L \ll 1$, and should not be read as implying an unbounded shift for an arbitrarily perfect instrument; the lower bound on εmin that removes the apparent divergence altogether is given in §8.4. This formula makes three independent predictions absent from Landau theory. First, the scaling exponent $-1/\nu$ is the same as in standard finite-size scaling — a consistency check. Second, the prefactor $\kappa\xi_0$ depends on the apparatus through $\varepsilon_{min}$: different instruments (SQUID, neutron scattering, Mössbauer) with different $\varepsilon_{min}$ should measure systematically different $\Delta T_C(L)$ on the same nanocrystal, with the offset proportional to $\Delta\ln(1/\varepsilon_{min})$. Third, for nickel nanocrystals ($T_C(\infty) = 627$ K, $\nu = 0.705$, $\xi_0 \approx 0.5$ nm), the formula predicts $\Delta T_C \approx 50–100$ K at $L = 10$ nm for $\varepsilon_{min} \sim 10^{-2}$ (SQUID sensitivity), consistent in order of magnitude with independently reported Ni nanoparticle $T_C$ suppression ($\Delta T_C \approx 4–23$ K for $L = 114–23$ nm by thermogravimetric/differential thermal analysis [34]). We stress that this comparison is order-of-magnitude only: no calibration of $\varepsilon_{min}$ against a specific instrument's physical noise floor is attempted here, and the prefactor multiplying $(\kappa\xi_0/L)1/\nu$ is not derived from DG axioms. The figure $\varepsilon_{min} \sim 10^{-2}$ is likewise illustrative rather than a calibrated instrument threshold. Different normalisation conventions for the reference amplitude against which the noise floor is expressed — a single correlation volume, the full sample moment, or the specific observable from which the transition is located — yield values of $\varepsilon_{min}$ differing by many orders of magnitude for the same magnetometer, and the framework as developed here does not fix that convention. This is why the prediction is stated below as a functional dependence on $\varepsilon_{min}$ at fixed $\tau$ rather than as an absolute shift computed from a manufacturer specification. Extrapolating any single fitted prefactor across instruments of very different $\varepsilon_{min}$ without such a calibration would be unjustified; §8.3 below states the DG prediction in a form — the functional dependence of the offset on $\varepsilon_{min}$ at fixed $\tau$ — that does not require this prefactor to be known. Independent finite-size suppression of $T_C$ has also been reported directly for gadolinium, the material used throughout this paper for the Level 2 prediction: in thin films [55], in Gd/W heterostructures [56], and in the universal finite-size scaling analysis of Fe, Co, Ni, and Gd films [57]. Bulk nanocrystalline Gd shows the same behaviour without the film geometry: heat-capacity and AC-susceptibility measurements on inert-gas-condensed Gd give a Curie transition that shifts to lower temperature and broadens as the crystallite size is reduced [47], and spark-plasma-sintered nanocrystalline Gd has a Curie temperature more than 10.7 K below the coarse-grained value [48]. A Monte Carlo simulation of Gd nanoparticles reproduces the same trend, finding $T_C$ falling from 289 K to 245 K as diameter decreases from 10 nm to 1 nm [45]. These results broaden the empirical basis for prediction (ii) beyond the single Ni data point cited above. The attribution of the nanocrystalline shift is not settled: Ref. [47] finds its measured size dependence inconsistent with the finite-size scaling observed in Gd films and assigns the shift instead to the internal pressure exerted by high-angle grain-boundary interface stress — a mechanism acting through the pressure channel of §5.2 rather than through Condition Π2, and one that any finite-size test on consolidated nanocrystalline samples must control for.

A referee may ask whether the renormalization group (RG) already accounts for finite-size effects and therefore renders the DG prediction redundant. The RG predicts $\Delta T_C(L) \sim (\xi_0/L)^{1/\nu} \times \mathrm{f}(L/\xi)$ with the same scaling exponent and no apparatus coefficient. The presence of $\kappa = \ln(1/\varepsilon_{\min})$ in the DG prediction is not a correction to RG — it is structurally absent from RG because RG has no observer. RG integrates out degrees of freedom smaller than a cutoff; DG asks which procedures are admissible for a given observer. These are different questions, and only DG predicts that two instruments measuring the same nanocrystal will obtain different $\Delta T_C(L)$ in proportion to $\Delta\kappa = \Delta\ln(1/\varepsilon_{\min})$.

## 8.1d. Determining $T_C$ from a Single Specimen: an Instrument-Ensemble Protocol

Sections 4.4 and 8.1c show that a single apparatus, applied to a specimen of fixed size $L$, reports an onset temperature shifted from $T_C(\infty)$ by an amount controlled by $\kappa = \ln(1/\varepsilon_{\min})$. This raises a question distinct from the observer-dependence comparison of §3.1: given only *one* physical specimen, can $T_C(\infty)$ be recovered without preparing a size series of different specimens — the comparison that standard finite-size scaling requires?

### Why a single instrument cannot do this alone.

A single measurement yields one number, $T_C(L)$, which depends on two unknown quantities — the true $T_C(\infty)$ and a combined amplitude — and therefore cannot be inverted. Correcting for the apparatus requires comparing at least two independent estimates.

### The instrument-ensemble hierarchy.

Consider a fixed specimen probed by $N$ independent techniques with distinct apparatus thresholds $\kappa_1, \ldots, \kappa_N$, each reporting an apparent onset related to the true value by $T_C(\kappa) =$ $T_C(\infty) - B\kappa^p$, $p = 1/\nu$ (§8.1c). Three regimes follow directly from counting unknowns against equations:

N = 1: no correction is possible; the raw, apparatus-shifted value is reported with unknown sign and magnitude of bias.

N = 2: two equations, three unknowns ($T_C(\infty)$, $B$, $p$); solvable only if $p = 1/\nu$ is supplied externally, from renormalisation-group theory for the material’s universality class (§8.1e below) — not from Landau theory, which predicts the classically wrong value $p = 2$.

N ≥ 3: three equations are sufficient to fit $T_C(\infty)$, $B$, and $p$ simultaneously from the ensemble itself, with no external input of any kind — not the material’s universality class, not another specimen, not Landau theory. This is the self-contained regime.

**Worked example 1: Ni nanocrystal (§8.1c parameters).**

Using the parameters already adopted in §8.1c ($T_C(\infty) = 627$ K, $\nu = 0.705$, $\xi_0 = 0.5$ nm, $L = 10$ nm) [54], calibrated so that a SQUID-sensitivity instrument ($\varepsilon_{min} \sim 10^{-2}$) reproduces the 50–100 K order of magnitude already quoted there, synthetic measurements from six hypothetical techniques of increasing sensitivity (Table 6a) were generated with 3 K instrumental scatter.

Table 6a. Worked example 1, Ni nanocrystal: synthetic instrument ensemble. The four rows are not measurements. They are generated from the shift formula of §8.1c for four hypothetical instruments of differing sensitivity $\varepsilon_{min}$, using $T_C(\infty) = 627$ K, $\nu = 0.705$, $\xi_0 = 0.5$ nm and $L = 10$ nm, with 3 K instrumental scatter added. Here $\kappa = \ln(1/\varepsilon_{min})$, and the raw bias is the difference between the generated value and the assumed true $T_C(\infty)$.

| Technique | $\kappa$ | $T_C$ measured (K) | Raw bias (K) |
| --- | --- | --- | --- |
| SQUID ($\varepsilon_{min} = 10^{-2}$) | 4.61 | 557.1 | −69.9 |
| AC susceptometer ($10^{-3}$) | 6.91 | 492.3 | −134.7 |
| Neutron scattering ($10^{-4}$) | 9.21 | 426.6 | −200.4 |
| Mössbauer ($10^{-6}$) | 13.82 | 271.9 | −355.1 |

Fitting $T_C(\infty)$, $B$, $p$ jointly from these four points alone, with no assumed $\nu$, recovers $T_C = 634.1$ K (true 627.0 K, error +1.1%) and $p = 1.393$ (true $1/\nu = 1.418$). A Monte Carlo study over 200 noise realisations gives the precision as a function of $N$ (Table 6b).

Table 6b. Precision of the recovered $T_C(\infty)$ as a function of the number $N$ of instruments in the ensemble. Values are from a Monte Carlo study over 200 noise realisations of the synthetic data of Table 6a, with assumed true value $T_C(\infty) = 627$ K. The mean approaches that value and the standard deviation falls monotonically as $N$ increases.

| N instruments | mean $T_C$ (K) | std. dev. (K) |
| --- | --- | --- |
| 3 | 634.2 | 38.1 |
| 4 | 629.0 | 11.7 |
| 5 | 626.9 | 8.8 |
| 6 | 626.0 | 6.3 |

**Worked example 2: confined water at its liquid–vapour critical point.**

As an independent material, consider water confined in an 8 nm nanopore (a geometry documented in the confined-fluid literature [58]), near its bulk liquid–vapour critical point $T_C(\infty) = 647.096$ K [59], in the 3D Ising universality class ($\nu = 0.63$) [53]. This is a genuinely different transition from the water/ice example below: the liquid–vapour point is second-order, with a diverging correlation length, unlike the first-order freezing transition (Table 7).

Table 7. Worked example 2, confined water at its liquid–vapour critical point: synthetic instrument ensemble. Generated exactly as in Table 6a, for water in an 8 nm nanopore with assumed true $T_C(\infty) = 647.096$ K and 3D Ising $\nu = 0.63$. The four rows are not measurements.

| Technique | $\kappa$ | $T_C$ measured (K) | Raw bias (K) |
| --- | --- | --- | --- |
| Dielectric probe ($10^{-2}$) | 4.61 | 623.0 | −24.1 |
| Calorimetry ($10^{-3}$) | 6.91 | 599.4 | −47.7 |
| SAXS / neutron scattering ($10^{-4}$) | 9.21 | 571.7 | −75.4 |
| High-resolution ellipsometry ($10^{-6}$) | 13.82 | 502.8 | −144.3 |

The four-instrument self-consistent fit gives $T_C = 649.1$ K (true 647.096 K, error +0.31%) and $p = 1.565$ (true $1/\nu = 1.587$) — recovered without supplying $\nu$, consistent with the Ni result above. Precision again improves with $N$: 4.3 K ($N = 3$) to 1.7 K ($N = 4$).

**Range of validity.**

This extrapolation inherits the leading-order character of the underlying formula (§8.1c): it is valid for $\kappa\xi_0/L \ll 1$. Combining instruments whose $\kappa$ values span too wide a range pushes the fit outside this regime and produces unphysical results (in a numerical check, an unrestricted six-instrument fit spanning $\kappa$ from 4.6 to 23 returned a negative inferred $T_C$ for the most sensitive hypothetical instrument). The ensemble of instruments used for extrapolation must therefore be chosen to remain within the small-parameter regime, exactly as §8.1c already requires for a single instrument.

### 8.1e. The N = 2 Fallback: What a Universality Class Is, and What Misidentifying It Costs

The $N \geq 3$ protocol above requires no assumption about universality class. Below three instruments, however, the exponent $p = 1/\nu$ must be supplied externally, and it is worth stating precisely what this input is, where it comes from, and what identifying it incorrectly costs — since this is the only place in the present protocol where anything resembling an external assumption enters.

A universality class is fixed by three structural facts about the transition: the spatial dimensionality $d$ (this local, dimensionality-only use of $d$ is unrelated to the layer thickness or molecular diameter denoted by the same symbol in the source formulas quoted in §5.5–§5.6); the symmetry and dimensionality $n$ of the order parameter (Ising, $n = 1$; XY, $n = 2$; Heisenberg, $n = 3$); and the range of the interaction (short- versus long-range). It is *not* fixed by chemical composition, by whether the material is a metal or an insulator, or by single-crystal versus polycrystalline form (though quenched disorder can change the effective class via the Harris criterion if it is relevant).

**A simple illustration: water, and why not every water transition has a class at all.**

Ordinary freezing (water ↔ ice) is first-order: a latent heat, no diverging correlation length, and consequently no universality class in this sense at all — the entire apparatus of this section does not apply to it. The liquid–vapour critical point of water (§8.1d above) is second-order and does have a class — and, famously, a counter-intuitive one: simple fluids including water fall into the 3D Ising class ($\beta \approx 0.326$), not the classical mean-field class ($\beta = 1/2$) that Landau theory itself predicts [53]. This distinction — not every transition has a class, and the class a transition does have is not always the naive one — is worth stating explicitly before the numerical example below.

**Numerical cost of misidentifying the class, with sign.**

A single near-$T_C$ order-parameter curve was fit assuming an incorrect $\beta$, to quantify the resulting bias in the extracted $T_C$, using literature exponent values for the two classes [53, 54] (Table 8).

Table 8. Bias in the extracted $T_C$ when the universality class is misidentified. A single near-$T_C$ order-parameter curve was fitted with an assumed $\beta$ differing from the true value; the last column gives the resulting error in $T_C$, in kelvin and as a percentage of it. Exponent values are taken from Refs. [53, 54]. An assumed $\beta$ smaller than the true value overestimates $T_C$, and conversely.

| Case | True $\beta$ | Assumed $\beta$ | $T_C$ error |
| --- | --- | --- | --- |
| Water crit. pt., true 3D Ising vs. assumed mean-field | 0.326 | 0.5 | +5.55 K (+0.86%) |
| Water crit. pt., reverse | 0.5 | 0.326 | −3.04 K (−0.47%) |
| Gd, true Heisenberg vs. assumed Ising | 0.365 | 0.326 | −0.25 K (−0.09%) |
| Gd, reverse | 0.326 | 0.365 | +0.40 K (+0.14%) |

The sign follows a fixed rule: an assumed $\beta$ smaller than the true value *overestimates* $T_C$; an assumed $\beta$ larger than the true value *underestimates* it. A smaller assumed $\beta$ flattens the model curve near $T_C$ and steepens it further away, so matching it to data that in fact rises more gradually forces the fit to push $T_C$ upward, and conversely.

The magnitude of the error is set by how *different* the two classes are, not merely by which ones are confused: mistaking mean-field for a real universality class (water) costs an order of magnitude more (0.5–0.9%, 3–5.5 K) than mistaking two real, neighbouring classes for each other (Ising versus Heisenberg for Gd, 0.06–0.14%, 0.2–0.4 K). The practical implication is that the dominant risk is a qualitatively wrong class assumption, not a fine distinction between microscopically similar ones — and that risk is exactly what the $N \geq 3$ protocol of §8.1d removes entirely.

### 8.1f. A Stronger Self-Contained Alternative: Field-Sweep Data on a Single Specimen

If the available instrument can sweep applied field $H$ as well as temperature on the same specimen, $T_C$, $\beta$, and $\gamma$ can in principle be extracted jointly from the Arrott–Noakes equation of state, $(H/M)^{1/\gamma} = (T - T_C)/T_1 + (M/M_1)^{1/\beta}$, already the basis of the Landau–Belov–Arrott framework referenced in §8.2. A numerical test on synthetic Gd-like data (16 temperatures × 6 fields, 1% noise, deliberately offset initial guesses) recovered $T_C$ to +0.81% from a single global nonlinear fit, but $\beta$ and $\gamma$ individually to only ≈15% — a known practical difficulty of the Arrott method, caused by strong correlation between the exponents and the equation-of-state amplitudes in a single blind fit, not an artefact of the present framework. In practice this requires the standard iterative modified-Arrott-plot refinement, not a single unconstrained fit, to separate $\beta$, $\gamma$ reliably; the more robust and immediately usable result of the present test is that $T_C$ itself is comparatively insensitive to this degeneracy.

### 8.1g. What This Adds Beyond Finite-Size Scaling and the Renormalisation Group

The mechanism invoked throughout §8.1d–f is not new: it is the same apparatus-dependent shift already derived in §8.1c. What is new is the *axis of extrapolation*. Standard finite-size scaling and the renormalisation group extrapolate to $T_C(\infty)$ along the axis of physical sample size $L$ — requiring a prepared series of differently sized specimens of the same material, and requiring $\nu$ to be supplied from renormalisation-group theory or independently measured across that same size series. Standard theory has no second axis: it contains no parameter for apparatus sensitivity at all, and therefore offers no route to $T_C(\infty)$ from a single specimen.

The present result is the complementary protocol along that missing axis: given three or more instruments of differing sensitivity applied to *one* fixed specimen, $T_C(\infty)$, the shift amplitude, and the exponent $p = 1/\nu$ are all recoverable self-consistently, without a size series and without importing $\nu$ from theory. This does not replace finite-size scaling or the renormalisation group, which remain the correct and, for $N \leq 2$, necessary source of $\nu$; it supplies a route to the same number that neither framework offers on its own, because neither models the measuring apparatus. The result is falsifiable in the same sense as §8.1c: a null finding — instruments of different $\varepsilon_{min}$ on the same specimen all reporting the same onset temperature within error — would remove the effect this protocol is built to correct for.

## 8.2. What the Present Framework Adds

A direct objection should be addressed before the list below: finite-size rounding of transition temperatures, and its dependence on measurement resolution, are not new — they are textbook content of classical finite-size scaling theory. What that theory does not contain is an independent, apparatus-specific parameter: standard finite-size scaling relates $\Delta T_C(L)$ to $L$, $\xi_0$, and $\nu$ alone, with no term for the sensitivity of the instrument doing the measuring. The present framework predicts that two instruments of different sensitivity $\varepsilon_{min}$, applied to the identical sample at the identical size $L$, should report systematically different $\Delta T_{\mathrm{C}}(L)$, with the offset scaling as $\Delta\ln(1/\varepsilon_{\min})$ (§8.1c). This is not a restatement of finite-size scaling; it is an additional, independent dependence that standard finite-size scaling theory has no parameter to accommodate, and that a null result (no offset between instruments of different $\varepsilon_{\min}$) would directly falsify.

- Geometric dependence of $T_{\mathrm{C}}$ through $\mathcal{P}([s])$ and Conditions Π1–Π3.
- Structural classification of nucleation centres by which procedure they add to $\mathcal{P}([s])$. The DG account of nucleation should be stated as plainly as possible: nucleation is not the appearance of a droplet but the moment at which a new procedure becomes admissible — the local acquisition, at a point or defect, of the topology of the new phase, after which it can propagate by composition of already-admissible local procedures.
- Observer-dependent $T_{\mathrm{C}}$: different apparatus $\Rightarrow$ different onset temperatures, structurally.
- Structural disappearance of $T_{\mathrm{C}}$ at $p_{\mathrm{crit}}$: not $T_{\mathrm{C}} \rightarrow 0$ but loss of the distinction itself.
- Structural origin of new degrees of freedom (domains, vortices, defects). Landau theory describes these objects once postulated but does not explain why qualitatively new, independent ways of distinguishing a state emerge. In the DG framework, a magnetic domain is a new connected component of $O([s])$ created when a topological transition leaves the structure locally disconnected; a vortex is a nontrivial element of $\pi_1(O([\mathrm{s}]))$ — the same object that classifies the Kosterlitz–Thouless transition; and a defect is a point at which $\mathcal{P}([\mathrm{s}])$ is locally restricted, so that the accessible procedure set differs from its bulk value in a neighbourhood of that point. None of these is introduced as an additional postulate: each is forced by the topology of $O([s])$ once the phase structure is specified.

A conceptual contribution of the present paper is the taxonomy of §3.1, which separates three levels of $T_{\mathrm{C}}$ dependence that the experimental literature conflates as ‘scatter’: material dependence (different objects $[s]$), strict observer-dependence (same $[s]$, different $\mathcal{P}$), and parametric dependence (pressure or field deforming $[s]$ continuously). Only the second level has no analogue in Landau theory. The first is accommodated post hoc by Landau through composition-dependent coefficients — as illustrated by the extreme sensitivity of the AFM↔FM transition temperature in Fe-Rh to stoichiometry, long-range B2 chemical order parameter $S$, and sample preparation method [12, 13], none of which is predicted structurally. The third level is where the genuinely new falsifiable prediction lies: the structural endpoint at $p_{crit}$ where $\chi(T)$ becomes featureless for all $T$ simultaneously. The finite-field separation of thermodynamic markers documented in a companion paper [60] falls precisely within Level 3 of this taxonomy: an applied magnetic field continuously deforms *[s]*, and different observables (susceptibility peak, heat-capacity maximum, MCE maximum, Young’s modulus minimum) probe distinct aspects of the deformed accessibility structure. Within extended Landau–Belov–Arrott theory this produces the documented $H^{2/3}$ scaling of $\Delta T_{marker}(H)$ and the field-independent $C_m(H) \approx$ const criterion (equivalent via Maxwell relation to $\partial^2 M/\partial T^2 = 0$). These are Level 3 phenomena and are consistently described within both Landau–Belov–Arrott theory and the DG framework as parametric deformation of *[s]* by $H$. The two descriptions are complementary and mutually consistent. The strictly new Level 2 prediction of the present paper is not that two techniques yield different $T_C$ on the same Gd crystal at $H = 0$ — conventional critical dynamics predicts that as well — but that a residual offset proportional to $\Delta\ln(1/\varepsilon_{min})$ survives at fixed probe timescale once the $\tau_{probe}$-dependent dynamic shift has been subtracted (§8.3). Neither the Belov–Arrott framework, which treats $T_C$ as procedure-independent in zero field, nor dynamic scaling, which contains no apparatus-threshold parameter, has a term of this kind.

## 8.3. Falsifiability

The observer-dependent effects predicted here are falsifiable in principle but require experimental conditions that cleanly separate geometric and apparatus constraints from classical nanoscale fluctuations. The distinguishing signature is reproducibility structure: classical fluctuations produce stochastic scatter in onset temperatures, while the DG framework predicts systematic, apparatus-dependent offsets that are reproducible across nominally identical experimental runs with the same observer type. A programme of cross-apparatus comparison — acoustic, optical, and calorimetric detection of the same transition in the same sample — would constitute a direct test (the corresponding programme for the paraffin system is set out in Supplement 2), provided the comparison is designed so that the sensitivity threshold $\varepsilon_{min}$ and the probe timescale $\tau_{probe}$ are varied independently: the DG framework predicts structured, reproducible divergences between onset temperatures that persist at fixed $\tau_{probe}$, whereas conventional dynamic scaling predicts divergences controlled by $\tau_{probe}$ alone. For the offset $\Delta\ln(1/\varepsilon_{min})$ to be a measured quantity rather than a bookkeeping choice, the threshold must be referred to a common normalisation for the techniques compared: $\varepsilon_{\min}$ is determined for each procedure as the smallest normalised amplitude of one and the same transition observable that the procedure resolves at a stated signal-to-noise criterion, with the reference amplitude fixed in advance and identically for both. Thresholds referred to different observables — a bulk moment for one technique and a local hyperfine field for the other — are not commensurable, and their difference carries no predictive content. We acknowledge that no such systematic programme has been performed to date, and that distinguishing DG observer-dependence from classical finite-size effects is a genuine experimental challenge that the framework currently does not resolve quantitatively. This is distinct from the specific thermocouple- and audio-based tests described below: those constitute a first, single-laboratory step toward Predictions (i) and (ii), not the full multi-technique cross-apparatus programme envisaged here, which remains to be carried out.

A more concrete test concerns method-dependent $T_C$ discrepancies on the same sample. Systematic differences between $T_C$ determined from magnetization, initial susceptibility, and heat capacity on the same sample have been documented in the rock magnetism literature [61], where they are attributed post hoc to different physical processes dominating each observable (domain wall motion, superparamagnetic relaxation, rotation processes). The DG framework makes a stronger prediction: the offset $\Delta T_C$ between a SQUID dc magnetometer (bulk macroscopic response, slow temporal resolution $\tau \sim 1$ s) and Mössbauer spectroscopy (local hyperfine field, fast $\tau \sim 10^{-8}$ s) applied to the same high-purity single crystal should be: (i) reproducible across multiple runs; (ii) systematic in sign (Mössbauer, probing shorter timescales, will detect the onset of local magnetic order at higher temperature than the SQUID, which averages over the full bulk); and (iii) independent of sample shape after demagnetization correction. Standard equilibrium phenomenology has no mechanism for predicting the sign or magnitude of such an offset and would attribute it to experimental uncertainty. Standard dynamic theory, however, does have one, and that distinction is decisive here. The more exacting alternative is dynamic critical scaling: the spin relaxation time diverges as $\tau \sim \xi^z$ near $T_C$ (critical slowing down, invoked in §8.4), so a probe with fixed measurement time $\tau_{\text{probe}}$ reports an apparent onset shifted from equilibrium $T_C$ by an amount growing as $\tau_{\text{probe}}$ shrinks — qualitatively the same sign as predicted here. Distinguishing the two accounts requires the quantitative, not merely qualitative, form of the offset: dynamic scaling predicts a specific power-law dependence on $\tau_{\text{probe}}$ set by the dynamic critical exponent z, whereas the present treatment is formulated as a function of $L$ (through $\kappa = \ln(1/\varepsilon_{\min})$, §4.4) rather than of $\tau$ directly. Establishing whether $\Delta T_C$ (SQUID, Mössbauer) follows the same $\tau$-dependence as independently measured critical dynamics of Gd, or departs from it, is necessary to separate the two accounts, and is not yet demonstrated in this paper. Stated plainly: a SQUID–Mössbauer offset by itself would not distinguish DG from conventional critical dynamics, and is not offered here as though it would. The DG-specific test is instead a residual dependence on an independently controlled component of the admissible procedure set, measured after the conventional $\tau_{\text{probe}}$-dependent shift has been characterised and subtracted. One such component follows directly from §8.1c: dynamic critical scaling depends on $\tau_{\text{probe}}$ alone and has no mechanism to depend on the apparatus threshold $\varepsilon_{\text{min}}$, whereas the present framework predicts $\Delta T_{\text{C}} \propto \Delta\ln(1/\varepsilon_{\text{min}})$ at fixed $\tau$. Comparing two instruments of the same type and temporal resolution but different sensitivity — for instance successive SQUID generations with different noise floors — applied to nanocrystals of the same size would therefore isolate the $\varepsilon_{\text{min}}$-dependence from any $\tau$-dependent critical-slowing-down contribution: a null result would favour dynamic scaling alone, while a systematic offset proportional to $\Delta\ln(1/\varepsilon_{\text{min}})$ would support the present account. The primary Level 2 prediction of this paper is accordingly the $\varepsilon_{\text{min}}$-dependence at fixed $\tau_{\text{probe}}$, and not the cross-technique offset. A cross-technique comparison on the same high-purity Gd single crystal used in [10], measuring $T_{\text{C}}$ simultaneously by SQUID, Mössbauer spectroscopy, and neutron scattering, is retained as a useful complement rather than a decisive test, and is interpretable as evidence for Level 2 observer-dependence (§3.1) only once the dynamic contribution has been independently characterised. Figure 10 illustrates the structural origin of the predicted offset.

Making that subtraction operational requires the contributions to the observed onset temperature to be separated explicitly. Writing $T_{\text{obs}} = T_{\text{C}} + \Delta T_{\text{dyn}}(\tau_{\text{probe}}, \omega, \mathrm{d}T/\mathrm{d}t) + \Delta T_{\text{sp}}(\xi_{\text{probe}}, L) + \Delta T_{\text{th}}(\varepsilon_{\text{min}}) + \Delta T_{\text{sys}}$, the four correction terms are, respectively, the conventional dynamic shift set by critical slowing down, the shift associated with the spatial locality of the probe, the DG threshold term predicted here — whose structural origin is illustrated schematically in Figure 11 — and the residual systematic error of the apparatus. Each is fixed by a separate measurement: $\Delta T_{\text{dyn}}$ by an independent frequency or scan-rate sweep on the same specimen; $\Delta T_{\text{sp}}$ by a series in which the spatial locality of the probe alone is varied; $\Delta T_{\text{th}}$ by varying the detection threshold within a single technique, at fixed $\tau_{\text{probe}}$, fixed geometry, and fixed specimen; and $\Delta T_{\text{sys}}$ by the usual calibration controls. Cross-technique comparison is interpretable only once the first, second, and fourth have been established independently. It follows that the cleanest available test of Level 2 observer-dependence is not SQUID against Mössbauer spectroscopy, which differ simultaneously in $\tau_{\text{probe}}$, in $\xi_{\text{probe}}$, and in $\varepsilon_{\min}$, but a single instrument, a single physical detection channel, a single specimen and a single measurement bandwidth, with several thresholds $\varepsilon_{\min}$ imposed within the measurement procedure itself. The threshold $\varepsilon_{\min}$ must be implemented as part of the physical measurement procedure, either directly in the detector electronics or in a real-time acquisition and decision stage that determines which state differences are actually registered — a comparator or trigger, an online event selection, a firmware threshold setting the moment of detection, or a feedback loop released when a preset level is crossed. Written as a composition, the admissible procedure is then $P_{\varepsilon} = P_{\text{coupling}} \circ P_{\text{acquisition}} \circ P_{\text{decision},\varepsilon}$, and varying $\varepsilon$ alters its last physically realised stage, hence the measurement morphism actually available. A threshold imposed only retrospectively, on a fully recorded data set, is a different matter: it leaves $\mathcal{P}([s])$ unchanged, altering only the map from data already obtained to the reported value of $T_{\text{C}}$. Such a cutoff is not covered by Conditions Π1–Π3, does not define a different admissible procedure set, and therefore cannot by itself constitute a test of strict observer-dependence. Accordingly, the proposed experiment varies a hardware or real-time detection threshold while holding the probe coupling, bandwidth, temporal resolution, sample geometry, and thermal protocol fixed; offline reanalysis at different numerical cutoffs may serve as a robustness check on the analysis, but not as the primary test. No material-specific expression yet exists within Path A from which $\Delta T_{\text{th}}$ could be computed in kelvin in advance of such a measurement: the framework fixes its sign and its logarithmic dependence on $\varepsilon_{\min}$, not its amplitude.

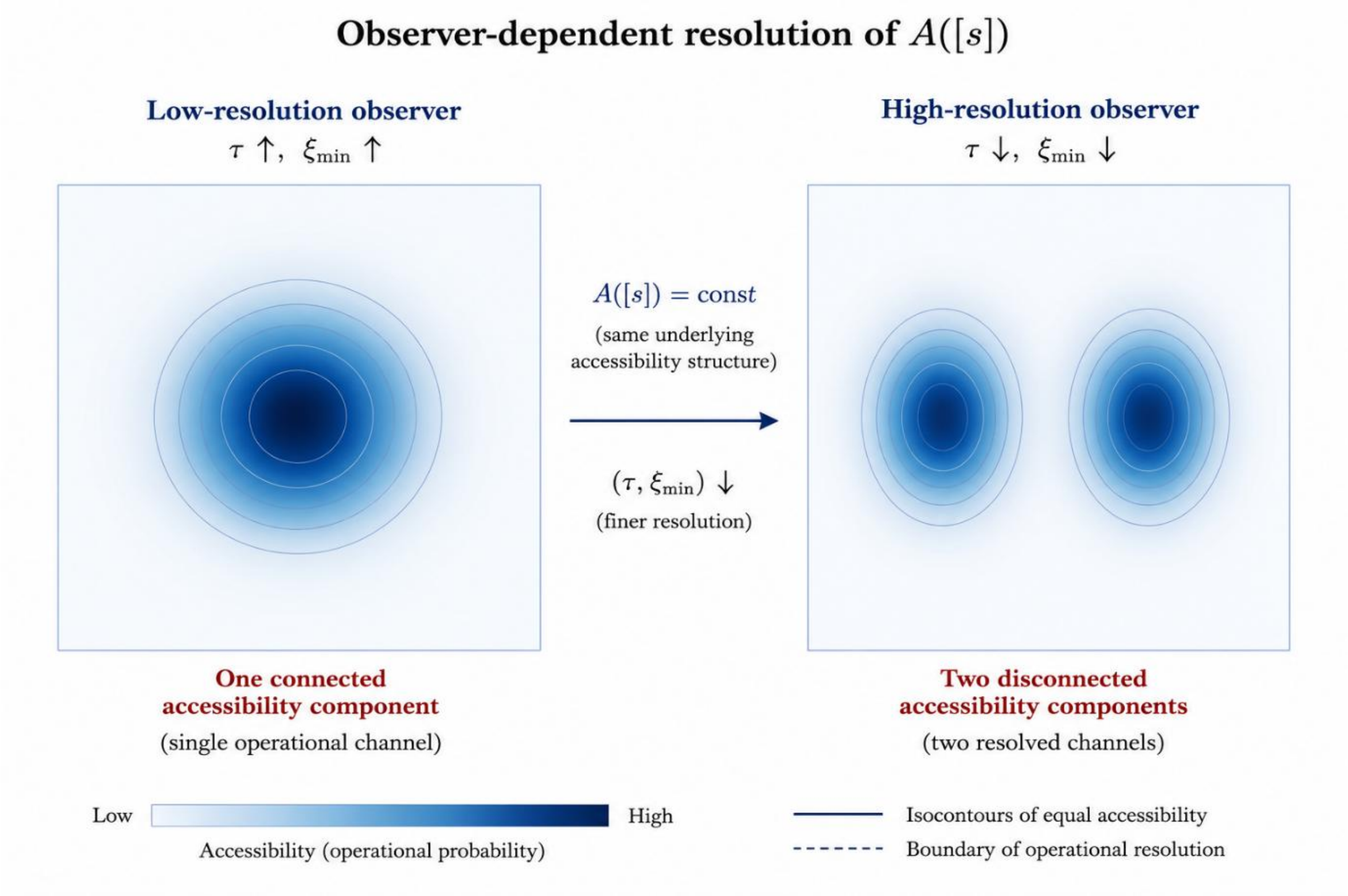

Figure 11. Observer dependence of the accessibility structure $A([s])$. The underlying accessibility structure is identical in both panels, but different observational resolutions lead to different operational descriptions. A coarse observer $(\tau \uparrow, \xi_{\min} \uparrow)$ cannot resolve the internal separation and identifies a single connected accessibility component. A higher-resolution observer $(\tau \downarrow, \xi_{\min} \downarrow)$ resolves two disconnected accessibility components. The figure illustrates that the distinguishability structure depends on observational resolution while the underlying physical accessibility structure remains unchanged.

No feature of $A([s])$ itself changes between the two panels of Fig. 11; only the resolving power of the procedure used to probe it changes. This is the structural origin of the predicted reproducible, sign-definite SQUID–Mössbauer $T_C$ offset described above: the offset is not measurement error but a direct readout of how many structurally distinct channels a given procedure can resolve. The diagram illustrates the structural mechanism only, and does not by itself separate that mechanism from the conventional dynamic contribution discussed above.

A third, even more accessible test does not require SQUID or Mössbauer instrumentation at all: differential scanning calorimetry (DSC) and vibrating-sample magnetometry applied to the same ferromagnetic sample at systematically different scan rates should, according to the DG framework, yield systematically different onset temperatures, since scan rate sets the effective temporal resolution $\tau$ entering Condition Π3. Scan-rate dependence on its own is not diagnostic, since the conventional $\tau_{\mathrm{probe}}$-dependent dynamic shift produces it as well. The DG-specific measurement in the same apparatus is a comparison at fixed scan rate between detection channels of different sensitivity threshold, or the residual offset remaining once the measured scan-rate dependence has been extrapolated to zero rate. Both are available with equipment present in essentially any condensed-matter laboratory.

The present experimental study does not test whether the structural transition region is finite, since such broadening is expected for multicomponent paraffin independently of DG (§7.6). What it tests is whether distinct measurement procedures assign reproducibly different transition temperatures to the same specimen under identical external conditions. The remaining DG predictions described above are left for future experimental investigation.

To state falsifiability concretely rather than only in principle, the present framework would be considered falsified — or at minimum, in need of substantial revision — if:

- all admissible procedure sets consistently identify the same transition temperature, within experimental accuracy, across repeated cross-technique comparisons on the same specimen, once systematic effects (geometry, purity, calibration) are removed;
- the apparatus coefficient $\kappa = \ln(1/\varepsilon_{\mathrm{min}})$ is absent from finite-size scaling of $T_{\mathrm{C}}(L)$, i.e. if $\Delta T_{\mathrm{C}}(L)$ depends only on $\xi_0$ and $\nu$ with no measurable dependence on instrument sensitivity;
- the structural endpoint predicted in §5 is instead found to be an ordinary quantum critical point, with diverging rather than vanishing critical fluctuations as $p \rightarrow p_{\mathrm{crit}}$.

## 8.4. Open Questions

In brief, before the detailed discussion below: Path B, the probabilistic layer, is not yet developed; $\varepsilon_{\mathrm{min}}$ lacks a microscopic derivation from DG axioms alone; the explicit constructions of §3–§6 are worked out for condensed-matter magnetic systems only; no material-specific prediction in kelvin has yet been obtained for the Level 2 offset, Path A fixing its structure, sign, and control-parameter dependence while its absolute magnitude requires a material-specific dynamical completion belonging to Path B; and, as stated above, no experimental test of the framework's genuinely new predictions has yet been completed. Each point is expanded below.

- The numerical value of $p_{\text{crit}}$ is not derived from DG axioms alone: it requires material-specific exchange integrals $J(p)$ as empirical input. This is a structural limitation of Path A — the value of $p_{\text{crit}}$ is an empirical boundary condition, not a theorem.

- Critical exponents require Path B (probabilistic layer), left for future work.

- Quantitative nucleation rates require the thermodynamic apparatus of Path B.

- The connection between $p_{\text{crit}}$ and the quantum critical point deserves separate analysis.

- Items 2–4 above share a common structure: they are quantitative questions that Path A reduces to well-posed problems but cannot solve without the probabilistic layer. Path B (Fisher–Rao metric and thermodynamic apparatus) is identified as the natural and necessary next step.

- Theorem 3 (§3.5) shows why a given degree of freedom — given the distinguishability category $\mathcal{C}_{\text{D}}$ of an already-specified system — becomes the relevant order parameter. A substantially more ambitious question, which this paper does not attempt to answer, is whether the same structural logic could be run in the opposite direction: predicting, for a material whose low-temperature behaviour is not yet known, which macroscopic degree(s) of freedom will become physically meaningful at all. Such a result would amount to a structural account of the emergence of new macroscopic coordinates, not merely their classification once known. We flag this explicitly as an open direction rather than a claim of the present work: nothing in the constructions of §3 establishes that $\mathcal{C}_{\text{D}}$ itself can be derived a priori for an unstudied material, as opposed to being read off from already-known experimental behaviour.

- The canonical construction of $\mathcal{C}_{\text{D}}$ from first principles for quantum many-body systems (beyond the single-observable, mean-field case treated here) is an open problem. For a uniaxial ferromagnet with magnetisation as the sole observable, the construction is unique. For systems with multiple competing order parameters or quantum entanglement between subsystems, the category $\mathcal{C}_{\text{D}}$ must be constructed from a Hamiltonian or operator algebra, and the conditions under which this construction is unique (rather than phenomenologically chosen) require separate treatment.

- The lower bound on $\varepsilon_{\text{min}}$ and the behaviour of $\Delta T_{\text{C}}(L)$ in the limit $\varepsilon_{\text{min}} \rightarrow 0$ requires clarification. The formula $\Delta T_{\text{C}}(L) \sim (\kappa\xi_0/L)^{1/\nu}$ with $\kappa = \ln(1/\varepsilon_{\text{min}})$ apparently diverges as $\varepsilon_{\text{min}} \rightarrow 0$. This is not a physical divergence: $\varepsilon_{\text{min}}$ is bounded below by the standard quantum limit of measurement $\varepsilon_{SQL} \sim \hbar/(k_B T\tau)$, which is finite for any realisable measurement at finite temperature. A critical clarification is required: the $\tau$ appearing in this formula is the relaxation time of the system as defined in Condition П3 — it is a property of the physical system, not the duration of the experimenter’s measurement session. Condition П3 requires that the measurement procedure complete within the system’s relaxation time $\tau_{sys}$; extending the measurement beyond $\tau_{sys}$ means the system relaxes to a different class $[s']$ during the procedure, making the measurement inadmissible by definition. The spin relaxation time $\tau_{spin}$ of a ferromagnet near $T_C$ diverges as $\tau_{\text{spin}} \propto | T - T_C |^{-z\nu}$, where $z$ is the dynamic critical exponent and $\nu$ is the correlation-length exponent (critical slowing down), but remains finite at any $T \neq T_C$. Therefore $\kappa_{max} = \ln(k_B T\tau_{sys}/\hbar)$ is a property of the system at temperature $T$, finite at all $T \neq T_C$, and diverges only at $T = T_C$ itself — where critical slowing down makes any admissible procedure impossible by Condition П3. For a finite system of size $L$, the critical slowing down is strictly bounded from above by the finite-size cutoff of the correlation length ($\xi \leq L$), which limits the maximum relaxation time to $\tau_{max}(L) \sim \tau_0(L/\xi_0)^z$, where $z$ is the dynamic critical exponent. Consequently $\kappa_{max}(L) = \ln(k_B T\tau_{max}(L)/\hbar) = z \cdot \ln(L/\xi_0) + \text{const}$ remains strictly finite for any non-zero $L$, naturally removing the mathematical divergence of $\Delta T_C(L)$ as $L \to 0$. The apparent paradox of $\kappa \to \infty$ therefore dissolves twice over. It arises in the first place from conflating the system’s relaxation time $\tau_{sys}$ with the experimenter’s choice of session duration. It is removed a second time, independently of that conflation, by the finite-size bound on $\kappa_{max}(L) = z \ln(L/\xi_0) + \text{const}$, which stays finite for every non-zero sample size even if $\varepsilon_{SQL}$ is disregarded. The derivation of $\varepsilon_{SQL}$ from DG axioms is left for Path B.

- The relation between the DG structural endpoint at $p_{crit}$ and the Stoner instability criterion requires explicit discussion — recently investigated from first principles for Ni itself [62]. This is the same alternative raised whenever the exchange integral $J(p)$ is invoked directly: a vanishing or sign-changing $J(p)$ is, in standard band theory, equivalent to the Stoner criterion falling below unity, since $J(p)$ enters $I \cdot D(E_F)$ through the exchange-correlation kernel, where $I$ is the Stoner exchange integral (exchange interaction parameter) and $D(E_F)$ is the electronic density of states at the Fermi energy $E_F$. In standard band theory, ferromagnetism disappears when the Stoner criterion $I \cdot D(E_F)$ falls below unity due to broadening of the d-band under pressure. The Stoner picture predicts that the system crosses into a Pauli paramagnet with a finite, weakly enhanced susceptibility $\chi = 2\mu_B^2 D(E_F)/(1 - I \cdot D(E_F)) \neq 0$ above $p_{crit}$, with enhanced paramagnetic fluctuations near the Stoner boundary. The DG prediction is qualitatively different: $\chi(T)$ should be smooth, featureless, and without enhancement at any temperature above $p_{crit}$. A high-pressure neutron measurement of $\chi(T, p)$ in Ni that finds enhanced paramagnetic fluctuations above the ferromagnetic collapse would favour Stoner; a perfectly smooth, Curie-law $\chi(T) \propto 1/(T - \theta)$ with $\theta \rightarrow 0$ continuously and no critical fan would favour DG. This is an operationally sharp distinction.

- The compatibility of the $p_{crit}$ prediction with the fluctuation–dissipation theorem (FDT) requires explicit treatment. The FDT states $\chi \propto \int \langle \delta M(t) \delta M(0) \rangle \mathrm{d}t$. A precision is necessary here: it is not $\chi$ itself that is predicted to vanish above $p_{crit}$ — the smooth paramagnetic response (Curie–Weiss for localised moments, Pauli-like for itinerant electrons, §5.3(iii)) remains finite and fully FDT-compliant. What vanishes is the critical, ordering-associated part of $\chi$: the divergent contribution associated with approaching a symmetry-distinguishing transition. In the DG framework this is not a suppression of fluctuations by an energy gap (which would violate FDT at finite $T$) but a structural consequence of the $M{\uparrow}/M{\downarrow}$ distinction ceasing to be an admissible observable above $p_{crit}$: the procedure “distinguish $M{\uparrow}$ from $M{\downarrow}$” no longer belongs to $\mathcal{P}([s])$ because $O([s])$ has lost its $\mathbb{Z}_2$ topology, even though the procedure “measure the instantaneous value of $M$” remains admissible and contributes the ordinary paramagnetic background. In this sense the vanishing critical response is not a statement about suppressed fluctuations of an existing degree of freedom, but about the non-existence of the ordering degree of freedom as a distinguishable observable — a statement outside the domain of FDT, which presupposes that the observable whose fluctuations are in question exists. This reading forecloses a potential loophole worth making explicit: if the $M{\uparrow}/M{\downarrow}$ distinction merely became unobservable while the underlying local moments continued to fluctuate microscopically, that would be a straightforward violation of FDT — a real fluctuating quantity does not stop fluctuating because no admissible procedure can resolve it. The DG claim is therefore the stronger, physically committal one: at $p_{crit}$ the ordering degree of freedom itself leaves the low-energy Hamiltonian, coincident with the exchange-correlation Stoner criterion $I \cdot D(E_F)$ crossing unity from below; the closure of $\mathcal{P}([s])$ is the structural signature of this Hamiltonian-level fact, not an independent restriction imposed on top of it. This sharpens rather than weakens the falsifiable content, because it identifies the correct comparison theory: a bare mean-field Stoner criterion has, by construction, no fluctuations to compare against, so the physically relevant alternative is fluctuation-corrected (paramagnon, Moriya-type) spin-fluctuation theory, which generically predicts a continuous approach to a Stoner instability accompanied by enhanced, slowly relaxing paramagnetic fluctuations — the itinerant-electron analogue of critical slowing down. DG predicts the absence of any such residual enhancement at $p_{crit}$: the channel closes abruptly rather than asymptotically. Observation of paramagnon-type enhancement on approach to $p_{crit}$, of the kind documented in other nearly-ferromagnetic itinerant metals, would favour the standard spin-fluctuation account and falsify the DG structural endpoint; a genuinely featureless approach from both sides, with no residual slowing down, would favour DG over both the bare and fluctuation-corrected Stoner pictures. Verifying this interpretation requires showing that all other observables (charge transport, phonon spectrum, structural parameters), and the smooth paramagnetic susceptibility itself, remain well-defined and FDT-compliant above $p_{crit}$ — only the critical, ordering-associated channel is structurally closed. To address energy conservation explicitly: the structural elimination of $M$ at $p_{crit}$ implies that the spin–phonon coupling term in the total Hamiltonian becomes operationally inert: no admissible procedure can perturb the magnetic subspace, so the cross-correlator $\langle \delta E_{\text{phonon}}\, \delta M \rangle \rightarrow 0$ continuously as $p \rightarrow p_{crit}$ from below. This uncoupling does not manifest as a temperature anomaly or step in the phonon spectrum; instead it predicts a smooth, monotonic saturation of the magnetoelastic renormalization of the elastic moduli as $p \rightarrow p_{crit}$ — an independent elastic signature of the DG structural endpoint. This is a testable prediction: if electrical resistivity or phonon softening show sharp anomalies coinciding with the magnetic collapse rather than a smooth saturation, the DG interpretation would be challenged.

A methodological remark: the three formal theorems of §3 (Theorems 1–3) and the Landau limit (Theorem 4) provide the mathematical scaffolding that transforms the qualitative DG language into a structure accessible to rigorous verification. The connection to category theory and algebraic topology — specifically, the identification of $\pi_0(O([s]))$ and $\text{Aut}(\mathcal{C}_D)$ as the relevant topological invariants — situates the framework within established mathematics and allows future refinements to build on a firm foundation. Its role is not to introduce unnecessary formalism but to provide the minimal language in which the distinction between “topology of $O([s])$ changes” and “free energy minimum shifts” can be stated precisely.

It is appropriate to be explicit about the current epistemic status of the framework. At this stage the theory is primarily explanatory: it provides a structural account of known phenomena (superheating, geometry-dependence of $T_C$, observer-dependent onset temperatures) that were previously accounted for only partially or ad hoc. The one genuinely new, qualitatively distinct, and falsifiable prediction is the structural disappearance of $T_C$ at $p_{crit}$ described in §5.3: the simultaneous disappearance of the susceptibility peak, specific-heat anomaly, and spin-wave softening at all temperatures above $p_{crit}$, with no divergence anywhere — a signature not predicted by Landau theory or quantum critical point theory, and testable in principle by future high-pressure magnetic or neutron spectroscopy, though not by present-day instrumentation at the pressures the structurally cleanest candidate material requires (§5.3). The transition from explanatory to fully predictive theory requires Path B (quantitative nucleation rates, critical exponents) and material-specific calculations of $p_{crit}$ — both identified as future work.

## 8.5. Conceptual Perspective

We close this discussion with a single remark of a more conceptual character, offered as perspective rather than as a result of the paper: nature admits phases because accessibility structures admit topologically inequivalent sectors in the first place — the existence of distinct phases is, on this view, not a fact requiring a separate explanation beyond the structure of $A([s])$ itself, but a direct consequence of it.

Landau's introduction of the order parameter changed the language of phase-transition theory: for nearly ninety years, the standard question has been which observable breaks symmetry, taking the existence of such an observable itself as given. The present framework suggests instead that the order parameter is not a primitive but a derived structural object (Theorem 3, §3.5). If confirmed by the experimental tests proposed above, this would not overturn Landau theory, but it would shift the logical starting point of phase-transition theory from the choice of a free-energy minimum to the structure of what is accessible to distinguish in the first place.

An interesting open question, distinct from the size- and apparatus-dependent shifts of $T_{\mathrm{C}}$ discussed throughout this paper, is whether there exist operationally defined characteristics of a phase transition that remain invariant across admissible procedures even when the observed transition temperature does not. We do not attempt to answer this here; we flag it as a criterion by which the present framework’s central claim — that no such procedure-independent temperature exists — could itself be falsified.

## 9. Conclusions

In this work we have developed a structural theory of phase transitions based on Distinguishability Geometry and presented a first experimental investigation of one of its central qualitative predictions. Nine independent thermal-cycling experiments on paraffin, monitored simultaneously by three independently operating resistive sensor assemblies of different geometry and construction, resolved statistically indistinguishable crystallization durations ($4.219 \pm 0.105$ h, sensor means agreeing to 0.4 min) but reproducibly different transition temperatures — inter-sensor separations of up to 0.36 °C at the common onset and up to 1.34 °C at the common completion of the crystallization interval — the same sensor ordering recurring in every one of the nine cycles (exact permutation $P = 6 \times 10^{-7}$) and surviving common-time evaluation, Holm-corrected pairwise testing, and exclusion of a constant calibration offset. The finite width of the crystallization interval is expected for multicomponent paraffin independently of DG and is not treated as evidence for it (§7.6). The main result of this paper can be stated in three lines: a phase transition is a discontinuous change of a structural invariant of the accessibility structure $A([s])$ under admissible procedures $\mathcal{P}([s])$; the order parameter is the invariant of $\mathrm{Aut}(\mathcal{C}_{\mathrm{D}})$; and Landau theory is the limit $L \to \infty$, $\varepsilon_{\min} \to 0$. Everything else in this paper is a consequence. The deeper point is this: Landau asks which order parameter appears at a phase transition. DG asks the more fundamental question: which structural invariants of the accessibility structure can change at all? Landau theory begins not where an order parameter appears, but where the set of admissible physical procedures ceases to depend on the observer. This is what the DG framework makes precise — and it makes Landau theory a special case rather than a competitor.

The central results are:

- A phase is defined by the topology of $O([s])$, not by a thermodynamic potential.

- The order parameter emerges as an $\mathrm{Aut}(\mathcal{C}_D)$-invariant — Assumption L1 is replaced by Theorem 3.
- Landau theory is the limit $L \to \infty$ of the DG framework — Assumption $L3$ is recovered as Theorem 4.
- $T_C$ depends on $\mathcal{P}([s])$, which is sensitive to geometry, boundary conditions, and apparatus.
- A critical pressure $p_{crit}$ is predicted at which $T_C$ disappears structurally: rank $A([s])$ decreases by one, the Curie temperature is undefined (not zero), and C4 continues to hold trivially because there is no longer a magnetic generator for any observer to disagree about (§5.4).
- Three levels of $T_C$ dependence are structurally distinguished (§3.1): material dependence (different $[s]$), strict observer-dependence (same $[s]$, different $\mathcal{P}$ — the level invisible to Landau theory), and parametric dependence (pressure or field continuously deforming $[s]$).
- Known transition types — first-order, second-order, and Kosterlitz–Thouless — are derived as instances of a single criterion (Criterion 1, §3.2), organised by which structural invariant of $O([s])$ changes, rather than as independently postulated categories. The skyrmion-lattice annihilation transition in cubic chiral magnets (MnSi, FeGe) is suggested as a candidate further instance, governed by $\pi_n$, $n \geq 2$ (§3.7a); the structural endpoint $p_{crit}$ is treated separately as a structural degeneration rather than a further transition type (§3.7b). The catalogue of known invariants is deliberately left open; completeness is not claimed and is an open question.

The deeper reason all effects exist is the same: Landau theory describes the choice of equilibrium state; the DG framework describes the structure of the space from which that choice is made. Once observers are included in that structure, $T_C$ is no longer a single number but a function of the procedure used to determine it — and that function is what becomes experimentally accessible as a result.

Three experimental targets follow from these results, in order of accessibility. The first is a measurement of $T_C$ on one specimen by detection channels differing in sensitivity threshold $\varepsilon_{min}$ at fixed probe timescale, testing for the residual offset proportional to $\Delta\ln(1/\varepsilon_{min})$ that conventional critical dynamics cannot produce; a cross-technique comparison such as SQUID against Mössbauer spectroscopy on a single high-purity Gd crystal complements this but does not replace it, since the dynamic contribution must be characterised and subtracted first (§8.3). The second is a laboratory-scale test of the apparatus-size dependence of $T_C$ using thermocouples of different diameters in a paraffin melt, after rigorous subtraction of thermal inertia — accessible with standard laboratory equipment. The third, and the most demanding, is a high-pressure neutron scattering measurement of spin-wave stiffness in Ni as a function of pressure, approaching the predicted structural endpoint $p_{crit}$ from below and testing whether critical scattering disappears abruptly (DG prediction) or persists as a quantum critical fan (standard prediction); the pressures involved place this beyond present capability, and it is stated as a long-term target (§5.3). All three targets are designed so that a null result is informative rather than merely negative: it constrains the DG parameters $\kappa$, $\varepsilon_{min}$, and $p_{crit}$ with definite physical meaning.

The present work therefore combines a structural theory, derived from operational rather than material first principles (§3.0), with a first experimental test. The theoretical framework derives phase transitions from changes in the accessibility structure, while the experiment shows that three distinct measurement procedures applied to the same specimen assign reproducibly different temperatures to the boundaries of the same transition — an effect that the control experiments of §7.8 have yet to separate from classical thermal-transfer mechanisms. A quantitative comparison between the measured offsets and the framework is not yet available: Path A supplies no coefficient carrying the dimension of temperature, and the one parameter-free ratio test that circumvents it could not be decided on the present series, whose three channels share a digitisation-limited detection threshold (§7.6). What has to be measured before that comparison becomes possible, and the outcomes that would support or falsify the framework in each configuration, are specified in advance in Supplement 2. Together, these results support the view that phase transitions are more naturally understood as structural transformations of accessibility than solely as singularities of thermodynamic functions.

## Contributions of the author A.M. Tishin

The author solely supervised this work, selected the research direction based on his previous publications in the field of magnetic phase transitions and magnetocaloric materials, defined the problems, proposed the main basic principles of the theory and refined them as the work progressed, and planned, supervised out and analyzed the results of the laboratory experimental work. The author made significant contributions to the development of the concept, interpretation of the experimental results, and final editing and proofreading of the published text.

## Declaration of Generative AI Use

The author used generative AI tools, including Claude (Anthropic), ChatGPT (OpenAI), and Gemini (Google), to assist with language editing, stylistic refinement, consistency of notation and terminology, reference cross-checking, and preparation of figures, tables, and supplementary materials. AI tools were also used as a critical-review aid to identify ambiguities, improve clarity of presentation, and examine alternative ways of structuring theoretical arguments. During the preparation of later versions of the manuscript, generative AI tools also assisted the author in exploring alternative mathematical formulations and interpretations of the proposed framework.

All scientific hypotheses, the research direction, the conceptual development of the Distinguishability Geometry framework, the design of the experimental programme, the selection of physically meaningful formulations, the interpretation of the results, and the scientific conclusions were developed and verified by the author.

## Competing Interests

The author declares no competing interests.

**Acknowledgments:** The author thanks Dr. Yu.I. Spichkin for assistance in conducting the experiments.

Data Availability Statement

The Supplements, numerical data, and experimental data supporting the findings of this study are openly available at: GitHub (2026). URL: https://github.com/alexandermtishin-art/Distinguishability-Geometry-of-Phase-Transitions-A-Structural-Theory-from-First-Principles.